\documentclass{jpp}     

\usepackage[makeroom]{cancel}
\usepackage{scrextend} 
\usepackage{bold-extra} 
\usepackage{color}
\usepackage[T1]{fontenc} 
\usepackage{fancyhdr}
\usepackage{ulem}
\usepackage{xcolor}
\usepackage{relsize}
\usepackage{textcomp}
\usepackage{textgreek}
\usepackage{lipsum}
\usepackage{setspace}
\usepackage{empheq}

\usepackage{float} 
\usepackage{epstopdf, epsfig}
\usepackage{graphicx} 
\usepackage{graphics} 
\usepackage{tabu} 
\usepackage{tabulary} 
\usepackage{tabularx} 
\usepackage{booktabs}

\usepackage{framed} 
\usepackage{listings} 

\usepackage{amsmath} 
\usepackage{amssymb} 
\usepackage{mathrsfs}

\usepackage{algorithm} 
\usepackage{algpseudocode} 

\usepackage{tensor}
\usepackage{upgreek}
\usepackage{physics}

\usepackage[toc, xindy, acronym]{glossaries}
\usepackage{natbib}

\usepackage[title]{appendix}

\usepackage[setpagesize=false]{hyperref} 
\hypersetup{
	colorlinks,
	linkcolor={blue!80!black},
	citecolor={blue!80!black},
	urlcolor={blue!80!black}
}

\usepackage[shortlabels]{enumitem}
\usepackage{zref-savepos}
\usepackage{cleveref}
\crefformat{section}{\S#2#1#3} 
\crefformat{subsection}{\S#2#1#3}
\crefformat{subsubsection}{\S#2#1#3}
\crefformat{figure}{figure~#2#1#3}
\crefformat{appendix}{appendix~#2#1#3}
\crefformat{equation}{(#2#1#3)}

\usepackage{tikz}
\usepackage{circuitikz}
\usetikzlibrary{calc}
\usetikzlibrary{patterns}
\usetikzlibrary{arrows}
\usetikzlibrary{shapes}
\usetikzlibrary{plotmarks}
\usetikzlibrary{decorations.markings}

\usepackage{pgfplots}
\usepgfplotslibrary{polar}
\usepgflibrary{shapes.geometric}
\usepackage[]{pstricks}

\tikzset{
	set arrow inside/.code={\pgfqkeys{/tikz/arrow inside}{#1}},
	set arrow inside={end/.initial=>, opt/.initial=},
	/pgf/decoration/Mark/.style={
		mark/.expanded=at position #1 with
		{
			\noexpand\arrow[\pgfkeysvalueof{/tikz/arrow inside/opt}]{\pgfkeysvalueof{/tikz/arrow inside/end}}
		}
	},
	arrow inside/.style 2 args={
		set arrow inside={#1},
		postaction={
			decorate,decoration={
				markings,Mark/.list={#2}
			}
		}
	},
}

\newcommand{\closesymbol}{\!}
\newcommand{\fourier}[1]{\tilde{#1}}  
\renewcommand{\fourier}[1]{#1}  

\definecolor{googleblue}{HTML}{4285F4}
\definecolor{googlered}{HTML}{DB4437}
\definecolor{googleyellow}{HTML}{F4B400}
\definecolor{googlegreen}{HTML}{0F9D58}

\newcommand{\rmd}{\text{d}}
\newcommand{\rmi}{\text{i}}

\ifdefined\rmJ
\renewcommand{\rmJ}{\text{J}}
\else
\newcommand{\rmJ}{\text{J}}
\fi

\ifdefined\rmI
\renewcommand{\rmI}{\text{I}}
\else
\newcommand{\rmI}{\text{I}}
\fi

\newcommand{\besselarg}[1][\s]{a_{#1}}
\newcommand{\besselargint}[1][\s]{b_{#1}}

\ifdefined\partd
\renewcommand{\partd}[3][]{\frac{{\partial^{#1} #2}}{{\partial #3}^{#1}}}
\else
\newcommand{\partd}[3][]{\frac{{\partial^{#1} #2}}{{\partial #3}^{#1}}}
\fi

\renewcommand{\vec}[1]{\boldsymbol{#1}}
\ifdefined\vec  
\renewcommand{\vec}[1]{\boldsymbol{#1}}
\else
\newcommand{\vec}[1]{\boldsymbol{#1}}
\fi

\ifdefined\div
\renewcommand{\div}{{\vec{\nabla} \cdot}}
\else
\newcommand{\div}{{\vec{\nabla} \cdot}}
\fi

\newcommand{\gperp}{\vec{\nabla}_\perp}

\ifdefined\vr
\renewcommand{\vr}{{\vec{r}}}
\else
\newcommand{\vr}{{\vec{r}}}
\fi

\newcommand{\vk}{{\vec{k}}}
\newcommand{\vv}{{\vec{v}}}
\newcommand{\vw}{{\vec{w}}}
\newcommand{\vkperp}{{\vk_{\closesymbol\perp}}}
\newcommand{\kperp}{k_\perp}
\newcommand{\kpar}{k_\parallel}

\newcommand{\wperp}{w_\perp}
\newcommand{\vwperp}{\vw_\perp}

\newcommand{\wpar}{w_\parallel}

\newcommand{\s}{s}

\newcommand{\vths}[1][\s]{v_{\text{th}{#1}}}

\newcommand{\qs}[1][\s]{q_{#1}}

\newcommand{\ms}[1][\s]{m_{#1}}

\newcommand{\rhos}[1][\s]{\rho_{#1}}

\newcommand{\betas}[1][\s]{\beta_{#1}}

\newcommand{\dens}[1][\s]{n_{#1}}

\newcommand{\dns}[1][\s]{\delta n_{#1}}

\newcommand{\Ts}[1][\s]{T_{#1}}

\newcommand{\Fs}[1][\s]{F_{#1}}

\newcommand{\dfs}{\delta \closesymbol f_{\s}}

\newcommand{\energy}{\varepsilon_\s}
\newcommand{\mus}[1][\s]{\mu_{#1}}

\newcommand{\rhostars}{\rho_{*\s}}

\newcommand{\gyroangle}{\vartheta}

\newcommand{\vRs}[1][\s]{{\vec{R}_{#1}}}

\newcommand{\hs}[1][\s]{h_{#1}}

\newcommand{\hskperp}[1][\s]{\fourier{h}_{{#1}\vkperp}}

\newcommand{\gs}[1][\s]{g_{{#1}}}

\newcommand{\gskperp}[1][\s]{g_{{#1}\vkperp}}

\newcommand{\phipot}{\phi}  

\newcommand{\dphipot}{\delta \phipot}  

\newcommand{\dphipotkperp}[1][\vkperp]{{\fourier{\dphipot}}_{#1}}

\newcommand{\chikperp}{\fourier{\chi}_\vkperp}

\newcommand{\dApar}{\delta \closesymbol  A_\parallel}

\newcommand{\dAparkperp}[1][\vkperp]{\delta \closesymbol \fourier{A}_{\parallel{#1}}}

\newcommand{\dBpar}{{\delta \closesymbol  B_\parallel}}

\newcommand{\dBparkperp}[1][\vkperp]{{\delta \closesymbol  \fourier{B}_{\parallel#1}}}

\newcommand{\vE}{\vec{E}}
\newcommand{\vB}{\vec{B}}
\newcommand{\ub}{\vec{b}}

\newcommand{\vdB}{\delta \closesymbol \vec{B}}

\newcommand{\vdJ}{\delta\vec{J}}
\newcommand{\vdA}{\delta \closesymbol \vec{A}}

\newcommand{\exb}{\vE\times\vB}
\newcommand{\vrhos}[1][\s]{\vec{\rho}_{#1}}

\newcommand{\vds}{\vec{v}_{\rmd \s}}

\newcommand{\vchi}{\vec{v}_{\chi}}

\newcommand{\avgRs}[1]{\left\langle #1 \right\rangle_{\vec{R}_\s}}

\newcommand{\avgRsinline}[1]{{\langle #1 \rangle_{\vec{R}_\s}}}
\newcommand{\avgr}[1]{\left\langle #1 \right\rangle_{\vec{r}}}

\newcommand{\avg}[2]{\left< #1 \right>_{#2}}
\newcommand{\fsa}[1]{\left< #1 \right>_{\psi}}

\newcommand{\avgperp}[1]{\left< #1 \right>_{\perp}}

\newcommand{\Ln}[1][]{L_{n_{#1}}}
\newcommand{\LT}[1][]{L_{T_{#1}}}
\newcommand{\LTs}{\LT[\s]}

\newcommand{\Lns}{\Ln[\s]}

\newcommand{\rotation}{\Omega_\tor}
\newcommand{\tor}{\zeta}

\newcommand{\Omegas}[1][\s]{\Omega_{#1}}

\let\Omega\rmOmega

\newcommand{\sprime}{{\s'}}
\newcommand{\sdbprime}{{\s''}}

\newcommand{\fenergy}{W}
\newcommand{\helicity}{H}
\newcommand{\fieldinvariant}{Y}
\newcommand{\invariant}{X}

\newcommand{\weightw}{\xi_\s}
\newcommand{\weightu}{\eta}
\newcommand{\weightm}{\kappa_{\s \sprime}}

\newcommand{\chiavg}{\avgRs{\chi}}

\newcommand{\phipoteq}{{\phi_0}}
\newcommand{\flow}{u}
\newcommand{\vflow}{\vec{u}}

\newcommand{\pseudodensity}{\bar{n}_\s}

\newcommand{\zed}{z}

\newcommand{\gshat}[1][\s]{\hat{g}_{{#1}}}
\newcommand{\gshatkperp}[1][\s]{\hat{g}_{{#1}\vkperp}}

\newcommand{\kernelfield}{L_{\s \sprime}}
\newcommand{\kerneldual}[1][\s \sprime]{K_{#1}}
\newcommand{\kernelremainder}{R_{\s \sprime}}
\newcommand{\kernelproduct}{M_{\s \sprime}}
\newcommand{\kerneldelta}{N_{\s \sprime}}

\newcommand{\triad}{N}

\newcommand{\pvalue}{\mathbb{P}}

\newcommand{\vstar}[1][\s]{\vec{v}_{*#1}} 
\newcommand{\weightvec}{\vec{\lambda}} 

\newcommand{\bracketterm}{U_{\s\sprime}}

\title[]{The unique class of quadratic nonlinear invariants of local gyrokinetics}

\author{
	T.~Adkins$^{1,2,3}$\thanks{Email:tadkins@ed.ac.uk}
}
\affiliation{
$^1$School of Physics \& Astronomy, The University of Edinburgh, Edinburgh, EH9 3FD, UK
\\[\affilskip]
$^2$School of Mathematics, The University of Edinburgh, Edinburgh, EH9 3FD, UK
\\[\affilskip]
$^3$Princeton Plasma Physics Laboratory, Princeton, New Jersey, 08540, USA
}

\begin{document}  
\maketitle        
	
\begin{abstract}
The presence of nonlinearly conserved quantities places strong constraints on the behaviour of physical systems. For the low-frequency dynamics of strongly magnetised plasmas described by gyrokinetics, the complete set of such invariants has not yet been identified. Allowing for electromagnetic fluctuations, any number of kinetic species, general magnetic geometry, and toroidal rotation in axisymmetric systems, we prove that a quadratic quantity is conserved by the nonlinearity of local gyrokinetics if, and only if, it belongs to a single class parametrised by two arbitrary weights. The free energy is then the only member of this class whose budget, in any toroidal magnetic field, consists solely of injection by the turbulent fluxes and collisional dissipation. When parallel streaming is negligible, a two-parameter family of two-dimensional invariants survives where the geodesic curvature vanishes, generalising a known nonlinear-stability invariant \mbox{[Phys. Plasmas 22, 042305 (2015)]} to electromagnetic, multi-species gyrokinetics. Since the class is complete, these results delimit the constraints that quadratic invariants can impose on gyrokinetic turbulence, providing a systematic basis for theories of its growth, nonlinear saturation, and stability.

\end{abstract}

	
\section{Introduction}
\label{sec:introduction}
Quantities that are conserved by the nonlinear dynamics of a system play a central role in our understanding of turbulence. Since the nonlinearity can only redistribute such nonlinear invariants among scales, neither creating nor destroying them, any account of how turbulence transfers them from the scales at which they are injected to those at which they are dissipated must respect their conservation. In three-dimensional hydrodynamic turbulence, the conservation of energy by the nonlinearity is the basis of the arguments of \citet{K41}, which posit a local cascade that carries a constant flux of energy from the injection (outer) scale, through the inertial range, to the dissipation scale. In two dimensions, the simultaneous conservation of energy and enstrophy instead forces energy to be transferred to large scales and enstrophy to small ones, giving rise to a dual cascade \citep{fjortoft53,kraichnan67,batchelor69}. Magnetohydrodynamics (MHD) conserves, in addition to the energy, the magnetic helicity \citep{woltjer58}, which can undergo an inverse cascade that has been invoked to explain the growth of large-scale magnetic fields \citep{frisch75,pouquet76}, and whose approximate conservation in the presence of small resistivity determines the state to which a turbulent magnetised plasma relaxes \citep{taylor74}.

Such considerations carry over to gyrokinetics, a description of low-frequency fluctuations in strongly magnetised plasmas that is often applied in the context of both magnetic-confinement devices and astrophysical environments, such as the solar wind \citep{frieman82,howes06,abel13,catto19}. Here, the nonlinear invariant on which most theoretical work has been built is the free energy \citep{krommes94,sugama96,howes06,sch09,abel13}. Like that of any nonlinear invariant, its evolution is determined entirely by the linear physics: it is injected by the turbulent fluxes and dissipated by collisions, which, in a statistically steady state, must balance one another, connected by the so-called entropy cascade \citep{sch08,sch09,tatsuno09,banon11}. This budget has been used to determine how turbulent energy is converted into heat in astrophysical plasmas \citep{howes06,sch09,kawazura19,adkins25}, to construct scaling theories of turbulent transport in magnetic-confinement devices \citep[see, e.g.,][]{barnes11,adkins23,ivanov25,nies26}, and to bound the growth rates of all possible instabilities of a given equilibrium \citep{helander21,helander22,plunk22}. The free energy is not, however, the only nonlinear invariant of gyrokinetics to have been identified: others include an infinite family of invariants of two-dimensional fluctuations in a straight magnetic field \citep{sch09,plunk10} and an invariant of quasi-two-dimensional ion-temperature-gradient turbulence that can be used to establish nonlinear stability \citep{plunk15stability,costello25invariant}. Each of these has been found individually, in a particular limit or for a particular model. It is therefore not known whether they exhaust the possibilities, how they are related to one another, or why it is the free energy, rather than any other invariant, whose budget has the simple structure that has made it so useful.

In this paper, we answer these questions for the quadratic nonlinear invariants of local gyrokinetics, treating fully electromagnetic fluctuations with any number of kinetic species, in general magnetic geometry, and in the presence of toroidal rotation in axisymmetric systems. We show that a quadratic quantity is conserved by the gyrokinetic nonlinearity if, and only if, it belongs to a single class, parametrised by two arbitrary weights, of which every invariant discussed above is a particular member. Being conserved by the nonlinearity does not, however, make an invariant useful: this utility is instead determined by its budget under the linear dynamics, which we derive for the whole class. Demanding that this budget contain only injection and dissipation, we show that, in any toroidal magnetic field, the free energy is the unique member of the class to satisfy this, as a consequence of the parallel streaming of particles along the field and their drifts due to the gradient in the magnetic-field strength. Where the parallel streaming can be neglected, a two-parameter family of two-dimensional invariants survives, but only where the geodesic curvature vanishes; this family contains the invariant of \citet{plunk15stability} and \citet{costello25invariant}, now generalised to fully electromagnetic gyrokinetics with any number of kinetic species. We also discuss two further members of the class --- the gyrokinetic field invariant \citep{ivanov25invariant} and the gyrokinetic helicity \citep{chandran26} --- whose budgets contain conversion terms, and so are not conserved in general, but which nonetheless have useful applications.
 
The remainder of this paper is organised as follows. In \cref{sec:general_invariants}, we introduce the gyrokinetic system of equations and the local flux-tube limit, before stating the class of quadratic nonlinear invariants and demonstrating that membership of it is sufficient for conservation; the proof of necessity is given in \cref{app:proof_necessity}. In \cref{sec:restricted_invariants}, we ask which members of the class have budgets consisting solely of injection and dissipation, showing that, in any toroidal magnetic field, the free energy is the only such member (\cref{sec:free_energy}). We then discuss two-dimensional invariants (\cref{sec:two_dimensional_invariants}), the gyrokinetic field invariant, and the gyrokinetic helicity (\cref{sec:other_invariants}). Finally, we summarise our results and discuss their implications in \cref{sec:summary_and_discussion}.

\section{A general class of quadratic nonlinear invariants}
\label{sec:general_invariants}
In this section, we outline the gyrokinetic system of equations (\cref{sec:nonlinear_gyrokinetics}) --- whose specific structure will be central in what follows --- before introducing the local flux-tube limit (\cref{sec:local_limit}). We then state the unique class of quadratic nonlinear invariants of local gyrokinetics in \cref{sec:invariant_objects}, explicitly demonstrating the sufficiency of this condition.

\subsection{Gyrokinetic equations}
\label{sec:nonlinear_gyrokinetics}
Throughout this paper, we will consider fluctuations in a magnetised plasma that satisfy the usual gyrokinetic ordering \citep{frieman82,abel13,catto19}:
\begin{align}
	\kperp \rhos \sim \kpar L \sim 1, \quad \frac{\omega}{\Omegas} \sim \frac{\rhos}{L} \equiv \rhostars \ll 1,
	\label{eq:gyrokinetic_ordering}
\end{align}
where $\kperp$ and $\kpar$ are characteristic wavenumbers perpendicular and parallel to $\ub = \vB/|\vB|$, respectively, $\rhos$ and $\Omegas$ are the Larmor radius and frequency of species $\s$, $\omega$ is the inverse timescale associated with the fluctuations, and $L$ is some characteristic length scale of variation of, e.g., the equilibrium density $\dens$ or temperature $\Ts$ of species $\s$. The thermal speed is defined as $\vths = \sqrt{2\Ts/\ms}$, with $\rhos = \vths/|\Omegas|$. We assume that there exist well-defined flux surfaces labelled by $\psi$ (taken to be either the poloidal or toroidal flux), allowing us to write the mean magnetic field in Clebsch form $\vB = \grad{\alpha} \times \grad \psi$, with $\alpha$ the field-line label. In what follows, we retain the effects of an equilibrium flow $\vflow$. The resulting expressions are uniformly valid at $\vflow = 0$ in both axisymmetric and non-axisymmetric toroidal systems; for non-zero $\vflow$, their validity is restricted to the axisymmetric (tokamak) limit. In this latter case, the equilibrium flow is purely toroidal \citep{sugama98,abel13,belli18}:
\begin{align}
	\vflow = \rotation R^2 \grad \tor,
	\label{eq:toroidal_rotation} 
\end{align} 
where $\rotation = \rotation(\psi)$ is the angular velocity, $R$ the major radius, and $\tor$ the toroidal angle.

Under the ordering \cref{eq:gyrokinetic_ordering}, the fluctuating distribution function $\dfs$ can be decomposed as
\begin{align}
	\dfs = - \frac{\qs \dphipot(\vr, t)}{\Ts} \Fs(\vr, \energy) + \hs (\vRs, \energy, \mus, t).
	\label{eq:df}
\end{align}
Here, $\vRs = \vr - \ub \times \vw/\Omegas = \vr - \vrhos(\gyroangle)$ is the guiding-centre position, $\vr$ is the particle position, $\vw = \vv - \vflow$ is the peculiar velocity, $\gyroangle$ is the gyroangle, $\energy = \ms w^2/2 + \qs \phipoteq - \ms \flow^2/2 $ is the particle energy in the rotating frame, $\mus = \ms \wperp^2 /2B$ is the magnetic moment, $\dphipot$ is the electrostatic potential in the rotating frame, and $\phipoteq$ is the part of the equilibrium electrostatic potential that vanishes under flux-surface averaging \citep[see, e.g.,][]{abel13}. The equilibrium distribution function $\Fs$ is a Maxwellian with pseudo-density $\pseudodensity$ and temperature $\Ts$, viz.,
\begin{align}
	\Fs = \frac{\pseudodensity}{\pi^{3/2} \vths^3} \exp\left( - \frac{\energy}{\Ts}\right), \quad \pseudodensity(\psi) = \dens \exp \left(\frac{\qs \phipoteq - \ms \flow^2/2}{\Ts}\right).
	\label{eq:equilibrium}
\end{align}
The gyroangle-independent part of the fluctuating particle distribution function $\hs$ evolves according to the gyrokinetic equation \citep{frieman82,sugama98,abel13,catto19}:  
\begin{align}
	& \left(\frac{\partial}{\partial t} + \vflow \cdot \grad \right) \left( \hs - \frac{\qs \chiavg}{\Ts}\Fs \right) + (\wpar \ub + \vds + \avgRs{\vchi}) \cdot \grad \hs  	\label{eq:gyrokinetic_equation} \\
	& \quad\quad\quad + \left[\frac{\partial \Fs}{\partial \psi} + \frac{\ms \Fs}{\Ts} \left(\wpar \ub + \vflow \right) \cdot \frac{\partial \vflow}{\partial \psi} \right] \avgRs{\vchi} \cdot \grad \psi = \sum_{\sprime} \avgRs{ C_{\s \sprime}[\hs]}, \nonumber 
\end{align}
where the parallel velocity is $\wpar = \sigma \sqrt{2(\energy - \mus B - \qs \phipoteq + \ms \flow^2/2)/\ms}$ and $\sigma = \pm 1$ its sign, and the derivative $\partial \vflow / \partial \psi$ of the flow is taken at fixed position, so that it acts only on the rotation profile [cf. equation (144) of \cite{abel13}]. In \cref{eq:gyrokinetic_equation}, $\avgRsinline{\dots}$ denotes the standard gyroaverage at constant guiding-centre position $\vRs$, $C_{\s \sprime}$ is the (linearised) collision operator, and $\vds$ are the magnetic drifts:
\begin{align}
	\vds = \frac{\ub}{\Omegas} \times \left[\wpar^2 \ub \cdot \grad \ub + \frac{\wperp^2}{2} \grad \log B + \vflow \cdot \grad \vflow + 2 \wpar \ub \cdot \grad \vflow + \frac{\qs}{\ms } \grad \phipoteq\right].
	\label{eq:magnetic_drifts}
\end{align}
The gyrokinetic potential $\chi = \dphipot - \vw \cdot \vdA /c$, in which $\vdA$ is the fluctuating magnetic vector potential, determines the gyrokinetic drift velocity $\vchi = (c/B) \ub \times \grad \chi$, which gives rise to the nonlinear advection of $\hs$, as well as to the linear drive associated with gradients of the equilibrium distribution function. Finally, the electromagnetic fields appearing in \cref{eq:gyrokinetic_equation} are related to $\hs$ by the quasineutrality condition
\begin{align}
0 = \sum_\s \qs \dns = \sum_\s \qs \left[-\frac{\qs \dphipot}{\Ts} \dens + \int \rmd^3 \vw \: \avgr{\hs}\right],
	\label{eq:quasineutrality}
\end{align}
and Amp\`ere's law:
\begin{align}
	\curl{\vdB} = \frac{4\pi}{c} \vdJ = \frac{4\pi}{c} \sum_\s \qs \int \rmd^3 \vw \: \avgr{\vw \hs}.
	\label{eq:amperes_law}
\end{align}
The latter of these is more commonly split into its parallel and perpendicular parts:
\begin{align}
	\gperp^2 \dApar & = - \frac{4\pi}{c} \sum_\s \qs \int \rmd^3 \vw \wpar \avgr{\hs}, \label{eq:amperes_law_para} \\
	\gperp^2 \dBpar & = - \frac{4\pi}{B} \gperp \gperp : \sum_\s \ms \int \rmd^3 \vw \: \avgr{\wperp \wperp \hs}, \label{eq:amperes_law_perp}
\end{align}
with the latter an expression of fluctuation perpendicular pressure balance.

\subsection{Local flux-tube limit}
\label{sec:local_limit}
In what follows, we restrict our consideration to the local limit, in that the dynamics supported by \cref{eq:gyrokinetic_equation} will evolve within the bounds of a `flux tube': a field-line-following domain of perpendicular size that is infinitesimal in comparison to the length scales associated with the plasma equilibrium $\Fs$ and the equilibrium magnetic field $\vB$. Without loss of generality, we adopt a set of field-aligned coordinates $(x,y,\zed)$, in which $\zed$ is the coordinate along the magnetic field, while $x \propto \psi$ and $y\propto \alpha$ are the radial and binormal coordinates, respectively, with suitable normalisations such that they have units of length and that $\vB = B_0 \grad x \times \grad y$, with $B_0$ some normalising magnetic field. Perpendicular gradients associated with the equilibrium, such as those of the (pseudo-)density and temperature
\begin{align}
	\frac{1}{\Lns} = - \frac{\rmd \log \pseudodensity}{\rmd x}, \quad \frac{1}{\LTs} = - \frac{\rmd \log \Ts}{\rmd x}, 
	\label{eq:equilibrium_gradients}
\end{align}
are assumed constant across the domain and equal to their values at the centre of the flux tube \citep{beer95}. Periodic boundary conditions are imposed in the plane perpendicular to the equilibrium magnetic field, allowing any fluctuating quantity to be expressed in terms of its Fourier amplitudes for the perpendicular wavenumber $\vkperp = k_x \grad x + k_y \grad y$:
\begin{align}
	\hs(\vRs, \energy, \mus, \sigma, t) & = \sum_{\vkperp} e^{\rmi \vkperp \cdot \vRs} \hskperp(\zed, \energy,\mus, \sigma, t), \label{eq:fourier_hs} \\
	\chi(\vr, t) & = \sum_{\vkperp} e^{\rmi \vkperp \cdot \vr} \chikperp(\zed ,t). \label{eq:fourier_chi}
\end{align}
Note that the perpendicular extent of the flux tube need only lie (asymptotically) between the scales used to define our small expansion parameter $\rhostars$ [see \cref{eq:gyrokinetic_ordering}], viz., intermediate between $\rhos$ and $L$. We are thus free to take this perpendicular extent sufficiently large that the spacing of the allowed wavenumbers appearing in \cref{eq:fourier_hs} and \cref{eq:fourier_chi} is negligible in comparison to the perpendicular scales of the fluctuations, and that $\vkperp$ can therefore be treated as a continuous variable. Equivalently, \cref{eq:fourier_hs} and \cref{eq:fourier_chi} may be regarded as an ensemble of modes in the ballooning representation \citep{connor78}, rather than as the Fourier series of a periodic simulation box \citep{beer95,ivanov25invariant}, with sums over $\vkperp$ being interpreted as integrals.

In terms of these Fourier amplitudes, the gyroaverages appearing in both the gyrokinetic equation \cref{eq:gyrokinetic_equation} and the field equations reduce to multiplication by Bessel functions. The gyroaveraged potential is
\begin{align}
	\avgRs{\chi} = \sum_{\vkperp} e^{\rmi \vkperp \cdot \vRs} \avg{\chi}{\s \vkperp},
\end{align}
where 
\begin{align}
	\avg{\chi}{\s \vkperp} = \rmJ_0(\besselarg) \left( \dphipotkperp - \frac{\wpar \dAparkperp}{c} \right) + \frac{\mus}{\qs} \frac{2 \rmJ_1(\besselarg)}{\besselarg} \dBparkperp,
	\label{eq:chiavg_fourier}
\end{align}
with $\rmJ_0$ and $\rmJ_1$ the zeroth- and first-order Bessel functions of the first kind \citep{abramowitz72} of argument $\besselarg = \kperp \wperp/\Omegas$. Similarly, the field equations \cref{eq:quasineutrality}, \cref{eq:amperes_law_para}, and \cref{eq:amperes_law_perp} become
\begin{align}
	\sum_\s \frac{\qs^2 \dens}{\Ts} \dphipotkperp & = \sum_\s \qs \int \rmd^3 \vw \: \rmJ_0(\besselarg) \hskperp, \label{eq:quasineutrality_fourier} \\
	\kperp^2 \dAparkperp & = \frac{4\pi}{c} \sum_\s \qs \int \rmd^3 \vw \: \wpar \rmJ_0(\besselarg) \hskperp, \label{eq:amperes_law_para_fourier} \\
	\dBparkperp & = - 4 \pi \sum_\s \int \rmd^3 \vw \: \mus \frac{2 \rmJ_1(\besselarg)}{\besselarg} \hskperp. \label{eq:amperes_law_perp_fourier}
\end{align}
Each field is thus determined by a single velocity moment of $\hskperp$, taken against the same function of velocity that multiplies it in \cref{eq:chiavg_fourier}.

\subsection{Invariant objects}
\label{sec:invariant_objects}
The nonlinear term appearing in the gyrokinetic equation \cref{eq:gyrokinetic_equation} is advection by the gyroaveraged gyrokinetic drift, viz., 
\begin{align}
	 \avgRs{\vchi} \cdot \grad = \frac{c}{B} \ub \cdot \left(  \grad \chiavg  \times \grad \right) = \frac{c}{B_0} \left( \frac{\partial \chiavg}{\partial x} \frac{\partial}{\partial y} - \frac{\partial \chiavg}{\partial y} \frac{\partial}{\partial x} \right),
	\label{eq:nonlinear_term}
\end{align}
where the derivatives in the final expression are taken at constant $\zed$. All other terms --- parallel streaming, the magnetic drifts, advection by the mean flow, the drive terms arising from equilibrium gradients, and collisions --- are linear in the fluctuations. Any quantity built from the distribution function $\hs$ and the fields is defined to be a \textit{nonlinear invariant} if it is conserved when the system evolves self-consistently under the action of \cref{eq:nonlinear_term} alone. 

From the final expression in \cref{eq:nonlinear_term}, it is clear that the nonlinearity is advection by a velocity $\avgRs{\vchi}$ that is divergence-free in each plane perpendicular to $\ub$. Furthermore, it contains no derivatives along the field or in velocity space. This means that at every point in the $(\zed, \vw)$ phase space for each species, the integral over the perpendicular plane of \textit{any} function of the advected quantity is a nonlinear invariant, as is its integral against an arbitrary function of $(\zed, \vw)$. This gives rise to an infinite family of possible nonlinear invariants, much like the Casimir invariants of the Vlasov equation \citep{morrison94,helander17}. Here, however, we are interested in invariants whose evolution under the full gyrokinetic equation \cref{eq:gyrokinetic_equation} can be written in terms of physically meaningful sources and sinks. Quadratic quantities are a natural choice because the field equations \cref{eq:quasineutrality}, \cref{eq:amperes_law_para}, and \cref{eq:amperes_law_perp} are linear in the perturbed distribution $\hs$: only for such quantities can the terms that couple $\hs$ to the fields be combined, through the field equations, into expressions involving the fields alone, so that their budgets close in terms of physically interpretable quantities. We therefore restrict our attention to quadratic quantities averaged over the whole of phase space, i.e., over velocity space and the entire volume of the flux tube. In \cref{app:proof_necessity}, we show that such a quadratic quantity is a nonlinear invariant if, and only if, it is of the form\footnote{When more than one species is present, the class also contains correlations between different species at $\mu_s = 0$ and equal $w_\parallel$. These zero-Larmor-radius invariants are conserved because particles with zero Larmor radius do not average the fields over a gyro-orbit, so all species there are advected by the same velocity, that due to the potential $\chi = \delta\phi - w_\parallel\delta A_\parallel/c$. Though these contributions are included in our derivation in \cref{app:proof_necessity}, we choose not to consider them further in the main text because they are supported on a set of zero measure in velocity space; see \cref{app:zero_larmor_radius_invariants} for further discussion.}
\begin{align}
	\invariant =  & \sum_\s \avg{\int \rmd^3 \vw \: \avgr{\frac{\Ts}{2\Fs} \left(\hs - \frac{\qs \chiavg}{\Ts} \Fs\right) \left[  \weightw  \left(\hs - \frac{\qs \chiavg}{\Ts} \Fs\right)  - \weightu  \frac{\qs \chiavg}{\Ts} \Fs \right]} }{x, y, \zed}, \nonumber \\
	\label{eq:general_invariant}
\end{align}
for weights $\weightw = \weightw(\zed, \vw)$ and $\weightu = \weightu(\zed)$, with the former being independent of gyroangle. In \cref{eq:general_invariant}, the angle brackets $\avg{\dots}{x, y, \zed}$ denote an average over the full spatial domain, with the average over $\zed$ including a factor of the Jacobian, viz.,
\begin{align}
	\avg{\dots}{\zed} = \left[\int \frac{\rmd \zed}{(\grad x \times \grad y)\cdot \grad \zed} \:(\dots)\right] \bigg/\left[\int \frac{\rmd \zed}{(\grad x \times \grad y)\cdot \grad \zed}\right].
	\label{eq:parallel_average}
\end{align}
This average over the full spatial domain can equivalently be written as a combination of a perpendicular spatial average $\avgperp{\dots} = \avg{\dots}{x,y}$ and the flux-surface average $\fsa{\dots}$ \citep[see, e.g., appendix A of][]{ivanov25invariant}. Note that in \cref{eq:general_invariant}, $\rmd^3 \vw$ is the full velocity-space volume element, including the integral over gyroangle, with the gyroaverage $\avgr{\dots}$ making it explicit that the velocity integral is taken at fixed particle position $\vr$. Since $\vr$ and $\vRs$ differ only by a translation at fixed velocity, the gyroaverage may be omitted under the spatial average (see \cref{app:proof_of_gyroaverage_identity}); henceforth, velocity integrals of functions of $\vRs$ appearing inside perpendicular averages are understood to be taken at fixed $\vRs$, unless otherwise specified.

The form of \cref{eq:general_invariant} is somewhat intuitive: it is built entirely out of the distribution function $\hs$ and the gyroaveraged potential $\chiavg$, the two ingredients of the nonlinear term \cref{eq:nonlinear_term}. The first term in the square brackets in \cref{eq:general_invariant} is conserved because the velocity $\avgRs{\vchi}$ is divergence-free in the perpendicular plane. Under the nonlinear term \cref{eq:nonlinear_term} alone, its rate of change is
\begin{align}
	&\frac{\rmd}{\rmd t} \sum_\s \avg{\int \rmd^3 \vw \: \weightw \frac{\Ts}{2 \Fs} \left(\hs - \frac{\qs \chiavg }{\Ts}\Fs\right)^2}{x, y, \zed} \nonumber \\
	& =	- \sum_\s \avg{\int \rmd^3 \vw \: \weightw \frac{\Ts}{\Fs} \left(\hs - \frac{\qs \chiavg }{\Ts}\Fs\right) \avgRs{\vchi} \cdot \grad \hs}{x, y, \zed} \nonumber \\
	& = - \sum_\s \avg{\int \rmd^3 \vw \: \gperp \cdot \left( \weightw \frac{\Ts}{2\Fs}  \avgRs{\vchi} \left(\hs - \frac{\qs \chiavg }{\Ts}\Fs\right)^2 \right)}{x, y, \zed} \nonumber \\
	& = 0, \label{eq:first_term_vanishing}
\end{align}
where we have made use of the identity
\begin{align}
	\avgRs{\vchi}\cdot\grad\chiavg = \frac{c}{B} (\ub \times \grad \chiavg) \cdot \grad \chiavg = 0,
	\label{eq:chi_triple_product}
\end{align}
and the fact that $\weightw$ depends only on $(\zed, \vw)$, while $\Ts$ and $\Fs$ are evaluated at the centre of the flux tube [any variation across the flux tube would be small in the gyrokinetic ordering \cref{eq:gyrokinetic_ordering}]. The integrand is therefore a total divergence, which vanishes under the perpendicular spatial average at every $(\zed, \vw)$; since this holds before the velocity integration, $\weightw$ may be any generalised function of velocity (including, e.g., a delta function). The second term in the square brackets in \cref{eq:general_invariant} is conserved ultimately because the advecting velocity $\avgRs{\vchi}$ does not advect its own stream function $\chiavg$, i.e., \cref{eq:chi_triple_product}. Under the nonlinear term \cref{eq:nonlinear_term} alone, its rate of change is
\begin{align}
	& - \frac{\rmd}{\rmd t} \sum_\s \qs \avg{\int \rmd^3 \vw \: \frac{\weightu}{2} \left(\hs - \frac{\qs \chiavg}{\Ts} \Fs \right) \chiavg}{x, y, \zed} \nonumber \\
	& = \sum_\s \qs \avg{\int \rmd^3 \vw \: \weightu  \chiavg \avgRs{\vchi} \cdot \grad \hs}{x, y, \zed} \nonumber \\
	& = -\sum_\s \qs \avg{\int \rmd^3 \vw \: \weightu  \hs \avgRs{\vchi} \cdot \grad \chiavg}{x, y, \zed} \nonumber \\
	& = 0, \label{eq:second_term_vanishing} 
\end{align}
where, in going from the second to the third line, we have integrated by parts in the perpendicular plane, with the resulting expression vanishing by \cref{eq:chi_triple_product}. Going from the first to the second line of \cref{eq:second_term_vanishing} is somewhat more involved. The time derivative acts both on $\hs - \qs \chiavg \Fs/\Ts$, whose evolution is given directly by the gyrokinetic equation \cref{eq:gyrokinetic_equation}, and on $\chiavg$, which is determined by the field equations. To relate these two contributions, consider two arbitrary perturbed distribution functions $\hs^{(1)}$ and $\hs^{(2)}$, with their associated fields determined by \cref{eq:quasineutrality} and \cref{eq:amperes_law}. Noting that, under the perpendicular average, the gyroaverage satisfies the identity (see \cref{app:proof_of_gyroaverage_identity}):
\begin{align}
	\avgperp{\int \rmd^3 \vw \: \hs \chiavg} = \avgperp{\int \rmd^3 \vw \: \avgr{\hs \chi}},
	\label{eq:gyroaverage_identity}
\end{align}
we have
\begin{align}
	& \sum_\s \qs \avgperp{\int \rmd^3 \vw \: \hs^{(1)} \chiavg^{(2)}} \nonumber \\
	& = \avgperp{ \dphipot^{(2)} \left(\sum_\s \qs \int \rmd^3 \vw \: \avgr{\hs^{(1)}} \right) - \frac{1}{c} \vdA^{(2)} \cdot \sum_\s \qs \int \rmd^3 \vw \: \avgr{\vw \hs^{(1)}} } \nonumber \\
	& = \avgperp{ \sum_\s \frac{\qs^2 \dens}{\Ts} \dphipot^{(1)} \dphipot^{(2)} - \frac{1}{4\pi} \vdA^{(2)} \cdot \curl{\vdB^{(1)}} } \nonumber \\
	& = \avgperp{ \sum_\s \frac{\qs^2 \dens}{\Ts} \dphipot^{(1)} \dphipot^{(2)} - \frac{\vdB^{(1)} \cdot \vdB^{(2)}}{4\pi} }.
	\label{eq:field_symmetry_step}
\end{align}
In going from the first line to the second, we have used \cref{eq:gyroaverage_identity} and the definition of $\chi$; from the second to the third, quasineutrality \cref{eq:quasineutrality} and Amp\`ere's law \cref{eq:amperes_law}; and from the third to the fourth, we have integrated by parts in the perpendicular plane and used $\vdB = \curl{\vdA}$. The final expression in \cref{eq:field_symmetry_step} is symmetric under the interchange of the two arbitrary distributions, from which it follows that
\begin{align}
	\sum_\s \qs & \avgperp{\int \rmd^3 \vw \: \left(\hs^{(1)} - \frac{\qs \chiavg^{(1)}}{\Ts} \Fs\right) \chiavg^{(2)}} \nonumber \\
	&= \sum_\s \qs \avgperp{\int \rmd^3 \vw \: \left(\hs^{(2)} - \frac{\qs \chiavg^{(2)}}{\Ts} \Fs\right) \chiavg^{(1)}}.
	\label{eq:field_symmetry}
\end{align}
To leading order in \cref{eq:gyrokinetic_ordering}, only perpendicular derivatives appear in \cref{eq:field_symmetry_step}, so \cref{eq:field_symmetry} holds at each $\zed$, and therefore also after multiplication by $\weightu(\zed)$ and averaging along the field. Taking $\hs^{(1)} = \partial \hs/\partial t$ and $\hs^{(2)} = \hs$, whose associated fields are, by the linearity of the field equations, the time derivatives of those associated with $\hs$, \cref{eq:field_symmetry} implies that the two contributions generated by the time derivative in the first line of \cref{eq:second_term_vanishing} are equal. Their sum is therefore twice the contribution in which the time derivative acts on the bracketed quantity therein, which, under the evolution of the nonlinear term alone, gives the second line.

Since both $\weightw$ and $\weightu$ are arbitrary, we have shown that being a member of the class of quadratic invariants \cref{eq:general_invariant} is a sufficient condition for being a nonlinear invariant of the gyrokinetic equation \cref{eq:gyrokinetic_equation}. The proof of necessity is lengthy and offers little physical insight, so we have relegated it to \cref{app:proof_necessity}.

\section{Restricted invariants}
\label{sec:restricted_invariants}
Although every member of the class \cref{eq:general_invariant} is a nonlinear invariant, this property alone does not make a given member useful: rather, its utility is determined by its `budget', i.e., its time derivative under the full gyrokinetic system of equations. Since the nonlinearity conserves such invariants by construction, their budgets are determined entirely by the linear physics, giving rise to terms that can generally be partitioned into three broad classes: injection by external sources, such as forcing or equilibrium gradients; dissipation by, e.g., viscosity, resistivity, or inter-particle collisions; and `conversion' terms that redistribute the invariant between, e.g., the fields and the particles, without being inherently associated with either injection or dissipation. Whether a given invariant provides useful constraints on the turbulence depends on the structure of these terms. Ideally, its injection should be expressible in terms of physically meaningful (thermodynamic) quantities, such as turbulent fluxes, while its dissipation should be sign-definite, so that the invariant is irreversibly removed, typically at small scales in phase space. Conversion terms are often problematic: unless they vanish, or have a definite sign that allows them to be interpreted as injection or dissipation, the invariant can be created or destroyed by the linear dynamics alone, limiting its usefulness as a constraint on the nonlinear dynamics. With these criteria in mind, we ask which members of the invariant class \cref{eq:general_invariant} satisfy them, either in general or in physically relevant limits. 

\subsection{Free energy}
\label{sec:free_energy}
The most stringent version of these criteria is to demand that the budget contains no conversion terms at all, consisting solely of injection and dissipation terms. Any such invariant must then be conserved exactly, by both the linear and nonlinear dynamics, once all the sources and sinks have been removed. In \cref{app:general_budget}, we derive the general budget for the invariant class \cref{eq:general_invariant}. Removing all equilibrium gradients that could act as sources (those of the equilibrium distribution function and flow) together with collisions, we find that [cf. \cref{eq:general_budget}]:
\begin{align}
	\frac{\rmd \invariant}{\rmd t} = & \sum_\s \qs \avg{\int \rmd^3 \vw \: (\weightw + \weightu) \chiavg (\wpar \ub + \vds) \cdot \grad \hs}{x, y, \zed} \nonumber \\
	& + \sum_\s \avg{\int \rmd^3 \vw \: \frac{\Ts \hs^2}{2 \Fs} \wpar \ub \cdot \grad \weightw}{x, y, \zed}.
	\label{eq:budget_no_gradients}
\end{align}
Given that both of the terms in \cref{eq:budget_no_gradients} are conversion terms, the natural question to ask is whether any member of the class is conserved absolutely: are there weights $\weightw$ and $\weightu$ for which the right-hand side of \cref{eq:budget_no_gradients} vanishes for every possible distribution function? One such invariant is the well-known free energy \citep{sch09,abel13},
\begin{align}
	\fenergy = \sum_\s \avg{\int \rmd^3 \vw \: \frac{\Ts \dfs^2}{2 \Fs}}{x, y, \zed} + \avg{\frac{|\vdB|^2}{8 \pi}}{x, y, \zed},
	\label{eq:free_energy}
\end{align}
which is the temperature-weighted sum of (minus) the mean entropy density of species $\s$ due to the fluctuations around equilibrium and the energy of the magnetic-field perturbations. Using \cref{eq:df}, quasineutrality \cref{eq:quasineutrality}, and the identity \cref{eq:field_symmetry_step}, the free energy can alternatively be written in terms of $\hs$ as
\begin{align}
	\fenergy & = \sum_\s \avg{\int \rmd^3 \vw \: \frac{\Ts \hs^2}{2 \Fs}}{x, y, \zed} - \avg{\sum_\s \frac{\qs^2 \dens}{2 \Ts} \dphipot^2 - \frac{|\vdB|^2}{8 \pi}}{x, y, \zed} \nonumber \\
	& = \sum_\s \avg{\int \rmd^3 \vw \: \frac{\Ts}{2\Fs} \left(\hs - \frac{\qs \chiavg}{\Ts}\Fs\right)\hs }{x, y, \zed}.
	\label{eq:free_energy_h}
\end{align}
It is clear from \cref{eq:free_energy_h} that the free energy is the member of the invariant class \cref{eq:general_invariant} with weights $\weightw = - \weightu = 1$, for which both terms in \cref{eq:budget_no_gradients} vanish identically. We now show that, in a toroidal magnetic field, the free energy \cref{eq:free_energy} is in fact the \textit{only} member of the class whose budget contains no conversion terms. 

\subsubsection{Uniqueness of the free energy}
\label{sec:uniqueness_of_the_free_energy}
In order for the budget to contain no conversion terms, the right-hand side of \cref{eq:budget_no_gradients} must vanish for every possible $\hs$; we will exploit our freedom in choosing the latter. Particularly useful in this regard are `passive' distribution functions, i.e., those that do not generate any electromagnetic fields, viz., $\chi = 0$. This is equivalent to the condition
\begin{align}
	\sum_\s \qs \int \rmd^3 \vw \: \avg{\chi}{\s \vkperp} \hskperp = 0
	\label{eq:passive_orthogonality}
\end{align}
for all values of the fields $\dphipotkperp$, $\dAparkperp$, and $\dBparkperp$. Being a passive distribution therefore imposes three conditions: the velocity integrals of $\hskperp$ against the three functions $\qs \rmJ_0$, $\qs \wpar \rmJ_0$, and $\mus 2 \rmJ_1/\besselarg$, summed over species, must vanish [cf. \cref{eq:quasineutrality_fourier}, \cref{eq:amperes_law_para_fourier}, and \cref{eq:amperes_law_perp_fourier}]. It follows that any function, smooth or otherwise, whose integral against every passive distribution vanishes must be a combination of these three functions, i.e., a gyroaveraged potential of the form \cref{eq:chiavg_fourier} for some other set of fields. Conversely, since these functions are linearly independent, $\hs$ can be chosen to generate any desired combination of fields. We will make use of these properties in what follows. 

First, suppose that the $\hs$ in \cref{eq:budget_no_gradients} is passive. Then $\chiavg = 0$, and only the second term therein remains. Since the three conditions implied by \cref{eq:passive_orthogonality} can always be satisfied by a suitable choice of $\hs$ within any region of phase space, however small, this term vanishes for every passive $\hs$ only if
\begin{align}
	\wpar \ub \cdot \grad \weightw = 0,
	\label{eq:weight_constant_orbit}
\end{align}
where the derivative is taken at fixed $(\energy, \mus)$. This means that $\weightw$ must be constant along the unperturbed orbits and, for trapped particles, take the same value for both signs of $\sigma$ at the bounce points. Now, consider some arbitrary distribution function $\hs$, and add to it any passive distribution $\delta \hs$. Adding such a passive contribution leaves $\chiavg$ unchanged, while the second term of \cref{eq:budget_no_gradients} vanishes identically by \cref{eq:weight_constant_orbit}. Since the right-hand side of \cref{eq:budget_no_gradients} must vanish for both $\hs$ and $\hs + \delta \hs$, we thus require
\begin{align}
	\sum_\s \qs \avg{\int \rmd^3 \vw \: (\weightw + \weightu) \chiavg (\wpar \ub + \vds) \cdot \grad \delta \hs}{x, y, \zed} = 0
	\label{eq:passive_condition_integral}
\end{align}
for every passive $\delta \hs$. Integrating the parallel-streaming and magnetic-drift terms by parts and using \cref{eq:weight_constant_orbit}, it follows from \cref{eq:passive_orthogonality} that, at each $\vkperp$ and $\zed$,
\begin{align}
	(\weightw + \weightu) \left( \wpar \ub \cdot \grad + \rmi \vkperp \cdot \vds \right) \avg{\chi}{\s \vkperp} + \wpar (\ub \cdot \grad \weightu) \avg{\chi}{\s \vkperp} \nonumber \\
	 = \rmJ_0(\besselarg) \left( \dphipot'_{\vkperp} - \frac{\wpar \delta \closesymbol A'_{\parallel \vkperp}}{c} \right) + \frac{\mus}{\qs} \frac{2 \rmJ_1(\besselarg)}{\besselarg} \delta \closesymbol B'_{\parallel \vkperp},
	\label{eq:passive_condition}
\end{align}
for some fields $\dphipot'_{\vkperp}$, $\delta \closesymbol A'_{\parallel \vkperp}$, and $\delta \closesymbol B'_{\parallel \vkperp}$, which may themselves depend on $\vkperp$ and $\zed$, but not on velocity or species.

Since the field equations contain no parallel derivatives, and $\hs$ may be chosen freely along the field line, the fields at a given $\zed$ and their parallel derivatives there can be chosen independently. Let us first choose a purely electrostatic field that vanishes at that $\zed$, but whose parallel derivative does not. Every term on the left-hand side of \cref{eq:passive_condition} then vanishes except that in which the parallel derivative acts on the potential, leaving
\begin{align}
	(\weightw + \weightu) \wpar \rmJ_0(\besselarg) \, \ub \cdot \grad \dphipotkperp = \rmJ_0(\besselarg) \left( \dphipot'_{\vkperp} - \frac{\wpar \delta \closesymbol A'_{\parallel \vkperp}}{c} \right) + \frac{\mus}{\qs} \frac{2 \rmJ_1(\besselarg)}{\besselarg} \delta \closesymbol B'_{\parallel \vkperp}.
	\label{eq:weight_electrostatic}
\end{align}
Since the weights are independent of $\vkperp$, dividing \cref{eq:weight_electrostatic} by the factor multiplying \mbox{$\wpar (\weightw + \weightu)$} and comparing the result at two wavenumbers of different magnitude, the linear independence of the functions of velocity on the right-hand side requires that $\delta \closesymbol B'_{\parallel \vkperp} = 0$, and that the remaining coefficients are the same at both wavenumbers, leaving
\begin{align}
	\wpar (\weightw + \weightu) = c_1 + c_2 \wpar,
	\label{eq:weight_linear}
\end{align}
where $c_1$ and $c_2$ are independent of $\vkperp$, velocity, and species. Repeating this argument with a purely parallel vector potential, the left-hand side of \cref{eq:passive_condition} becomes, using \cref{eq:weight_linear},
\begin{align}
	- (\weightw + \weightu) \frac{\wpar^2}{c} \rmJ_0(\besselarg) \, \ub \cdot \grad \dAparkperp = - \left( c_1 \wpar + c_2 \wpar^2 \right) \frac{\rmJ_0(\besselarg)}{c} \, \ub \cdot \grad \dAparkperp,
\end{align}
whereas the right-hand side contains no term proportional to $\wpar^2$, and so $c_2 = 0$. Recalling that $\weightw$ may be a generalised function, the general solution of \cref{eq:weight_linear} is then
\begin{align}
	\weightw + \weightu = f(\zed) \pvalue \left( \frac{1}{\wpar} \right) + g(\zed, \mus) \, \delta(\wpar),
	\label{eq:weight_sum}
\end{align}
where $\pvalue$ denotes the principal value, and the functions $f$ and $g$ are to be determined. 

Finally, we consider the terms in \cref{eq:passive_condition} that involve the fields themselves, rather than simply their parallel derivatives. Choosing a purely electrostatic field that, together with its parallel derivative, is real at the given $\zed$, every term on the left-hand side of \cref{eq:passive_condition} is real except that due to the magnetic drifts, which is imaginary. Since all functions of velocity on the right-hand side are real, the drift term must be matched by the imaginary parts of the fields there, i.e.,
\begin{align}
	(\weightw + \weightu) \, \vkperp \cdot \vds \, \rmJ_0(\besselarg) \dphipotkperp = \rmJ_0(\besselarg) \left( \dphipot''_{\vkperp} - \frac{\wpar \delta \closesymbol A''_{\parallel \vkperp}}{c} \right) + \frac{\mus}{\qs} \frac{2 \rmJ_1(\besselarg)}{\besselarg} \delta \closesymbol B''_{\parallel \vkperp}
	\label{eq:drift_condition}
\end{align}
for some real fields $\dphipot''_{\vkperp}$, $\delta \closesymbol A''_{\parallel \vkperp}$, and $\delta \closesymbol B''_{\parallel \vkperp}$. Now, the magnetic drifts take the form [cf. \cref{eq:magnetic_drifts}]
\begin{align}
	\vkperp \cdot \vds = c_2 \wpar^2 + c_1 \wpar + c_\mu \mus + c_0,
	\label{eq:drift_decomposition}
\end{align}
where the four terms are due to the curvature, Coriolis, $\grad B$, and the combination of the centrifugal and $\exb$ drifts, respectively, while the coefficients $c_0$, $c_1$, $c_2$, and $c_\mu$ are independent of velocity [and distinct from those appearing in \cref{eq:weight_linear}]. The product of \cref{eq:weight_sum} and \cref{eq:drift_decomposition} is then
\begin{align}
	(\weightw + \weightu) \, \vkperp \cdot \vds = f \left( c_2 \wpar + c_1 \right) + \left(c_\mu \mus + c_0 \right) \left[ f \pvalue \left( \frac{1}{\wpar} \right) + g \, \delta(\wpar) \right].
	\label{eq:drift_weight_product}
\end{align}
We now compare \cref{eq:drift_condition} and \cref{eq:drift_weight_product}, noting that the left-hand side of the former is that of the latter multiplied by $\rmJ_0(\besselarg) \dphipotkperp$. The first term on the right-hand side of \cref{eq:drift_weight_product} is a polynomial in $\wpar$, while the second, involving both a principal value and a delta function, is singular at $\wpar = 0$. Since the right-hand side of \cref{eq:drift_condition} contains no such singularities, this second term must vanish for all $\mus$. At any point along the field line at which the $\grad B$ drift is non-zero, so that $c_\mu \neq 0$, this requires $f = g = 0$. In a toroidal magnetic field, the $\grad B$ drift is non-zero everywhere along the field line, except possibly at isolated points at which the field-line curvature is exactly balanced by the pressure gradient [see \cref{eq:force_balance}], and so $f$ and $g$ vanish everywhere except possibly at these points, which do not contribute to the average over $\zed$ in \cref{eq:general_invariant}. We are thus left with $\weightw = - \weightu$. Since $\weightu$ depends only on $\zed$, $\weightw$ is then independent of velocity, and \cref{eq:weight_constant_orbit} requires it to be constant along the field, viz., $\weightw = - \weightu = \text{constant}$. The invariant \cref{eq:general_invariant} is therefore proportional to the free energy \cref{eq:free_energy}, as claimed.

\subsubsection{Free-energy budget}
\label{sec:free_energy_budget}
Having shown that the free energy is the only member of the class \cref{eq:general_invariant} whose budget is free of conversion terms, we now restore the equilibrium gradients and collision terms therein. Setting $\weightw = - \weightu = 1$, the free-energy budget becomes (see \cref{app:free_energy_budget})
\begin{align}
	\frac{\rmd \fenergy}{\rmd t} = \sum_\s  \left[\Ts  \left(\frac{1}{\Lns} - \frac{3}{2\LTs}\right) \Gamma_\s + \frac{Q_\s}{\LTs} \right] - \frac{\rmd \rotation}{\rmd x} \Pi_\tor \nonumber \\
	+ \sum_\s \avg{\int \rmd^3 \vw \: \frac{\Ts \hs}{\Fs} \sum_\sprime \avgRs{C_{\s \sprime}[\hs]}}{x, y, \zed}.
	\label{eq:free_energy_budget}
\end{align}
Here, the equilibrium gradients are defined in \cref{eq:equilibrium_gradients}, and the radial particle and heat (more
precisely, energy) fluxes for each species are, respectively,
\begin{align}
	\Gamma_\s &= \avg{\int \rmd^3 \vw \: \avgr{\hs \vchi} \cdot \grad x}{x, y, \zed}, \label{eq:particle_flux} \\
	 Q_\s &= \avg{\int \rmd^3 \vw \: \energy \avgr{\hs \vchi} \cdot \grad x}{x, y, \zed}. \label{eq:heat_flux}
\end{align}
The gradient of the angular velocity $\rotation$ of the toroidal flow \cref{eq:toroidal_rotation} multiplies the radial flux of toroidal angular momentum
\begin{align}
	\Pi_\tor =  \sum_\s \avg{\int \rmd^3 \vw \: \ms \avgr{\left[ \vw \cdot \left( R^2 \grad \tor \right) + \rotation R^2 \right] \hs \vchi} \cdot \grad x}{x, y, \zed} \nonumber \\
	 - \avg{\left( \grad x \right) \cdot \left( \frac{\vdB \vdB}{4 \pi} + \frac{1}{c} \vdJ \vdA \right) \cdot \left( R^2 \grad \tor \right)}{x, y, \zed},
	\label{eq:momentum_flux}
\end{align}
which consists of the angular momentum carried by the particles, through both their peculiar velocity and the mean flow, and of the Maxwell stress together with the electromagnetic momentum carried by the current [cf. equation (222) of \cite{abel13}]. The final term in \cref{eq:free_energy_budget} is the collisional dissipation, which is non-positive by Boltzmann's $H$-theorem \citep{boltzmann96}, a property that holds also for the linearised collision operator \citep{helander05,abel13}. In a stellarator, or a non-rotating tokamak, $\rotation = 0$, and the momentum-flux term in \cref{eq:free_energy_budget} is absent.

The budget \cref{eq:free_energy_budget} has precisely the structure identified at the start of \cref{sec:restricted_invariants}. Each injection term is the product of a turbulent flux and the equilibrium gradient that drives it, while the only sink is collisional and sign-definite; nothing else can inject or dissipate free energy. In a statistically steady state, the time-averaged injection must therefore be balanced by collisional dissipation, however small the collision frequency. Since collisions typically act only at fine scales in velocity space, the free energy injected at large scales must be transferred there by the turbulence, through the nonlinear phase mixing of the distribution function by the fluctuating fields: the phase-space, or `entropy', cascade \citep{sch08,sch09,tatsuno09,plunk10,banon11}. In magnetised astrophysical plasmas, where the turbulence is often driven at scales far above the ion Larmor radius, this cascade determines how the turbulent energy is ultimately converted into heat, and how that heat is partitioned between species \citep{howes06,sch09,told15,kawazura19,nastac24,adkins25}. In magnetic-confinement fusion, by contrast, the injection terms in \cref{eq:free_energy_budget} are the turbulent fluxes themselves, multiplied by the equilibrium gradients that drive them. In a statistically steady state, the fluxes must then balance the rate at which the turbulence transfers free energy to collisional scales, so that any account of how the turbulence saturates also determines the transport it produces. This balance has been used to construct scaling theories of turbulent transport and its saturation \citep[see, e.g.,][]{barnes11,adkins22,adkins23,ivanov25,nies26,adkins26}. The absence of conversion terms is also consequential for linear theory in this context. Since the free energy is conserved by the nonlinearity, and otherwise changes only through injection and collisional dissipation, the growth rate of any linear instability is determined by the ratio of the injection to the free energy itself. Maximising this ratio over all possible distribution functions therefore yields an upper bound on the growth rate that holds for every instability of a given equilibrium, irrespective of the details of the linear dynamics \citep{helander21,helander22,plunk22}. Each of these applications rests on the same two features of \cref{eq:free_energy_budget}: the free energy is conserved by both the linear and nonlinear dynamics once sources and sinks are removed, and its budget otherwise consists solely of injection by turbulent fluxes and sign-definite collisional dissipation. As shown in \cref{sec:uniqueness_of_the_free_energy}, the free energy is the only member of the class \cref{eq:general_invariant} with these features in any toroidal magnetic field.

\subsection{Two-dimensional invariants}
\label{sec:two_dimensional_invariants}
This uniqueness of the free energy rests on two features of the linear dynamics: the parallel streaming, which forces the weight $\weightw$ to be constant along the unperturbed orbits [see \cref{eq:weight_constant_orbit}] and allows the combination $\weightw + \weightu$ to be at most a principal value in $\wpar$ [see \cref{eq:weight_sum}], and the $\grad B$ drift, which then removes this remaining freedom. Whenever the parallel streaming can be neglected, the first of these constraints is lifted, and the class \cref{eq:general_invariant} may, in principle, contain more absolute invariants. This is the case for fluctuations that do not vary along a straight magnetic field \citep[see, e.g., appendix F of][or \citealt{plunk10}]{sch09}, and, more generally, in the `quasi-two-dimensional' limit, in which the frequencies of the fluctuations, together with the magnetic-drift and diamagnetic frequencies, are large compared to the transit frequency of the particles \citep{terry82,plunk15stability,zocco18}. In either case, the dynamics at different points along the field line decouple, and the dependence of the weights $\weightw$ and $\weightu$ on $\zed$ becomes arbitrary. For simplicity, we neglect the equilibrium flow and collisions for now, returning to them at the end of this section. With these assumptions, the general budget for the invariant class reduces to [cf. \cref{eq:general_budget}]
\begin{align}
	\frac{\rmd \invariant}{\rmd t} = \sum_\s \qs \avg{\int \rmd^3 \vw \: \hs \left[ \weightw \vstar - \left( \weightw + \weightu \right) \vds \right] \cdot \grad \chiavg}{x, y, \zed},
	\label{eq:budget_2d}
\end{align}
where we have integrated the terms involving the magnetic drifts by parts in the perpendicular plane, and written the term arising from gradients of the plasma equilibrium in terms of the diamagnetic velocity
\begin{align}
	\vstar = \frac{c \Ts}{\qs B} \frac{\partial \log \Fs}{\partial x} \ub \times \grad x = - \frac{c \Ts}{\qs B} \left[ \frac{1}{\Lns} + \left( \frac{\energy}{\Ts} - \frac{3}{2} \right) \frac{1}{\LTs} \right] \ub \times \grad x.
	\label{eq:diamagnetic_velocity}
\end{align}

We now ask for which weights the right-hand side of \cref{eq:budget_2d} vanishes for every possible distribution function $\hs$, using an argument analogous to that of \cref{sec:uniqueness_of_the_free_energy}. By definition, adding to an arbitrary $\hs$ any passive $\delta \hs$ leaves $\chiavg$ unchanged, and so the change in \cref{eq:budget_2d}, which is linear in $\delta \hs$, must vanish for every passive $\delta \hs$. By \cref{eq:passive_orthogonality}, the combination $\rmi \vkperp \cdot [\weightw \vstar - (\weightw + \weightu) \vds] \avg{\chi}{\s \vkperp}$ must then be a gyroaveraged potential of the form \cref{eq:chiavg_fourier} at each $\vkperp$ and $\zed$. Following steps analogous to those leading from \cref{eq:passive_condition} to \cref{eq:weight_sum}, first with a purely electrostatic field and then with a purely parallel vector potential, this requires $\vkperp \cdot [\weightw \vstar - (\weightw + \weightu) \vds]$ to be independent of velocity and species for every $\vkperp$, i.e.,
\begin{align}
	\weightw \vstar - \left( \weightw + \weightu \right) \vds = \weightvec(\zed)
	\label{eq:2d_condition}
\end{align}
for some vector $\weightvec$ perpendicular to the magnetic field that is independent of both velocity and species. Conversely, if \cref{eq:2d_condition} holds, $\weightvec$ may be taken outside both the velocity integral and the sum over species in \cref{eq:budget_2d}, and the remaining integral can, using \cref{eq:field_symmetry_step}, be written as a total perpendicular divergence that vanishes under the perpendicular average. The condition \cref{eq:2d_condition} is therefore both necessary and sufficient for a member of the class \cref{eq:general_invariant} to be an absolute invariant of two-dimensional dynamics.\footnote{One could alternatively require that only the magnetic-drift terms in \cref{eq:budget_2d} vanish, retaining injection by the density and temperature gradients, by analogy with the free energy in \cref{sec:free_energy_budget}. The same argument then gives $(\weightw + \weightu) \vds = \weightvec(\zed)$, which is satisfied by the free energy, now weighted arbitrarily along the field, and, wherever the curvature and $\grad B$ drifts in \cref{eq:magnetic_drifts} are parallel, by weights inversely proportional to the magnetic drift. This is the case wherever the geodesic curvature vanishes, for which $\weightw + \weightu = \lambda / [\vds \cdot (\ub \times \grad x)]$ for any $\lambda(\zed)$ [cf. \cref{eq:2d_weights}], or where the contribution of the equilibrium pressure gradient to the curvature $\ub \cdot \grad \ub$ is negligible, such as at low plasma beta, for which $\weightw + \weightu = \lambda \Omegas / (\wpar^2 + \wperp^2/2)$. The injection of these additional invariants is, however, not expressible in terms of the fluxes \cref{eq:particle_flux} and \cref{eq:heat_flux}, and their collisional dissipation is not sign-definite. They therefore share none of the useful properties of the free energy discussed in \cref{sec:free_energy_budget}.}

Which weights satisfy \cref{eq:2d_condition} depends on the directions of the two drifts. The diamagnetic velocity \cref{eq:diamagnetic_velocity} is always in the binormal direction $\ub \times \grad x$, while, in the absence of an equilibrium flow, the directions of the magnetic drifts \cref{eq:magnetic_drifts} are set by the field-line curvature $\ub \cdot \grad \ub$ and the gradient of the field strength $\gperp \log B$. These are related by perpendicular equilibrium force balance
\begin{align}
	\ub \cdot \grad \ub = \gperp \log B + \frac{4 \pi}{B^2} \frac{\rmd p}{\rmd x} \grad x,
	\label{eq:force_balance}
\end{align}
where $p$ is the total equilibrium pressure. In a straight, uniform magnetic field without gradients of the plasma equilibrium, both drifts vanish, and \cref{eq:2d_condition} is satisfied by any weights: every member of the class \cref{eq:general_invariant} is then an absolute invariant. These are the infinite family of two-dimensional invariants of \citet{sch09} and \citet{plunk10}, the member with $\weightw = 0$ being the electrostatic invariant of the latter (see also \cref{sec:gyrokinetic_field_invariant}).

With both magnetic drifts and gradients of the plasma equilibrium, the binormal component of \cref{eq:2d_condition} involves the diamagnetic velocity, while its radial component involves only the radial magnetic drift $\vds \cdot \grad x$. If the latter is non-zero, the two components cannot, in general, be satisfied simultaneously, and the class contains no two-dimensional invariants. However, since the pressure gradient in \cref{eq:force_balance} is in the direction of $\grad x$, it does not contribute to the radial components of the curvature and $\grad B$ drifts, which are therefore both proportional to the geodesic curvature $[\ub \times( \ub \cdot \grad \ub)] \cdot \grad x$. The radial magnetic drift thus vanishes for all particles wherever the geodesic curvature does. This is the case, for example, at the outboard midplane of an up-down symmetric tokamak, where the drift-wave instabilities that drive turbulence are often localised \citep[see, e.g.,][]{romanelli89,biglari89,beer95thesis,plunk14itg,plunk15stability,ivanov25invariant}, and everywhere in an isodynamic field \citep{helander14}. Wherever this holds, both drifts are parallel to $\ub \times \grad x$, irrespective of the plasma pressure, and \cref{eq:2d_condition} is satisfied by the two-parameter family of weights
\begin{align}
	\weightw = \frac{\lambda - \weightu \, \vds \cdot \left( \ub \times \grad x \right)}{\left( \vds - \vstar \right) \cdot \left( \ub \times \grad x \right)},
	\label{eq:2d_weights}
\end{align}
where $\lambda$ and $\weightu$ are arbitrary functions of $\zed$, and the principal value is to be taken where the denominator vanishes. The member of this family with $\weightu = 0$ was found by \citet{plunk15stability} for drift-kinetic ions and Boltzmann electrons, and extended to include finite-Larmor-radius effects by \citet{costello25invariant}. Equation \Cref{eq:2d_weights} shows that it is in fact an invariant of the full electromagnetic system with any number of kinetic species. Like every member of \cref{eq:2d_weights}, it differs from the free energy in an important respect: it is conserved exactly even though the density and temperature gradients that drive the turbulence are present, its injection by the gradients being exactly cancelled by its conversion through the magnetic drifts. Where it is sign-definite, it can therefore be used to establish nonlinear stability \citep{plunk15stability,costello25invariant}. The member with $\lambda = 0$ and $\weightu = -1$ reduces to the free energy \cref{eq:free_energy_h} when the gradients of the plasma equilibrium vanish, and is thus its continuation to finite gradients. In their absence, \cref{eq:2d_weights} reduces to $\weightw + \weightu = \lambda / [\vds \cdot ( \ub \times \grad x )]$, which, since the curvature and $\grad B$ drifts are then parallel, satisfies \cref{eq:2d_condition} even where the geodesic curvature is non-zero; it is the combination of plasma equilibrium gradients and geodesic curvature that removes these invariants.

As promised, we now return to the role of finite equilibrium flows and collisions. In a tokamak, non-zero toroidal rotation \cref{eq:toroidal_rotation} modifies the above results in three ways. First, the magnetic drifts acquire the Coriolis, centrifugal, and equilibrium $\exb$ contributions [see \cref{eq:magnetic_drifts}]. Second, the drive by the flow shear adds to that by the density and temperature gradients [see \cref{eq:gyrokinetic_equation}], so that the derivative of the equilibrium distribution function in \cref{eq:diamagnetic_velocity} is replaced by its gyroaverage taken at fixed laboratory-frame velocity, and the diamagnetic velocity remains in the binormal direction. Third, the advection by the flow gives rise, through the terms proportional to $\weightu$, to the Reynolds and Maxwell stresses [see \cref{eq:reynolds_maxwell}]. The first two of these leave \cref{eq:2d_weights} unchanged in form wherever the full drift, including the Coriolis, centrifugal, and equilibrium $\exb$ contributions, has no radial component, because the argument leading to \cref{eq:2d_weights} relies only on the direction of the drifts, and not on their dependence on velocity. Unlike the radial magnetic drift, however, the radial components of these additional drifts are not proportional to the geodesic curvature, and so do not, in general, vanish with it. The Reynolds and Maxwell stresses, on the other hand, vanish for a rigid rotation (see \cref{app:free_energy_budget}), but not in the presence of flow shear. Since they are proportional to $\weightu$, and are not of the form of the terms in \cref{eq:budget_2d} that are removed by \cref{eq:2d_condition}, flow shear therefore removes every member with $\weightu \neq 0$, including the free energy (and, in a straight field, the electrostatic invariant). Finally, collisions add the term
\begin{align}
	\sum_\s \avg{\int \rmd^3 \vw \: \frac{\Ts}{\Fs} \left[ \weightw \hs - \left( \weightw + \weightu \right) \frac{\qs \chiavg}{\Ts} \Fs \right] \sum_\sprime \avgRs{C_{\s \sprime}[\hs]}}{x, y, \zed}
\end{align}
to the right-hand side of \cref{eq:budget_2d}, which is sign-definite only when $\weightw = - \weightu$ is a positive constant, i.e., for the free energy. Every two-dimensional invariant is therefore broken by collisions, at a rate set by the fastest collision frequency in the system. Like the two-dimensional invariants of \citet{sch09} and \citet{plunk10}, they nonetheless remain conserved on timescales short compared to the collision time, and at scales in phase space larger than those at which collisions act. 

\subsection{Other invariants}
\label{sec:other_invariants}
Taken together, the results of \cref{sec:free_energy} and \cref{sec:two_dimensional_invariants} show how the physics of a toroidal magnetic field progressively restricts the class \cref{eq:general_invariant}: the magnetic drifts and gradients of the plasma equilibrium restrict the infinite family of two-dimensional invariants to \cref{eq:2d_weights}, which exists only where the geodesic curvature vanishes, while restoring the parallel streaming leaves only the free energy. Every other member of the class therefore has a budget containing conversion terms, even in the absence of sources and sinks. As discussed at the start of \cref{sec:restricted_invariants}, this need not make such an invariant useless, provided that its conversion terms have a structure that admits a clear physical interpretation, or vanish in some physically relevant limit. We briefly discuss two further members of the class, one satisfying each of these criteria, that have already been identified in the literature.

\subsubsection{Gyrokinetic field invariant}
\label{sec:gyrokinetic_field_invariant}
The first of these is the member of the class \cref{eq:general_invariant} with $\weightw = 0$ and $\weightu = 1$, viz.,
\begin{align}
	\fieldinvariant & = -\frac{1}{2} \sum_\s  \qs \avg{\int \rmd^3 \vw \: \left( \hs - \frac{\qs \chiavg}{\Ts} \Fs \right) \chiavg}{x, y, \zed} \nonumber \\
	& = \sum_{\vkperp} \Bigg< - \sum_\s \frac{\qs^2 \dens}{2 \Ts} \left( 1 - \rmGamma_{0\s} \right) |\dphipotkperp|^2 + \left( \frac{\kperp^2}{8 \pi} + \sum_\s \frac{\betas\rmGamma_{0\s}}{8 \pi \rhos^2} \right) |\dAparkperp|^2 \nonumber \\
	& \quad + \left( 1 + \sum_\s \betas \rmGamma_{1\s} \right) \frac{|\dBparkperp|^2}{8 \pi} + \frac{1}{2} \sum_\s \qs \dens \rmGamma_{1\s} \left( \dphipotkperp \frac{\delta \closesymbol \fourier{B}^*_{\parallel\vkperp}}{B} + \fourier{\dphipot}^*_{\vkperp} \frac{\dBparkperp}{B} \right) \Bigg>_\zed,
	\label{eq:field_invariant}
\end{align}
where the second equality follows from using \cref{eq:chiavg_fourier} and the identity \cref{eq:field_symmetry_step}, and carrying out the resulting velocity integrals. Here, $\betas = 8 \pi \dens \Ts / B^2$ is the plasma beta of species $\s$, while $\rmGamma_{0\s} = \rmI_0(\besselargint) e^{-\besselargint}$ and $\rmGamma_{1\s} = [\rmI_0(\besselargint) - \rmI_1(\besselargint)] e^{-\besselargint}$, with $\besselargint = \kperp^2 \rhos^2/2$, and $\rmI_0$ and $\rmI_1$ the modified Bessel functions of the first kind \citep{abramowitz72}. This is the gyrokinetic field invariant of \citet{ivanov25invariant}, who originally defined it as the difference between the member with $\weightw = 1$ and $\weightu = 0$ and the free energy \cref{eq:free_energy_h}. As is clear from the second line of \cref{eq:field_invariant}, it depends only on the fields, and, up to the choice of the weight $\weightu(\zed)$, it is in fact the only member of the class to do so. In the electrostatic limit, the field invariant is negative-definite and, for two-dimensional fluctuations in a straight, uniform magnetic field, it reduces to the electrostatic invariant of \citet{plunk10}.

The gyrokinetic field invariant has budget (see \cref{app:field_invariant_budget})
\begin{align}
	\frac{\rmd \fieldinvariant}{\rmd t} = & \sum_\s \qs \avg{\int \rmd^3 \vw \: \chiavg \left( \wpar \ub + \vds \right) \cdot \grad \hs}{x, y, \zed} + \frac{\rmd \rotation}{\rmd x} \Pi_\perp \nonumber \\
	& - \sum_\s \qs \avg{\int \rmd^3 \vw \: \chiavg \sum_\sprime \avgRs{C_{\s \sprime}[\hs]}}{x, y, \zed},
	\label{eq:field_invariant_budget}
\end{align}
where
\begin{align}
	\Pi_\perp = & \sum_\s \avg{\int \rmd^3 \vw \: \ms \avgr{\left[ \vwperp \cdot \left( R^2 \grad \tor \right) \right] \hs \vchi} \cdot \grad x}{x, y, \zed} \nonumber \\
	& - \avg{\left( \grad x \right) \cdot \left( \frac{\vdB \vdB}{4 \pi} + \frac{1}{c} \vdJ \vdA \right) \cdot \left( R^2 \grad \tor \right)}{x, y, \zed}
	\label{eq:perpendicular_momentum_flux}
\end{align}
is the part of the toroidal angular-momentum flux \cref{eq:momentum_flux} carried by the perpendicular velocity of the particles and by the electromagnetic stresses. Unlike the free-energy budget \cref{eq:free_energy_budget}, \cref{eq:field_invariant_budget} contains no injection by the density and temperature gradients. Although the field invariant can be injected by flow shear, its budget otherwise consists solely of conversion terms arising from the parallel streaming and the magnetic drifts, together with collisions. The parallel streaming term represents the exchange between the particles and fields due to their parallel motion; for long-wavelength electrostatic fluctuations, it is the work done by the parallel electric field on the parallel current. The term due to the magnetic drifts is, in the absence of an equilibrium flow, 
\begin{align}
	&\sum_\s \qs \avg{\int \rmd^3 \vw \: \chiavg \vds \cdot \grad \hs}{x, y, \zed} \nonumber \\
	&= \sum_\s \avg{\int \rmd^3 \vw \: \ms \left( \wpar^2 \ub\cdot \grad\ub + \frac{\wperp^2}{2} \gperp \log B \right) \cdot \avgr{\hs \vchi}}{x, y, \zed},
	\label{eq:field_invariant_drifts}
\end{align}
i.e., the flux of (twice) the parallel kinetic energy of the particles along the field-line curvature, and of their perpendicular kinetic energy along the gradient of the field strength [cf. equation (2.17) of \citealt{ivanov25invariant}]. The collisional term in \cref{eq:field_invariant_budget} is not sign-definite. However, since the collision operator is self-adjoint, this term can be rewritten so that the collision operator acts on the smooth function $\Fs \chiavg$, rather than on the fluctuating distribution function $\hs$. Its magnitude is therefore set by the collision frequency multiplied by the amplitudes of $\hs$ and of the fields, independently of the fine-scale velocity structure of $\hs$. It thus vanishes as the collision frequency tends to zero, in contrast to the collisional dissipation of the free energy, which remains finite in this limit \citep{sch08,sch09,tatsuno09,kanekar15,adkins18,nastac24}.

Given that the magnetic drifts are absent from the free-energy budget \cref{eq:free_energy_budget}, the gyrokinetic-field-invariant budget \cref{eq:field_invariant_budget} provides complementary information about their role. For a single unstable mode, \citet{ivanov25invariant} used it to distinguish slab from curvature-driven instabilities, according to which of the two conversion terms dominates, and to define good and bad magnetic curvature through the sign of \cref{eq:field_invariant_drifts}. Combined with the negative-definiteness of the field invariant for electrostatic fluctuations, this showed that a broad class of electrostatic curvature-driven instabilities must be localised to regions of bad curvature, and that any instability in regions of good curvature must therefore be electromagnetic. The same budget also constrains the nonlinear saturated state. In a statistically steady state without flow shear, the time average of \cref{eq:field_invariant_budget} must vanish, so that the conversion of the field invariant by the magnetic drifts is balanced, on average, by that due to the parallel streaming, up to a collisional term that vanishes as the collision frequency tends to zero. This is a constraint on how the turbulence samples regions of good and bad curvature that does not involve the density and temperature gradients at all, and is complementary to the balance between injection and collisional dissipation in the free-energy budget \cref{eq:free_energy_budget}. Before \cite{ivanov25invariant}, the electrostatic limit of the field invariant had been used to study trapped-particle modes in stellarators \citep{helander13} and, in combination with the free energy, to obtain improved energetic bounds on the growth rates of gyrokinetic instabilities \citep{plunk23}. Since every member of the class \cref{eq:general_invariant} is a nonlinear invariant, a combination of the form $\fenergy + \Delta \fieldinvariant$, as used by \citet{plunk23}, is also one for any constant $\Delta$, irrespective of the number of kinetic species and of whether the fluctuations are electrostatic or electromagnetic. For $0 \leq \Delta \leq 1$, it is, moreover, positive-definite, being a convex combination of the free energy and the (non-negative) member with $\weightw = 1$ and $\weightu = 0$. The energetic bounds of \citet{plunk23} can thus be extended to fully electromagnetic gyrokinetics with any number of kinetic species, which we leave to future work. 

\subsubsection{Gyrokinetic helicity}
\label{sec:gyrokinetic_helicity}
Whereas the field invariant isolates the role of the magnetic drifts, we may conversely ask which invariants would survive in their absence. Recall that, in \cref{sec:uniqueness_of_the_free_energy}, the parallel streaming alone restricted the weights to satisfy \cref{eq:weight_sum}, and that it was only the $\grad B$ drift that then eliminated the principal-value part of these weights [see \cref{eq:drift_weight_product}]. In a straight, uniform magnetic field, there is no such drift, and this part survives. Setting $f = 1$ and $g = 0$ in \cref{eq:weight_sum},\footnote{The weight $g \, \delta(\wpar)$ in \cref{eq:weight_sum} gives rise to further invariants in this limit, supported on the surface $\wpar = 0$, on which the particles do not stream along the field. Like the zero-Larmor-radius invariants of \cref{app:zero_larmor_radius_invariants}, these are confined to a set of zero measure in velocity space, and we do not consider them further.} together with $\weightu = 0$ [any other constant value of $\weightu$ would simply add a multiple of the free energy \cref{eq:free_energy_h}], the corresponding member of the class \cref{eq:general_invariant} is
\begin{align}
	\helicity = \sum_\s \avg{\int \rmd^3 \vw \: \frac{\Ts}{2 \Fs} \, \pvalue \left( \frac{1}{\wpar} \right) \left( \hs - \frac{\qs \chiavg}{\Ts} \Fs \right)^2}{x, y, \zed}.
	\label{eq:helicity}
\end{align}
This is the gyrokinetic helicity of \cite{chandran26}. That it is conserved in a straight, uniform magnetic field, in the absence of gradients of the plasma equilibrium and collisions, follows straightforwardly from \cref{eq:budget_no_gradients}. The second term therein vanishes because $\wpar$ is constant along the unperturbed orbits, while the first, by \cref{eq:field_symmetry}, reduces to a total derivative in $\zed$, and therefore also vanishes.

\cite{chandran26} showed that the helicity \cref{eq:helicity} can be split into a `magnetofluid' part, involving only the fields and the low-order moments of the distribution function, and a kinetic `phase-space' part, the two exchanging helicity through the linear dynamics. The former reduces to familiar quantities encountered in a number of reduced models of Alfv\'enic plasma turbulence: the cross helicity of reduced magnetohydrodynamics (RMHD, \citealt{kadomtsev74,strauss76}) on scales above the ion Larmor radius, the magnetic helicity of electron reduced magnetohydrodynamics (ERMHD, \citealt{sch09,boldyrev13}) on scales below it, and the generalised helicity of models that retain electron inertia \citep{zocco11,adkins24,adkins25}. The gyrokinetic helicity is thus the fully kinetic generalisation of the invariants that, in these models, give rise to the helicity barrier \citep{meyrand21}. When Alfv\'enic turbulence is sufficiently `imbalanced' --- energetically dominated by fluctuations propagating in one direction along the equilibrium magnetic field --- the simultaneous conservation of the free energy \cref{eq:free_energy} and (the magnetofluid part of) the helicity \cref{eq:helicity} can prevent the imbalanced portion of the energy flux from cascading past the ion Larmor scale \citep{meyrand21,adkins24}. The resulting accumulation of energy at larger scales can instead excite ion-heating processes, changing the partition of energy between species \citep{squire22,squire23,adkins25,zhang25} in a way consistent with in-situ observations \citep{bowen24,mcintyre25,panchal25}. In the fully kinetic system, however, the magnetofluid part of the helicity is not separately conserved. \citet{chandran26} showed that it is converted into the phase-space part by the compressive fluctuations at a rate that is significant only on scales comparable to the ion Larmor radius. The phase-space helicity is not subject to the constraint that gives rise to the barrier: it can instead be transferred to sub-Larmor scales by nonlinear perpendicular phase mixing of the ion distribution function, alongside the ion entropy cascade \citep{sch08,sch09}, and ultimately dissipated by ion collisions. The gyrokinetic helicity thus provides a route by which the turbulence can circumvent the helicity barrier, potentially enhancing the turbulent heating beyond that expected from reduced models that lack this phase-space channel \citep{chandran26}.

The gyrokinetic helicity is, however, extremely fragile. Although we used the $\grad B$ drift to eliminate it in \cref{sec:uniqueness_of_the_free_energy}, almost any departure from a straight, uniform magnetic field is on its own sufficient to break the conservation thereof, as can be seen from its budget in general geometry, which is derived in \cref{app:helicity_budget}. Most obviously, the magnetic drifts give rise to a conversion term [the third in \cref{eq:helicity_budget}], in which, unlike that of the curvature drift, the contribution of the $\grad B$ drift retains the singular weight $\pvalue(1/\wpar)$. Even in the absence of magnetic drifts, the parallel acceleration of the particles by the mirror, electrostatic, and centrifugal forces causes $\wpar$ to vary along the unperturbed orbits at fixed $(\energy, \mus)$, so that the weight $\pvalue(1/\wpar)$ is not constant along them [see the fifth term in \cref{eq:helicity_budget}]; for trapped particles, $1/\wpar$ even changes sign at the bounce points. Perhaps most simply, the helicity is not conserved even in a straight magnetic field of constant strength, provided that it is sheared. The argument following \cref{eq:helicity} for its conservation relied on the first term of \cref{eq:budget_no_gradients} reducing to a total derivative in $\zed$, which, by \cref{eq:field_symmetry}, requires the fields associated with $\ub \cdot \grad \hs$ to be the parallel derivatives of those associated with $\hs$. In a sheared field, however, the perpendicular wavenumber, and hence the arguments of the Bessel functions in \cref{eq:chiavg_fourier}, vary along the field, so that this is no longer the case [the antisymmetric combination in the fourth term of \cref{eq:helicity_budget} does not vanish]. Alongside these conversion terms, the helicity is injected by the density, temperature, and flow gradients through fluxes weighted, in part, by $\pvalue(1/\wpar)$ [the first two terms in \cref{eq:helicity_budget}], which are dominated by the slowest particles, while its collisional term is not sign-definite.

The rates at which these conversion terms modify the helicity are set by the magnetic geometry. For example, the conversion due to the parallel acceleration occurs on the time taken for this acceleration to change the parallel velocity of a particle appreciably. Being proportional to $\wpar$, this time is shortest for precisely the particles with small parallel velocities that are emphasised by the weight $\pvalue(1/\wpar)$, and so the helicity that they carry is never conserved in a field whose strength varies along it, however slowly. The helicity can therefore at best be approximately conserved, and only if all of these conversion terms act on timescales long compared to those on which the turbulence evolves. In a tokamak, however, this is rarely the case: the parallel correlation length of the turbulence is often comparable to the scale on which the magnetic geometry varies (e.g., the connection length; see \citealt{barnes11,nies26,adkins26}), while the magnetic-drift frequency is comparable to the frequencies of the drift-wave instabilities that drive the turbulence. In the solar wind, the conservation of the helicity is likewise broken by the large-scale gradients associated with the radial expansion of the wind, an effect that is likely to be particularly significant in the near-Sun environment, where the field geometry changes most rapidly. Whether the helicity constrains the turbulence there, and hence whether a helicity barrier can form, therefore depends on whether this conversion is slow compared to the nonlinear evolution of the turbulence.

\section{Summary and discussion}
\label{sec:summary_and_discussion}
In this paper, we have identified the complete class of quadratic nonlinear invariants of local gyrokinetics. The nonlinearity in the gyrokinetic equation \cref{eq:gyrokinetic_equation} is advection by a velocity that is divergence-free in the plane perpendicular to the magnetic field, and that does not advect its own stream function, the gyroaveraged potential $\chiavg$. As a result, any quadratic quantity built from weighted combinations of the distribution function $\hs$ and the gyroaveraged potential $\chiavg$ in the manner of \cref{eq:general_invariant} is conserved by the nonlinearity (\cref{sec:invariant_objects}). In \cref{app:proof_necessity}, we showed that the converse is also true: every quadratic quantity averaged over the whole of phase space that is conserved by the nonlinearity is a member of this class. This necessity and sufficiency holds for fully electromagnetic gyrokinetics with any number of kinetic species, in general magnetic geometry, and in the presence of toroidal rotation (for axisymmetric geometries).

Being conserved by the nonlinearity does not, however, make an invariant useful; its usefulness is instead determined by its time derivative, or `budget', under the remaining linear terms. Demanding that this budget contain no conversion terms --- those that merely redistribute the invariant without being inherently associated with either injection or dissipation --- we showed that the free energy \cref{eq:free_energy} is the only member of the class to satisfy this in any toroidal magnetic field (\cref{sec:uniqueness_of_the_free_energy}). Notably, because the class \cref{eq:general_invariant} is complete, this result is exhaustive: the free energy is not merely a convenient choice of invariant for a toroidal plasma, but the only quadratic invariant of local gyrokinetics whose budget consists solely of injection by the turbulent fluxes and sign-definite collisional dissipation. Any further quadratic constraint on the turbulence must therefore come from members of the class whose budgets contain conversion terms, and which are thus conserved only approximately, or in particular limits. This uniqueness can be understood as a consequence of the presence of both parallel streaming and the $\grad B$ drift. Since particles stream along the magnetic field, an invariant must weight each particle in the same way at every point along its orbit, and the exchange between the particles and the fields due to the streaming must cancel; apart from the free energy, this is possible only for an invariant that weights each particle by the time it takes to stream along the field [see \cref{eq:weight_sum}]. The $\grad B$ drift, however, acts even on particles that do not move along the field, precisely those particles that such a weighting emphasises, and so rules out any such invariant, leaving only the free energy. Whenever the parallel streaming can be neglected, the constraint that it imposes is lifted, giving rise to the two-dimensional invariants discussed in \cref{sec:two_dimensional_invariants}. In a toroidal magnetic field with gradients of the plasma equilibrium, these survive only where the geodesic curvature vanishes, such as at the outboard midplane of an up-down symmetric tokamak or everywhere in an isodynamic field, where they form the two-parameter family \cref{eq:2d_weights}. This family contains the invariant of \citet{plunk15stability} and \citet{costello25invariant}, now generalised to fully electromagnetic gyrokinetics with any number of kinetic species. Finally, in \cref{sec:other_invariants}, we discussed two further potentially useful members of the class whose budgets nonetheless contain conversion terms. The first is the gyrokinetic field invariant \cref{eq:field_invariant} of \citet{ivanov25invariant}, the only member of the class that depends on the fields alone, and whose budget contains no injection by the density and temperature gradients. The second is the gyrokinetic helicity \cref{eq:helicity} of \citet{chandran26}, which is conserved in a straight, uniform magnetic field, but whose conservation is broken by almost any departure from it (e.g., magnetic shear).

For turbulence in magnetic-confinement devices, our results provide a concrete foundation for the many approaches that rely upon the free-energy budget. As discussed in \cref{sec:free_energy_budget}, the balance between the injection of free energy by the turbulent fluxes and its collisional dissipation has been used to construct scaling theories of turbulent transport and its saturation \citep[see, e.g.,][]{barnes11,adkins23,ivanov25,nies26,adkins26}. Our results show that, in a toroidal magnetic field, this is the only exact balance of its kind, with no other quadratic invariant able to supply a second, independent relation between the turbulent fluxes and their dissipation. The general budget, derived in \cref{app:general_budget}, provides a systematic way of identifying members of the class that are conserved approximately. For a given magnetic geometry and type of turbulence, one can ask which choice of weights appearing in \cref{eq:general_invariant} minimises the conversion terms relative to the rate at which the turbulence evolves, and hence which member of the class is closest to being conserved. The two-dimensional invariants \cref{eq:2d_weights} are one example of this, being conserved wherever the turbulence is localised to regions of vanishing geodesic curvature and is sufficiently quasi-two-dimensional. This suggests that arguments based on the joint conservation of several invariants, such as the dual cascades of two-dimensional gyrokinetic turbulence \citep{plunk10}, could be generalised to toroidal geometry. Even members whose conservation is broken outright can constrain the saturated state through their time-averaged budgets, as we discussed for the gyrokinetic field invariant in \cref{sec:gyrokinetic_field_invariant}.

The completeness of the class also has implications for energetic bounds and nonlinear stability. Since the free energy changes only through injection and collisional dissipation, maximising the ratio of the former to the free energy itself yields an upper bound on the growth rate of every instability of a given equilibrium \citep{helander21,helander22,plunk22}. These bounds have since been sharpened using generalised forms of the free energy, extended to include bounce-averaged electrons, further tightened, and compared with the growth rates of normal modes across a wide range of magnetic geometries \citep{plunk23,costello25,podavini25,costello25tight}. Each of these relies on a quadratic quantity whose evolution is unaffected by the nonlinearity, which must therefore be a member of the class \cref{eq:general_invariant}. Optimising over the full class thus yields the tightest bound that can be obtained in this way. The same reasoning applies to proofs of nonlinear stability. The nonlinear contribution to the evolution of a quadratic quantity is cubic in the fluctuations, and so changes sign with them, while the linear contribution does not; a quadratic functional that is non-increasing for fluctuations of arbitrary amplitude must therefore be conserved by the nonlinearity, and hence be a member of the class. The existence of a quadratic proof of nonlinear stability is thereby reduced to a linear problem: whether any positive-definite member of \cref{eq:general_invariant} has a budget that is non-positive for every distribution function. Conversely, if no such member exists, no quadratic functional can establish nonlinear stability, and any such proof must be sought amongst non-quadratic quantities. Solving this problem for particular magnetic geometries, with any number of kinetic species and including electromagnetic effects, would determine whether the stability results of \citet{plunk15stability} and \citet{costello25invariant} can be extended beyond the regions of vanishing geodesic curvature to which they are currently restricted.

To conclude, the free energy holds a special place in gyrokinetic theory not merely by convention, but because the geometry of a toroidal magnetic field singles it out as the only quadratic invariant whose budget is free of conversion terms. Every other member of the class \cref{eq:general_invariant} is either restricted to particular regions of the magnetic field or physical limits, as for the two-dimensional invariants, or has a budget containing conversion terms, as for the gyrokinetic field invariant and the gyrokinetic helicity, its usefulness then depending on the structure and rate of this conversion. The classification presented here, together with the budget of the invariant class [see \cref{eq:general_budget}], provides a systematic starting point for identifying which of these invariants constrain gyrokinetic turbulence in a given physical system, and for exploiting them in theories of its growth and nonlinear saturation.

\section*{Acknowledgements}
The authors would like to thank P.~J.~Costello, P.~Helander, and G.~G.~Plunk for helpful discussions and suggestions at various stages of this project. Generative-AI tools, principally Claude Opus 5.5 and Fable 5.1, were used to verify the algebra reported in this paper, alongside checking for errors in typesetting; we otherwise take full responsibility for its contents.

\section*{Funding}
The work of T.A. was supported in part by the Laboratory Directed Research and Development (LDRD) Program at the Princeton Plasma Physics Laboratory for the U.S. Department of Energy under Contract No. DE-AC02-09CH11466. The United States Government retains a non-exclusive, paid-up, irrevocable, world-wide license to publish or reproduce the published form of this manuscript, or allow others to do so, for United States Government purposes.

\section*{Declaration of interests}
The authors report no conflicts of interest.

\section*{Data availability}
Data sharing is not applicable to this article as no new data were created or analysed.

\newpage

\begin{appendix}

\section{Proof of necessity condition of \cref{eq:general_invariant}}
\label{app:proof_necessity}
Working in terms of the modified distribution function
\begin{align}
	\gs = \hs - \frac{\qs \chiavg}{\Ts} \Fs,
	\label{eq:g}
\end{align}
our starting point is the quadratic quantity
\begin{align}
	\invariant = \sum_\s \avg{\int \rmd^3 \vw \: \frac{\Ts}{2 \Fs} \gs \gshat}{x,y,\zed} = \sum_{\vkperp} \sum_\s \avg{\int \rmd^3 \vw \: \frac{\Ts}{2 \Fs} \gskperp^* \gshatkperp}{\zed},
	\label{eq:proof_starting_point}
\end{align}
where `$^*$' denotes the complex conjugate, and $\gshat$ is the `dual distribution' to $\gs$. The perpendicular translational invariance implied by the local limit (see \cref{sec:local_limit}) means that $\gshat$ can, without loss of generality, be written in Fourier space as
\begin{align}
	\gshatkperp = \frac{\qs \Fs}{\Ts} \sum_\sprime \qs[\sprime] \avg{\int \rmd^3 \vw' \: \kerneldual(\zed, \zed', \vkperp, \vw, \vw') \gskperp[\sprime] (\zed', \vw')}{\zed'}
	\label{eq:dual_definition}
\end{align}
for some kernel $\kerneldual$. This kernel need not be an ordinary function: it may contain delta functions, principal values, and their derivatives, and we make no assumptions about its smoothness. From the form of \cref{eq:proof_starting_point}, it is straightforward to show that this kernel may, without loss of generality, be taken to satisfy the conjugate and symmetry properties
\begin{align}
	\kerneldual(\zed, \zed', \vkperp, \vw, \vw') &= \kerneldual(\zed, \zed', -\vkperp, \vw, \vw')^*, \label{eq:kernel_conjugate} \\
	\kerneldual(\zed, \zed', \vkperp, \vw, \vw') &= \kerneldual[\sprime \s](\zed', \zed, -\vkperp, \vw', \vw), \label{eq:kernel_symmetry}
\end{align}
respectively. Similarly, the field equations \eqref{eq:quasineutrality_fourier}, \eqref{eq:amperes_law_para_fourier}, and \eqref{eq:amperes_law_perp_fourier} are linear in $\hskperp$, and therefore in $\gskperp$. The gyroaveraged potential due to some distribution function $\gs$ can therefore be written as
\begin{align}
	\avg{\chi}{\s \vkperp}(\zed, \vw) = \sum_\sprime \qs[\sprime] \int \rmd^3 \vw' \: \kernelfield(\zed, \kperp, \vw, \vw') \gskperp[\sprime](\zed, \vw'),
	\label{eq:field_kernel}
\end{align}
where the left-hand side is defined as in \cref{eq:chiavg_fourier}. The exact form of the field kernel $\kernelfield$ appearing in \cref{eq:field_kernel} can be derived from the field equations; the following proof relies only on a number of its properties which follow directly from the structure of the field equations themselves, and so we choose not to state its form here. One such property is the symmetry
\begin{align}
	\kernelfield(\zed, \kperp, \vw, \vw') = L_{\sprime \s}(\zed, \kperp, \vw', \vw),
	\label{eq:field_kernel_symmetry}
\end{align}
which follows from \cref{eq:field_symmetry} [written in Fourier space with \cref{eq:field_kernel} substituted, and noting that the two distribution functions are arbitrary].

Note that where required, we will work in terms of the velocity coordinates $\vw = (\wpar,\mus)$, with associated integral element and delta function:
\begin{align}
	\rmd^3 \vw = \frac{2\pi B}{\ms} \rmd \mus \rmd \wpar, \quad \delta(\vw - \vw') = \frac{\ms}{2 \pi B} \delta(\wpar - \wpar') \delta(\mus - \mus').
	\label{eq:velocity_element}
\end{align}
Here, the integral over gyroangle has been carried out, as is appropriate for integrands that are independent of gyroangle at fixed $\vRs$, which is the case for all integrals considered here. The reason for this change from the coordinates $\vw = (\energy,\mus,\sigma)$ in which the gyrokinetic equation \cref{eq:gyrokinetic_equation} was written is that we will consider the structure of the kernel $\kerneldual$ on the surfaces $\wpar = 0$ and $\mus = 0$, both of which are more easily expressed in $\vw = (\wpar,\mus)$ coordinates; in particular, the associated distribution functions are continuous across $\wpar = 0$ for $\mus > 0$. However, our final result \cref{eq:general_invariant} is expressed in terms of a general set of coordinates $\vw$, and therefore is independent of this choice. Indeed, the difference in the gyrokinetic equation due to this change of coordinates occurs in the parallel-streaming term, which is a linear term not treated in what follows.

Throughout the remainder of this appendix, we prove that \cref{eq:proof_starting_point} will be nonlinearly conserved by the gyrokinetic system of equations \eqref{eq:gyrokinetic_equation}, \eqref{eq:quasineutrality}, \eqref{eq:amperes_law_para}, and \eqref{eq:amperes_law_perp} only if the dual distribution function $\gshat$ is given by
\begin{align}
	\gshat = \weightw \gs - \weightu \frac{\qs \chiavg}{\Ts} \Fs + \delta^2(\vwperp) \sum_{\sprime \neq \s} \sqrt{\frac{\Ts \Ts[\sprime]}{\ms \ms[\sprime]}} \sqrt{\frac{\Fs/\Ts}{\Fs[\sprime]/\Ts[\sprime]}} \, \weightm \, \gs[\sprime] \big|_{\vwperp = 0},
	\label{eq:dual_solution}
\end{align}
for dimensionless weights $\weightw = \weightw(\zed, \vw)$, $\weightu = \weightu(\zed)$, and $\weightm = \weightm(\zed, \wpar)$, with $\weightw$ independent of gyroangle and $\weightm$ symmetric in its species labels. These weights need not be ordinary functions; in particular, $\weightw$ may contain principal values or delta functions in velocity. The final term in \cref{eq:dual_solution}, present only when there is more than one species, gives rise to a set of zero-Larmor-radius invariants: it couples different species only at $\mus = 0$, where their gyroaveraged potentials coincide. Further discussion of the nature of these invariants, and our reasons for not considering them in the main text, are given in \cref{app:zero_larmor_radius_invariants}.

The proof proceeds as follows. In \cref{app:triad_identity}, we use the fact that the nonlinear term must conserve \cref{eq:proof_starting_point} separately within each triad of interacting wavenumbers to derive an identity that the kernel $\kerneldual$ should satisfy. In \cref{app:locality_in_zed}, we use this identity to show that $\kerneldual$ is local in $\zed$ and contains no derivatives along the field line. Finally, in \cref{sec:form_of_kernel}, we use it again to determine the dependence of $\kerneldual$ on velocity, species, and wavenumber, showing that it consists of a delta function on the diagonal $\vw = \vw'$, a multiple of the field kernel $\kernelfield$, and the zero-Larmor-radius term, which together give \cref{eq:dual_solution}.

\subsection{Triad condition}
\label{app:triad_identity}
Under the action of the nonlinear term \cref{eq:nonlinear_term} alone, the rate of change of \cref{eq:proof_starting_point} is
\begin{align}
	\frac{\rmd \invariant}{\rmd t} & = \sum_\s \avg{\int \rmd^3 \vw \: \frac{\Ts}{2\Fs} \left( \partd{\gs}{t} \gshat + \gs \partd{\gshat}{t} \right)}{x,y,\zed} \nonumber \\
	& = \sum_\s \avg{\int \rmd^3 \vw \: \frac{\Ts}{\Fs} \gshat \partd{\gs}{t}}{x,y,\zed} \nonumber \\
	& = - \sum_\s \avg{\int \rmd^3 \vw \: \frac{\Ts}{\Fs} \gshat \avgRs{\vchi} \cdot \grad \gs}{x,y,\zed}.
	\label{eq:invariant_evolution_nonlinear}
\end{align}
In going from the first line to the second, we have used the symmetry of \cref{eq:proof_starting_point} under the interchange of $\gs$ and $\gshat$, while from the second to the third, we have used the gyrokinetic equation \cref{eq:gyrokinetic_equation} written in terms of $\gs$, together with \cref{eq:chi_triple_product}. In Fourier space, \cref{eq:invariant_evolution_nonlinear} becomes
\begin{align}
	\frac{\rmd \invariant}{\rmd t} & = - \sum_\s \sum_{\vkperp} \avg{\int \rmd^3 \vw \: \frac{\Ts}{\Fs} \gshatkperp \frac{c}{B} \ub \cdot \left(  \grad \chiavg  \times \grad \gs \right)_{-\vkperp}}{\zed} \nonumber \\
	& = \sum_\s \sum_{\vkperp + \vkperp' + \vkperp'' = 0} \avg{\frac{c}{B} \ub \cdot (\vkperp' \times \vkperp'') \int \rmd^3 \vw \: \frac{\Ts}{\Fs} \gshatkperp \avg{\chi}{\s \vkperp'} \gs[\s \vkperp'']}{\zed}.
	\label{eq:invariant_evolution_fourier}
\end{align}
Grouping the terms by their triads $\{\vkperp, \vkperp', \vkperp''\}$, it can also be written as
\begin{align}
	\frac{\rmd \invariant}{\rmd t} = \sum_{\{\vkperp, \vkperp', \vkperp''\}} \left[ \triad(\vkperp, \vkperp', \vkperp'') + \triad^*(\vkperp, \vkperp', \vkperp'') \right],
	\label{eq:triad_sum}
\end{align}
where
\begin{align}
	&\triad(\vkperp, \vkperp', \vkperp'') \nonumber \\
	& =\sum_{\mathrm{cyclic}} \sum_\s \avg{ \frac{c}{B} \ub \cdot (\vkperp \times \vkperp') \int \rmd^3 \vw \: \frac{\Ts}{\Fs} \gshatkperp \left( \avg{\chi}{\s \vkperp'} \gs[\s \vkperp''] - \avg{\chi}{\s \vkperp''} \gs[\s \vkperp'] \right) }{\zed},
	\label{eq:triad_identity}
\end{align}
and the sum is over cyclic permutations of wavenumbers, which leave the scalar triple product $\ub \cdot (\vkperp \times \vkperp')$ unchanged when $\vkperp + \vkperp' + \vkperp'' = 0$. We thus require that $\triad = 0$ for all $\vkperp$, $\vkperp'$, and $\vkperp''$ in order for \cref{eq:proof_starting_point} to be conserved by the nonlinear term.\footnote{To see this, consider a distribution function containing only the three modes of a single triad, together with their complex conjugates, with $\vkperp$ and $\vkperp'$ chosen to be non-collinear but otherwise generic. No other triad can then be formed from these modes, so \cref{eq:triad_sum} reduces to $\triad + \triad^* = 0$, i.e., the real part of $\triad$ must vanish. Since $\gshatkperp$ depends only on $\gskperp[\sprime]$ [see \cref{eq:dual_definition}], $\triad$ is linear in each of $\gskperp$, $\gs[\s \vkperp']$, and $\gs[\s \vkperp'']$. Multiplying $\gskperp$ by an arbitrary phase therefore multiplies $\triad$ by the same phase, and so its imaginary part must also vanish independently. Note that, in arriving at this result, we have used no properties of the kernel $\kerneldual$ other than \cref{eq:dual_definition}, \cref{eq:kernel_conjugate}, and \cref{eq:kernel_symmetry}.} 

\subsection{Locality in $\zed$}
\label{app:locality_in_zed}
We now prove that $\kerneldual$ is local in $\zed$ and contains no derivatives along the field line, viz.,
\begin{align}
	\kerneldual(\zed, \zed', \vkperp, \vw, \vw') = \kerneldual(\zed, \vkperp, \vw, \vw') \delta(\zed - \zed').
	\label{eq:kernel_local}
\end{align}
Physically, this follows from the fact that the nonlinearity \cref{eq:nonlinear_term} acts on each perpendicular plane independently: it contains no derivatives along the field, and, since the field equations are local in $\zed$, the advecting velocity $\avgRs{\vchi}$ at a given $\zed$ is determined entirely by the distribution functions at that same $\zed$. Distributions at different $\zed$ are therefore advected by velocities that can be prescribed independently of one another, and so no correlation between them can be preserved in general. The following subsections make this argument precise using \cref{eq:triad_identity}.

\subsubsection{A property of passive distributions}
\label{app:passive_distributions}
As discussed in \cref{sec:free_energy}, a distribution function is passive if it generates no fields, satisfying \cref{eq:passive_orthogonality}; since $\gs = \hs$ whenever $\chiavg = 0$, this definition applies equally to $\gs$. There, we showed that any function whose integral against every passive distribution vanishes must be a gyroaveraged potential of the form \cref{eq:chiavg_fourier}, and that a distribution function can be chosen to generate any desired combination of $\dphipotkperp$, $\dAparkperp$, and $\dBparkperp$. In particular, it can be chosen to generate only one of them, a fact that we will now exploit. 

Consider a triad of wavenumbers $\vkperp + \vkperp' + \vkperp'' = 0$ with the magnitudes $\kperp'$ and $\kperp''$ distinct, together with test distributions $\gs[\s \vkperp']$ and $\gs[\s \vkperp'']$ at $\vkperp'$ and $\vkperp''$, i.e., smooth distribution functions that we are free to choose. Suppose that some function of velocity $\gshatkperp$, smooth or otherwise, satisfies
\begin{align}
	\sum_\s \int \rmd^3 \vw \: \frac{\Ts}{\Fs} \gshatkperp \avg{\chi}{\s \vkperp'} \gs[\s \vkperp''] = 0
	\label{eq:passive_integral_to_vanish}
\end{align}
for every $\gs[\s \vkperp']$ and every passive $\gs[\s \vkperp'']$; then $\gshatkperp$ must be identically zero. To see this, note that, by \cref{eq:passive_orthogonality}, the factor multiplying $\gs[\s \vkperp'']$ in \cref{eq:passive_integral_to_vanish} must be of the form
\begin{align}
	\frac{\Ts}{\Fs} \gshatkperp \avg{\chi}{\s \vkperp'} = \qs \left( c_1 \rmJ_0'' - c_2 \rmJ_0'' \frac{\wpar}{c} + c_3 \frac{\mus}{\qs} \frac{2 \rmJ_1''}{\besselarg''} \right),
	\label{eq:passive_field_expansion}
\end{align}
where the primes here indicate the wavenumbers at which the arguments of the Bessel functions are evaluated, and $c_1$, $c_2$, and $c_3$ are species- and velocity-independent constants, which depend linearly on the fields generated by $\gs[\s \vkperp']$. Now, if $\gs[\s \vkperp']$ is chosen to generate only an electrostatic potential, then $c_i = A_i \dphipotkperp[\vkperp']$; if it is chosen to generate only a parallel magnetic vector potential, then $c_i = B_i \dAparkperp[\vkperp']$; and if it is chosen to generate only a parallel magnetic field perturbation, then $c_i = C_i \dBparkperp[\vkperp']$, for some constants $A_i$, $B_i$, and $C_i$. Dividing by the field amplitudes, \cref{eq:passive_field_expansion} then implies that, for these three choices,
\begin{align}
	\frac{\Ts}{\Fs} \gshatkperp \rmJ_0' & = \qs \left( A_1 \rmJ_0'' - A_2 \rmJ_0'' \frac{\wpar}{c} + A_3 \frac{\mus}{\qs} \frac{2 \rmJ_1''}{\besselarg''} \right), \label{eq:passive_field_expansion_phi} \\
	- \frac{\Ts}{\Fs} \gshatkperp \rmJ_0' \frac{\wpar}{c} & = \qs \left( B_1 \rmJ_0'' - B_2 \rmJ_0'' \frac{\wpar}{c} + B_3 \frac{\mus}{\qs} \frac{2 \rmJ_1''}{\besselarg''} \right), \label{eq:passive_field_expansion_apar} \\
	\frac{\Ts}{\Fs} \gshatkperp \frac{\mus}{\qs} \frac{2 \rmJ_1'}{\besselarg'} & = \qs \left( C_1 \rmJ_0'' - C_2 \rmJ_0'' \frac{\wpar}{c} + C_3 \frac{\mus}{\qs} \frac{2 \rmJ_1''}{\besselarg''} \right). \label{eq:passive_field_expansion_bpar}
\end{align}
Multiplying \cref{eq:passive_field_expansion_phi} by $-\wpar/c$, subtracting the result from \cref{eq:passive_field_expansion_apar}, and collecting powers of $\wpar$, we then have that
\begin{align}
	\wpar^2 & : \quad A_2 \rmJ_0'' = 0, \label{eq:passive_powers_of_wpar_2} \\
	\wpar^1 & : \quad (A_1 - B_2) \rmJ_0'' + A_3 \frac{\mus}{\qs} \frac{2 \rmJ_1''}{\besselarg''} = 0, \label{eq:passive_powers_of_wpar_1} \\
	\wpar^0 & : \quad B_1 \rmJ_0'' + B_3 \frac{\mus}{\qs} \frac{2 \rmJ_1''}{\besselarg''} = 0. \label{eq:passive_powers_of_wpar_0}
\end{align}
Since $\rmJ_0$ and $(\mus/\qs) 2 \rmJ_1/\besselarg$ are linearly independent functions of $\mus$, it follows that $A_2 = B_1 = B_3 = A_3 = 0$, and $A_1 = B_2$. Then,
\begin{align}
	\frac{\Ts}{\Fs} \gshatkperp \rmJ_0' = \qs A_1 \rmJ_0''.
	\label{eq:passive_reduced}
\end{align}
The right-hand sides of \cref{eq:passive_reduced} and \cref{eq:passive_field_expansion_bpar} are both smooth functions of velocity. Since $\rmJ_0$ and $(\mus/\qs) 2 \rmJ_1/\besselarg$ never vanish simultaneously ($\rmJ_0$ is unity at $\mus = 0$, and $\rmJ_0$ and $\rmJ_1$ have distinct zeros at non-zero argument), $\gshatkperp$ must itself be a smooth function of velocity. Given that $\kperp'$ and $\kperp''$ are distinct, we may therefore evaluate \cref{eq:passive_reduced} at a value of $\mus$ for which $\rmJ_0'$ vanishes but $\rmJ_0''$ is non-zero, from which it follows that $A_1 = 0$, and therefore $\gshatkperp = 0$ by continuity. Thus, there exists no non-zero function of velocity, multiplied by the gyroaveraged potential of an arbitrary distribution at one wavenumber, that is orthogonal to every passive distribution at another wavenumber of a different magnitude. We will use this result in \cref{app:reduction_to_a_single_argument_in_z} to show that the kernel vanishes for distinct $\zed$ and $\zed'$.

\subsubsection{Reduction to a single argument in $\zed$}
\label{app:reduction_to_a_single_argument_in_z}
Consider two disjoint intervals in $\zed$, which we denote $\bar{\zed}_1$ and $\bar{\zed}_2$, and a triad in which $\gs[\s \vkperp']$ and $\gs[\s \vkperp'']$ are supported (i.e., non-zero only) in $\bar{\zed}_1$, while $\gskperp$ is supported in $\bar{\zed}_2$. In the two terms of \cref{eq:triad_identity} containing $\gshat[\s \vkperp']$ or $\gshat[\s \vkperp'']$, the associated parentheses consist of products of $\gskperp$ or $\avg{\chi}{\s \vkperp}$, which are supported in $\bar{\zed}_2$, with distribution functions or potentials at $\vkperp'$ or $\vkperp''$, which are supported in $\bar{\zed}_1$. Since the field kernel appearing in \cref{eq:field_kernel} is local in $\zed$, these products must vanish identically, and the triad reduces to the single term containing $\gshatkperp$:
\begin{align}
	\sum_\s \avg{\frac{c}{B} \ub \cdot (\vkperp \times \vkperp') \int \rmd^3 \vw \: \frac{\Ts}{\Fs} \gshatkperp\left( \avg{\chi}{\s \vkperp'} \gs[\s \vkperp''] - \avg{\chi}{\s \vkperp''} \gs[\s \vkperp'] \right)}{\zed} = 0.
	\label{eq:locality_condition}
\end{align}
Note that, while $\gskperp$ is supported only in $\bar{\zed}_2$, $\gshatkperp$ need not be, owing to the dependence of $\kerneldual$ on both $\zed$ and $\zed'$; the integrand of \cref{eq:locality_condition} is nonetheless supported only in $\bar{\zed}_1$, as $\gs[\s \vkperp']$ and $\gs[\s \vkperp'']$ only have support there. 

Given that we are constructing a proof that must hold for all distribution functions, we are at liberty to choose the magnitudes $\kperp'$ and $\kperp''$ to be distinct, and $\gs[\s \vkperp'']$ to be passive, such that the second term in the parentheses of \cref{eq:locality_condition} vanishes. Multiplying $\gs[\s \vkperp'']$ by an arbitrary smooth function of $\zed$ supported in $\bar{\zed}_1$, which leaves it passive since the field equations are local in $\zed$, multiplies the integrand by the same function, and so the remaining term in the integrand of \cref{eq:locality_condition} must vanish at each $\zed$ in $\bar{\zed}_1$. Dropping the non-zero prefactor $(c/B)\ub \cdot (\vkperp \times \vkperp')$, we thus have
\begin{align}
	\sum_\s \int \rmd^3 \vw \: \frac{\Ts}{\Fs} \gshatkperp \avg{\chi}{\s \vkperp'} \gs[\s \vkperp''] = 0
\end{align}
for every $\gs[\s \vkperp']$ and every passive $\gs[\s \vkperp'']$. This is \cref{eq:passive_integral_to_vanish}, and so, by the result of \cref{app:passive_distributions}, $\gshatkperp = 0$ in $\bar{\zed}_1$. From \cref{eq:dual_definition}, this means that
\begin{align}
	\avg{\int \rmd^3 \vw' \: \kerneldual(\zed, \zed', \vkperp, \vw, \vw') \gskperp[\sprime](\zed', \vw')}{\zed'} = 0
\end{align}
for all $\zed$ in $\bar{\zed}_1$ and all $\gskperp[\sprime]$ supported in $\bar{\zed}_2$, and so the kernel vanishes whenever $\zed$ and $\zed'$ lie in disjoint intervals. It can therefore consist only of a delta function and a finite number of its derivatives \citep{hormander90}
\begin{align}
	\kerneldual(\zed, \zed', \vkperp, \vw, \vw') = \sum_{j = 0}^{J} K^{(j)}_{\s \sprime}(\zed, \vkperp, \vw, \vw') \partial_\zed^j \delta(\zed - \zed'),
	\label{eq:kernel_local_expansion}
\end{align}
for some finite $J$, which we take to be the highest order for which $K^{(J)}_{\s \sprime}$ is non-zero.

\subsubsection{Vanishing parallel derivatives}
\label{app:vanishing_parallel_derivatives}
We now prove that the only term that can be retained in \cref{eq:kernel_local_expansion} is that with $j = 0$. Consider the triad formed by the three distribution functions
\begin{align}
	\gskperp e^{\rmi c_1 \zed/\zed_0}, \quad \gs[\s \vkperp'] e^{\rmi c_2 \zed/\zed_0}, \quad \gs[\s \vkperp''] e^{\rmi c_3 \zed/\zed_0},
	\label{eq:phased_triad}
\end{align}
where $\zed_0$ is a real, non-zero parameter, $c_1$, $c_2$, and $c_3$ are real constants satisfying $c_1 + c_2 + c_3 = 0$ [all of the phases appearing in the triad \cref{eq:phased_triad} must cancel], and the test distributions $\gskperp$, $\gs[\s \vkperp']$, and $\gs[\s \vkperp'']$ are otherwise arbitrary smooth functions of $\zed$. Substituting \cref{eq:kernel_local_expansion} into \cref{eq:dual_definition}, each parallel derivative acts either on the phase or on the test distribution, the former producing a factor proportional to $1/\zed_0$. The triad \cref{eq:triad_identity} therefore becomes a polynomial in $1/\zed_0$ of degree $J$, whose leading coefficient arises only from $K^{(J)}_{\s \sprime}$ with all $J$ derivatives acting on the phase. Let
\begin{align}
	\gshatkperp^{(J)}(\zed, \vw) = \frac{\qs \Fs}{\Ts} \sum_\sprime \qs[\sprime] \int \rmd^3 \vw' \: K^{(J)}_{\s \sprime}(\zed, \vkperp, \vw, \vw') \gskperp[\sprime](\zed, \vw')
\end{align}
denote the dual of $\gskperp$ computed with this contribution alone, and similarly for $\gshat[\s \vkperp']^{(J)}$ and $\gshat[\s \vkperp'']^{(J)}$. Since the triad must vanish for all $\zed_0$, its coefficient of $\zed_0^{-J}$ must vanish. Furthermore, multiplying $\gskperp$ by an arbitrary smooth function of $\zed$ multiplies the integrand of this coefficient by the same function, and so the integrand must vanish at each $\zed$. Dropping common non-zero prefactors, the resulting condition becomes
\begin{align}
	c_1^J I_1 + c_2^J I_2 + c_3^J I_3 = 0,
	\label{eq:phase_condition}
\end{align}
where
\begin{align}
	I_1 & = \sum_\s \int \rmd^3 \vw \: \frac{\Ts}{\Fs} \gshatkperp^{(J)} \left( \avg{\chi}{\s \vkperp'} \gs[\s \vkperp''] - \avg{\chi}{\s \vkperp''} \gs[\s \vkperp'] \right), \nonumber \\
	I_2 & = \sum_\s \int \rmd^3 \vw \: \frac{\Ts}{\Fs} \gshat[\s \vkperp']^{(J)} \left( \avg{\chi}{\s \vkperp''} \gskperp - \avg{\chi}{\s \vkperp} \gs[\s \vkperp''] \right), \nonumber \\
	I_3 & = \sum_\s \int \rmd^3 \vw \: \frac{\Ts}{\Fs} \gshat[\s \vkperp'']^{(J)} \left( \avg{\chi}{\s \vkperp} \gs[\s \vkperp'] - \avg{\chi}{\s \vkperp'} \gskperp \right).
	\label{eq:ABC}
\end{align}

Substituting $c_1 = -(c_2 + c_3)$ into \cref{eq:phase_condition}, it is straightforward to show that $I_1 = I_2 = I_3 = 0$ for $J \geq 2$ and $I_1 = I_2 = I_3$ for $J = 1$. We thus consider the case of $J = 1$; the argument for $J \geq 2$ is identical, since there $I_1 = I_2 = I_3 = 0$ directly. We are again free to choose the test distributions appearing in \cref{eq:phased_triad}, and take the magnitude $\kperp''$ to be distinct from both $\kperp$ and $\kperp'$. We first assume that $\gs[\s \vkperp']$ and $\gs[\s \vkperp'']$ are passive, such that $I_1 = 0$. Then, using $I_1 = I_2$, we have that
\begin{align}
	\sum_\s \int \rmd^3 \vw \: \frac{\Ts}{\Fs} \gshat[\s \vkperp']^{(J)} \avg{\chi}{\s \vkperp} \gs[\s \vkperp''] = 0
\end{align}
for every $\gskperp$ and every passive $\gs[\s \vkperp'']$. This is \cref{eq:passive_integral_to_vanish} with the roles of $\vkperp$ and $\vkperp'$ interchanged, and so, by the result of \cref{app:passive_distributions}, we have that $\gshat[\s \vkperp']^{(J)} = 0$. Since $\gshat[\s \vkperp']^{(J)}$ depends only on $\gs[\s \vkperp']$, this holds for any passive distribution function, irrespective of $\gskperp$ and $\gs[\s \vkperp'']$. We have thus shown that the dual of any passive distribution function vanishes for $J>0$. Finally, we take $\gs[\s \vkperp'']$ to be passive, with $\gskperp$ and $\gs[\s \vkperp']$ arbitrary. Then $\gshat[\s \vkperp'']^{(J)} = 0$, so $I_3 = 0$, and, using $I_1 = I_3$,
\begin{align}
	\sum_\s \int \rmd^3 \vw \: \frac{\Ts}{\Fs} \gshatkperp^{(J)} \avg{\chi}{\s \vkperp'} \gs[\s \vkperp''] = 0
\end{align} 
for every $\gs[\s \vkperp']$ and every passive $\gs[\s \vkperp'']$. This is precisely \cref{eq:passive_integral_to_vanish}, and so again $\gshatkperp^{(J)} = 0$. Since $\gskperp$ is arbitrary, this requires $K^{(J)}_{\s \sprime} = 0$, which contradicts the definition of $J$ as the highest order for which $K^{(J)}_{\s \sprime}$ is non-zero unless $J = 0$ [where \cref{eq:phase_condition} is just the triad \cref{eq:triad_identity}, and gives no further information]. Only the leading-order term of the summation in \cref{eq:kernel_local_expansion} therefore survives. Substituting this into \cref{eq:dual_definition}, the delta function removes the average over $\zed'$, up to a factor depending only on $\zed$ that we can absorb into the definition of $\kerneldual$. The dual distribution at a given $\zed$ thus depends only on the distribution function at that same $\zed$, with no parallel derivatives, viz.,
\begin{align}
	\gshatkperp(\zed, \vw) = \frac{\qs \Fs}{\Ts} \sum_\sprime \qs[\sprime] \int \rmd^3 \vw' \: \kerneldual(\zed, \vkperp, \vw, \vw') \gskperp[\sprime](\zed, \vw').
	\label{eq:dual_local}
\end{align}

\subsection{Specific form of the kernel}
\label{sec:form_of_kernel}
Given that both $\kernelfield$ and $\kerneldual$ are local in $\zed$, we henceforth suppress the $\zed$ argument for brevity. Using both \cref{eq:field_kernel} and \cref{eq:dual_local}, consider a single contribution to the first term of the triad \cref{eq:triad_identity}:
\begin{align}
	&\sum_\s \avg{\frac{c}{B} \ub \cdot (\vkperp \times \vkperp') \int \rmd^3 \vw \: \frac{\Ts}{\Fs} \gshatkperp \avg{\chi}{\s \vkperp'} \gs[\s \vkperp''] }{\zed} \nonumber \\
	& = \sum_\s \Bigg< \frac{c}{B} \ub \cdot (\vkperp \times \vkperp') \int \rmd^3 \vw \: \frac{\Ts}{\Fs} \left(\sum_\sdbprime \qs[\sdbprime] \int \rmd^3 \vw'' \: L_{\s \sdbprime}(\kperp', \vw, \vw'') \gs[\sdbprime \vkperp'](\vw'')\right) \nonumber \\
	& \quad\quad \cdot \left(\frac{\qs \Fs}{\Ts} \sum_\sprime \qs[\sprime] \int \rmd^3 \vw' \: \kerneldual(\vkperp, \vw, \vw') \gskperp[\sprime](\vw') \right)  \gs[\s \vkperp''](\vw)\Bigg>_\zed \nonumber \\
	& = \Bigg< \frac{c}{B} \ub \cdot (\vkperp \times \vkperp') \sum_\s \sum_\sprime \sum_\sdbprime \qs \qs[\sprime] \qs[\sdbprime] \int \rmd^3 \vw \int \rmd^3 \vw' \int \rmd^3 \vw'' \nonumber \\
	& \quad\quad \cdot K_{\sdbprime \s}(\vkperp, \vw'', \vw) L_{\sdbprime \sprime}(\kperp', \vw'', \vw') \gskperp(\vw) \gs[\sprime \vkperp'](\vw') \gs[\sdbprime \vkperp''](\vw'') \Bigg>_\zed,
\end{align}
where, in the final equality, we have relabelled $\s \rightarrow \sdbprime$, $\sprime \rightarrow \s$, and $\sdbprime \rightarrow \sprime$, and similarly for the velocities. The wavenumber prefactor, sums over charges, velocity integrals, and distributions are common to all possible permutations generated by the cyclic sum appearing in \cref{eq:triad_identity}. This means that, given it must vanish pointwise in $\zed$ and for every wavenumber triad, we have:
\begin{align}
	0 = \; & K_{\sdbprime \s}(\vkperp, \vw'', \vw) L_{\sdbprime \sprime}(\kperp', \vw'', \vw') - K_{\sprime \s}(\vkperp, \vw', \vw) L_{\sprime \sdbprime}(\kperp'', \vw', \vw'') \nonumber \\
	+ \; & \kerneldual(\vkperp', \vw, \vw') L_{\s \sdbprime}(\kperp'', \vw, \vw'') - K_{\sdbprime \sprime}(\vkperp', \vw'', \vw') L_{\sdbprime \s}(\kperp, \vw'', \vw) \nonumber \\
	+ \; & K_{\sprime \sdbprime}(\vkperp'', \vw', \vw'') L_{\sprime \s}(\kperp, \vw', \vw) - K_{\s \sdbprime}(\vkperp'', \vw, \vw'') \kernelfield(\kperp', \vw, \vw').
	\label{eq:kernel_triad}
\end{align}
We will now use the identity \cref{eq:kernel_triad} to determine the behaviour of the kernel $\kerneldual$ and, in particular, where it is allowed to be singular. It will be notationally convenient to write the argument of the Bessel functions as $\besselarg = \kperp \rhos$ [see \cref{eq:chiavg_fourier}], where here $\rhos = \wperp/\Omegas$ is the Larmor radius of a particle of species $\s$ with perpendicular velocity $\wperp$ [this allows for notation such as $\rhos[\sprime]' = \wperp'/\Omegas[\sprime]$]. Note that we use this velocity-dependent definition only within the following subsections; elsewhere, $\rhos$ denotes the thermal Larmor radius, as stated in \cref{sec:nonlinear_gyrokinetics}.

\subsubsection{Smoothness away from $\wpar = \wpar'$}
\label{app:smoothness_away_from_identical_parallel_velocities}
Returning to the triad identity \cref{eq:triad_identity}, we choose the test distributions $\gskperp$ and $\gs[\s \vkperp']$ to be passive, and $\gs[\s \vkperp'']$ to be arbitrary. Then $\avg{\chi}{\s \vkperp} = \avg{\chi}{\s \vkperp'} = 0$, so the term containing $\gshat[\s \vkperp'']$ vanishes, as does one half of each of the other two terms. Since the triad must vanish at each $\zed$, we have that
\begin{align}
	\sum_\s \int \rmd^3 \vw \: \frac{\Ts}{\Fs} \left( \gshat[\s \vkperp'] \gskperp - \gshatkperp \gs[\s \vkperp'] \right) \avg{\chi}{\s \vkperp''} = 0,
\end{align}
where we have divided by the non-zero prefactor $\ub \cdot (\vkperp \times \vkperp')$. Substituting \cref{eq:dual_local} for both dual distribution functions, and relabelling $\s \leftrightarrow \sprime$ and $\vw \leftrightarrow \vw'$ in the second term, this becomes
\begin{align}
	\sum_\s \sum_\sprime \qs \qs[\sprime] & \int \rmd^3 \vw \int \rmd^3 \vw' \: \gskperp(\vw) \gs[\sprime \vkperp'](\vw') 	\label{eq:kernel_passive_pair} \\
	&\cdot \left[ \kerneldual(\vkperp', \vw, \vw') \avg{\chi}{\s \vkperp''}(\vw) - K_{\sprime \s}(\vkperp, \vw', \vw) \avg{\chi}{\sprime \vkperp''}(\vw') \right] = 0 \nonumber
\end{align}
for every passive $\gskperp$ and $\gs[\sprime \vkperp']$. This is equivalent to the condition considered in \cref{app:passive_distributions}, but now imposed on two distributions at once. Any distribution at any wavenumber $\vkperp$ can be written as a passive distribution plus a combination of three distributions that generate only $\dphipotkperp$, only $\dAparkperp$, and only $\dBparkperp$, respectively. Substituting such a decomposition into \cref{eq:kernel_passive_pair} for both distribution functions, the term in which both are passive vanishes, and every remaining term is proportional to a field generated by either $\gskperp$ or $\gs[\sprime \vkperp']$. Each such field is a velocity integral of the distribution against a combination of the three functions of velocity appearing in \cref{eq:chiavg_fourier}. The square bracket in \cref{eq:kernel_passive_pair} must therefore be a sum of terms, each of which is either one of these three functions of $\vw$ at $\vkperp$ multiplied by some function of $\vw'$, or some function of $\vw$ multiplied by one of the three functions of $\vw'$ at $\vkperp'$. In every such product, one factor is a known smooth function [i.e., one of the functions in \cref{eq:chiavg_fourier}], while the other may be singular. We henceforth call any finite sum of products of this kind `separable'.

We are free to choose $\gs[\s \vkperp'']$ to generate only one of the three fields appearing in \cref{eq:chiavg_fourier}. Substituting the potentials resulting from each of these three choices into the square bracket in \cref{eq:kernel_passive_pair} and dividing by the field amplitudes, we find that, from $\dphipot$,
\begin{align}
	\kerneldual(\vkperp', \vw, \vw') \rmJ_0(\kperp'' \rhos) - K_{\sprime \s}(\vkperp, \vw', \vw) \rmJ_0(\kperp'' \rhos[\sprime]') & = (\dots); \label{eq:kernel_passive_pair_phi} 
\end{align}
from $\dApar$,
\begin{align}
	- \kerneldual(\vkperp', \vw, \vw') \wpar \rmJ_0(\kperp'' \rhos) + K_{\sprime \s}(\vkperp, \vw', \vw) \wpar' \rmJ_0(\kperp'' \rhos[\sprime]') & = (\dots); \label{eq:kernel_passive_pair_apar} 
\end{align}
and from $\dBpar$,
\begin{align}
	\kerneldual(\vkperp', \vw, \vw') \frac{\mus}{\qs} \frac{2\rmJ_1(\kperp'' \rhos)}{\kperp'' \rhos} - K_{\sprime \s}(\vkperp, \vw', \vw) \frac{\mus[\sprime]'}{\qs[\sprime]} \frac{2\rmJ_1(\kperp'' \rhos[\sprime]')}{\kperp'' \rhos[\sprime]'} & = (\dots), \label{eq:kernel_passive_pair_bpar}
\end{align}
where we have absorbed any constants (independent of velocity or species) into the separable sums appearing on the right-hand sides of these expressions, denoted here by `$\dots$'. Adding $\wpar'$ times \cref{eq:kernel_passive_pair_phi} to \cref{eq:kernel_passive_pair_apar}, and subtracting $\rmJ_0(\kperp'' \rhos[\sprime]')$ times \cref{eq:kernel_passive_pair_bpar} from $(\mus[\sprime]'/\qs[\sprime]) 2\rmJ_1(\kperp'' \rhos[\sprime]')/\kperp'' \rhos[\sprime]'$ times \cref{eq:kernel_passive_pair_phi}, eliminates $K_{\sprime \s}(\vkperp, \vw', \vw)$, giving
\begin{align}
	(\wpar - \wpar') \rmJ_0(\kperp'' \rhos) \kerneldual(\vkperp', \vw, \vw') & = (\dots), 
	\label{eq:kernel_two_relations_phi}
\end{align}
and
\begin{align}
	\left[ \rmJ_0(\kperp'' \rhos) \frac{\mus[\sprime]'}{\qs[\sprime]} \frac{2 \rmJ_1(\kperp'' \rhos[\sprime]')}{\kperp'' \rhos[\sprime]'} - \rmJ_0(\kperp'' \rhos[\sprime]') \frac{\mus}{\qs} \frac{2 \rmJ_1(\kperp'' \rhos)}{\kperp'' \rhos} \right] \kerneldual(\vkperp', \vw, \vw') & = (\dots),
	\label{eq:kernel_two_relations_bpar}
\end{align}
respectively. In \cref{eq:kernel_two_relations_phi}, the known functions of $\vw$ in the separable terms are the three functions in \cref{eq:chiavg_fourier} at $\vkperp$, while the known functions of $\vw'$ are the five functions
\begin{align}
	\rmJ_0(\kperp' \rhos[\sprime]'), \quad \wpar' \rmJ_0(\kperp' \rhos[\sprime]'), \quad \wpar'^2 \rmJ_0(\kperp' \rhos[\sprime]'), \quad \frac{\mus[\sprime]'}{\qs[\sprime]} \frac{2 \rmJ_1(\kperp' \rhos[\sprime]')}{\kperp' \rhos[\sprime]'}, \quad \wpar' \frac{\mus[\sprime]'}{\qs[\sprime]} \frac{2 \rmJ_1(\kperp' \rhos[\sprime]')}{\kperp' \rhos[\sprime]'},
	\label{eq:five_functions}
\end{align}
which depend on the magnitude $\kperp'$, but not on $\vkperp$ or $\vkperp''$. If the kernel were an ordinary function, the separable terms would be smooth, meaning that \cref{eq:kernel_two_relations_phi} and \cref{eq:kernel_two_relations_bpar} would immediately imply that the kernel is smooth wherever either prefactor is non-zero. Here, however, the separable terms may themselves be singular, and so more work is required to constrain the form of the kernel, as follows.

Hold the wavenumber $\vkperp'$ fixed and vary the other two wavenumbers of the triad, which, since $\vkperp + \vkperp' + \vkperp'' = 0$, must change together. This leaves $\kerneldual(\vkperp', \vw, \vw')$ unchanged in \cref{eq:kernel_two_relations_phi}, while varying both the prefactor $\rmJ_0(\kperp'' \rhos)$ and the known functions of $\vw$ on the right-hand side, which depend on $\kperp''$ and $\kperp$, respectively. We also fix the two species $\s$ and $\sprime$, and integrate \cref{eq:kernel_two_relations_phi} over $\vw'$ against any smooth function $S(\vw')$ whose integrals against each of the five functions \cref{eq:five_functions} vanish.  The separable terms whose dependence on $\vw'$ is one of these five functions, and whose dependence on $\vw$ is therefore unknown, then vanish, leaving
\begin{align}
	\rmJ_0(\kperp'' \rhos) I(\vw) = c_1 \rmJ_0(\kperp \rhos) + c_2 \wpar \rmJ_0(\kperp \rhos) + c_3 \frac{\mus}{\qs} \frac{2 \rmJ_1(\kperp \rhos)}{\kperp \rhos},
	\label{eq:single_velocity_condition}
\end{align}
where
\begin{align}
	I(\vw) = \int \rmd^3 \vw' \: (\wpar - \wpar') \kerneldual(\vkperp', \vw, \vw') S(\vw')
\end{align}
is the same for every triad containing $\vkperp'$. The coefficients $c_1$, $c_2$, and $c_3$, which arise from integrating the remaining separable terms against $S(\vw')$, are independent of velocity, but may depend on the wavenumbers $\vkperp$ and $\vkperp''$. Since $\vkperp''$ may be any vector not parallel to $\vkperp'$, its magnitude $\kperp''$ can take any positive value and, for each such value, $\kperp = |\vkperp' + \vkperp''|$ varies over some interval. We now use this freedom three times to show that $I = 0$. First, consider two triads in which the two values of $\kperp''$ are chosen such that the corresponding Bessel functions $\rmJ_0(\kperp'' \rhos)$ have no common zeros, which holds unless the ratio of these values is a ratio of two zeros of $\rmJ_0$. At any velocity, at least one of these two Bessel functions is non-zero, and dividing \cref{eq:single_velocity_condition} by it shows that $I$ must be a smooth function of velocity. Next, consider a triad with $\kperp = \kperp''$, which exists whenever $\kperp'' > \kperp'/2$. Then \cref{eq:single_velocity_condition} becomes
\begin{align}
	\left[ I(\vw) - c_1 - c_2 \wpar \right] \rmJ_0(\kperp'' \rhos) = c_3 \frac{\mus}{\qs} \frac{2 \rmJ_1(\kperp'' \rhos)}{\kperp'' \rhos}.
\end{align}
At a value of $\mus$ where $\rmJ_0(\kperp'' \rhos)$ vanishes, $\rmJ_1(\kperp'' \rhos)$ does not, and so $c_3 = 0$. Then $I = c_1 + c_2 \wpar$ away from the zeros of $\rmJ_0(\kperp'' \rhos)$, and therefore everywhere, since $I$ is a smooth function. Finally, consider another triad where $\kperp$ and $\kperp''$ are distinct, and for which the constants in \cref{eq:single_velocity_condition} take some other values $c_1'$, $c_2'$, and $c_3'$. Substituting $I = c_1 + c_2 \wpar$ and collecting powers of $\wpar$, we have that
\begin{align}
	\wpar^1 & : \quad c_2 \rmJ_0(\kperp'' \rhos) = c_2' \rmJ_0(\kperp \rhos), \label{eq:integral_powers_of_wpar_1} \\
	\wpar^0 & : \quad c_1 \rmJ_0(\kperp'' \rhos) = c_1' \rmJ_0(\kperp \rhos) + c_3' \frac{\mus}{\qs} \frac{2 \rmJ_1(\kperp \rhos)}{\kperp \rhos}. \label{eq:integral_powers_of_wpar_0}
\end{align}
The three Bessel-function terms appearing in \cref{eq:integral_powers_of_wpar_1} and \cref{eq:integral_powers_of_wpar_0} are linearly independent functions of $\mus$, and we therefore conclude that $c_1 = c_2 = 0$, and so $I = 0$.

Since $I$ vanishes for every such $S(\vw')$, and the five functions \cref{eq:five_functions} are linearly independent, $(\wpar - \wpar') \kerneldual(\vkperp', \vw, \vw')$ must, as a function of $\vw'$, be a combination of these five functions, with coefficients that are (possibly singular) functions of $\vw$. The same is true with the roles of the two velocities exchanged. By \cref{eq:kernel_symmetry}, $\kerneldual(\vkperp', \vw, \vw') = K_{\sprime \s}(-\vkperp', \vw', \vw)$, and repeating the argument above for the latter kernel shows that $(\wpar - \wpar') \kerneldual(\vkperp', \vw, \vw')$ is also, as a function of $\vw$, a combination of the same five functions evaluated for species $\s$. These two statements are consistent only if each coefficient in the first is itself a combination of the same five functions of $\vw$, as can be seen by integrating over $\vw'$ against a smooth function that isolates any one of these coefficients. Thus, $(\wpar - \wpar') \kerneldual(\vkperp', \vw, \vw')$ is a finite sum of products of known smooth functions of $\vw$ and $\vw'$, with constant coefficients. Since $\vkperp'$ is arbitrary, we may relabel it as $\vkperp$, and so
\begin{align}
	\kernelproduct(\vkperp, \vw, \vw') = (\wpar - \wpar') \kerneldual(\vkperp, \vw, \vw')
	\label{eq:kernel_product}
\end{align}
is a smooth function, even though $\kerneldual$ itself need not be. This is the key result of this section: the kernel $\kerneldual$ is a smooth function away from $\wpar = \wpar'$. Any singular contributions to $\kerneldual$, such as the delta function appearing in \cref{eq:dual_solution}, must therefore be located on this surface.

\subsubsection{Singular contributions}
\label{app:singular_contributions}
We now determine the form of the singular contributions to $\kerneldual$. By the definition of $\kernelproduct$ \cref{eq:kernel_product}, the difference $\kerneldual - \kernelproduct \pvalue[1/(\wpar - \wpar')]$, where $\pvalue$ denotes the principal value, vanishes when multiplied by $\wpar - \wpar'$, and must therefore be proportional to $\delta(\wpar - \wpar')$, viz.,
\begin{align}
	\kerneldual(\vkperp, \vw, \vw') = \kernelproduct(\vkperp, \vw, \vw') \: \pvalue \left(\frac{1}{\wpar - \wpar'}\right) + \kerneldelta(\vkperp, \wpar', \mus, \mus[\sprime]')  \delta(\wpar - \wpar'),
	\label{eq:kernel_singular_decomposition}
\end{align}
where $\kerneldelta$ need not be a smooth function. The first term is singular only where $\kernelproduct$ is non-zero at $\wpar = \wpar'$. These two terms are constrained by the relation \cref{eq:kernel_two_relations_bpar}. Substituting \cref{eq:kernel_singular_decomposition} into the latter, we have that
\begin{align}
	\bracketterm \kernelproduct \pvalue \left(\frac{1}{\wpar - \wpar'}\right) + \bracketterm \kerneldelta \delta(\wpar - \wpar') = (\dots),
	\label{eq:kernel_singular_substitution}
\end{align}
where `$\dots$' once again denotes separable terms, and we have defined, for brevity,
\begin{align}
	\bracketterm(\kperp'', \mus, \mus[\sprime]') = \rmJ_0(\kperp'' \rhos) \frac{\mus[\sprime]'}{\qs[\sprime]} \frac{2 \rmJ_1(\kperp'' \rhos[\sprime]')}{\kperp'' \rhos[\sprime]'} - \rmJ_0(\kperp'' \rhos[\sprime]') \frac{\mus}{\qs} \frac{2 \rmJ_1(\kperp'' \rhos)}{\kperp'' \rhos}.
	\label{eq:bracket_definition}
\end{align} 
However, neither a principal value nor a delta function in $\wpar - \wpar'$ can be balanced by separable terms. To see this, hold $\wpar - \wpar'$ fixed, and integrate both sides over the remaining variables $\wpar'$, $\mus$, and $\mus[\sprime]'$ against an arbitrary smooth function thereof. Each (separable) product on the right-hand side then gives a smooth function of $\wpar - \wpar'$: one factor in each product is smooth, and changing $\wpar - \wpar'$ simply shifts the argument of that factor. The left-hand side, however, gives the sum of a smooth function with both the principal value and delta function appearing in \cref{eq:kernel_singular_substitution} multiplied by the integral of $\bracketterm \kernelproduct $ at $\wpar  = \wpar'$ and of $\bracketterm \kerneldelta$, respectively. Such a function is smooth only if both of these integrals vanish, and, since the smooth function that we integrated against is arbitrary, it follows that
\begin{align}
    \bracketterm \kernelproduct \big|_{\wpar = \wpar'} = 0, \quad \bracketterm \kerneldelta = 0,
	\label{eq:prefactor_conditions}
\end{align}
for every $\kperp''$, which can take any positive value at fixed $\vkperp$. Both singular terms in \cref{eq:kernel_singular_decomposition} can therefore only be non-zero where $\bracketterm$ vanishes, at every $\kperp''$. Expanding the Bessel functions for small argument, we find that
\begin{align}
	\bracketterm = \left( \frac{\mus[\sprime]'}{\qs[\sprime]} - \frac{\mus}{\qs} \right) + \frac{\kperp''^2}{8} \left[ \frac{\mus}{\qs} \left( \rhos^2 + 2 \rhos[\sprime]'^2 \right) - \frac{\mus[\sprime]'}{\qs[\sprime]} \left( \rhos[\sprime]'^2 + 2 \rhos^2 \right) \right] + \order{\kperp''^4}.
	\label{eq:prefactor_expansion}
\end{align}
The zeroth-order term vanishes only if $\mus/\qs = \mus[\sprime]'/\qs[\sprime]$, for which, using $\rhos^2 = (2c^2/B)(\ms/\qs)(\mus/\qs)$, the second-order term reduces to
\begin{align}
	\frac{\kperp''^2}{8} \frac{\mus}{\qs} \left( \rhos[\sprime]'^2 - \rhos^2 \right) = \frac{c^2 \kperp''^2}{4 B} \left( \frac{\mus}{\qs} \right)^2 \left( \frac{\ms[\sprime]}{\qs[\sprime]} - \frac{\ms}{\qs} \right).
\end{align}
For $\s = \sprime$, the zeroth-order condition alone gives $\mus = \mus'$. For $\s \neq \sprime$, we assume that no two species share the same charge-to-mass ratio, in which case both orders vanish only at $\mus = \mus[\sprime]' = 0$. At any other pair of velocities, $\bracketterm$ is non-zero throughout some small region around them for a sufficiently small $\kperp''$, and so, by \cref{eq:prefactor_conditions}, both of the factors multiplying $\bracketterm$ vanish there. In particular, the first is smooth and vanishes everywhere on the surface $\wpar = \wpar'$ [except possibly on the line $\mus = \mus'$ (for $\s = \sprime$) or at the point $\mus = \mus[\sprime]' = 0$ (for $\s \neq \sprime$), but, by continuity, it must vanish there as well]. A smooth function that vanishes at $\wpar = \wpar'$ is $\wpar - \wpar'$ multiplied by another smooth function, and so the principal value in the first term of \cref{eq:kernel_singular_decomposition} is not singular; it is simply the function
\begin{align}
	\kernelremainder(\vkperp, \vw, \vw') = \frac{\kernelproduct(\vkperp, \vw, \vw')}{\wpar - \wpar'},
\end{align}
that is smooth everywhere, including at $\mus = \mus[\sprime]' = 0$. In other words, the kernel contains no principal value in $\wpar - \wpar'$, and can therefore be written as
\begin{align}
	\kerneldual(\vkperp, \vw, \vw') = \kernelremainder(\vkperp, \vw, \vw') + \kerneldelta(\vkperp, \wpar', \mus, \mus[\sprime]')  \delta(\wpar - \wpar').
	\label{eq:kernel_singular_decomposition_smooth}
\end{align}
The remaining singular contributions are thus contained in $\kerneldelta$, whose form we now determine. 

For $\s = \sprime$, the above has shown that $\kerneldelta$ is only non-zero for $\mus = \mus'$. In this case, $\bracketterm$ vanishes at $\mus = \mus'$ for every $\kperp''$, and is therefore $\mus - \mus'$ multiplied by a smooth function. Since this function is non-zero for sufficiently small $\kperp''$, the second condition in \cref{eq:prefactor_conditions} implies that $(\mus - \mus') \kerneldelta = 0$. By the same property of delta functions used to obtain \cref{eq:kernel_singular_decomposition}, $\kerneldelta$ is then proportional to $\delta(\mus - \mus')$, with a coefficient that depends only on $\vkperp$, $\wpar'$, and $\mus'$. Together with the delta function already present in \cref{eq:kernel_singular_decomposition_smooth}, their product is a delta function in velocity [see \cref{eq:velocity_element}], which we write as
\begin{align}
	\frac{\Ts}{\qs^2 \Fs} \weightw(\vkperp, \vw) \delta(\vw - \vw'),
\end{align}
where $\weightw$ need not be smooth; it may, for example, contain principal values or delta functions. For $\s \neq \sprime$, $\kerneldelta$ is non-zero only at $\mus = \mus[\sprime]' = 0$. Since $\kerneldelta$ does not depend on $\kperp''$, the coefficient of each power of $\kperp''$ in the second condition in \cref{eq:prefactor_conditions} must vanish independently. At zeroth order, $(\mus[\sprime]'/\qs[\sprime] - \mus/\qs) \kerneldelta = 0$. Taking $\mus/\qs - \mus[\sprime]'/\qs[\sprime]$ and $\mus/\qs + \mus[\sprime]'/\qs[\sprime]$ as independent variables in place of $\mus$ and $\mus[\sprime]'$, this condition implies that $\kerneldelta$ is proportional to a delta function in the first. Since $\kerneldelta$ is non-zero only at $\mus = \mus[\sprime]' = 0$, its dependence on the second must then consist of a delta function and a finite number of its derivatives \citep{hormander90}, viz.,
\begin{align}
	\kerneldelta = \delta \left( \frac{\mus}{\qs} - \frac{\mus[\sprime]'}{\qs[\sprime]} \right) \sum_{j = 0}^{n} c_j \, \delta^{(j)} \left( \frac{\mus}{\qs} + \frac{\mus[\sprime]'}{\qs[\sprime]} \right),
\end{align}
where $\delta^{(j)}$ denotes the $j$-th derivative of the delta function, and the coefficients $c_j$ need not be smooth. Note that these coefficients are distinct from those appearing in \cref{eq:single_velocity_condition}, and may depend on both $\vkperp$ and $\wpar$. At second order, using \cref{eq:prefactor_expansion}, the second condition in \cref{eq:prefactor_conditions} becomes
\begin{align}
	\frac{c^2}{16 B} \left( \frac{\ms[\sprime]}{\qs[\sprime]} - \frac{\ms}{\qs} \right) \delta \left( \frac{\mus}{\qs} - \frac{\mus[\sprime]'}{\qs[\sprime]} \right) \sum_{j = 2}^{n} j (j - 1) c_j \, \delta^{(j - 2)} \left( \frac{\mus}{\qs} + \frac{\mus[\sprime]'}{\qs[\sprime]} \right) = 0,
\end{align}
meaning that, since we are assuming that all species have different charge-to-mass ratios, $c_j = 0$ for $j \geq 2$. Collecting these results, our expression for the kernel \cref{eq:kernel_singular_decomposition_smooth} becomes
\begin{align}
	\kerneldual(\vkperp, \vw, \vw')
	&=  \delta_{\s \sprime} \frac{\Ts}{\qs^2 \Fs} \weightw(\vkperp, \vw) \delta(\vw - \vw') + \kernelremainder(\vkperp, \vw, \vw') 	\label{eq:kernel_singular_decomposition_c1c2} \\
	& \hspace{-2cm} + (1 - \delta_{\s \sprime}) \, \delta(\wpar - \wpar') \, \delta \left( \frac{\mus}{\qs} - \frac{\mus[\sprime]'}{\qs[\sprime]} \right) \left[ c_0 \, \delta \left( \frac{\mus}{\qs} + \frac{\mus[\sprime]'}{\qs[\sprime]} \right) + c_1 \, \delta' \left( \frac{\mus}{\qs} + \frac{\mus[\sprime]'}{\qs[\sprime]} \right) \right]. \nonumber
\end{align}

Further constraints on the form of \cref{eq:kernel_singular_decomposition_c1c2} come from substituting it into the triad identity \cref{eq:triad_identity}. Since each singular part in \cref{eq:kernel_singular_decomposition_c1c2} is a delta function in the difference between the parallel velocities of the two arguments of the kernel, and the field kernels are smooth, only the second and third terms of \cref{eq:kernel_triad}, in which the kernel has arguments $\vw$ and $\vw'$, contain delta functions in $\wpar - \wpar'$. Therefore, the coefficient of $\delta (\wpar - \wpar')$ in 
\begin{align}
	\kerneldual(\vkperp', \vw, \vw') L_{\s \sdbprime}(\kperp'', \vw, \vw'') - K_{\sprime \s}(\vkperp, \vw', \vw) L_{\sprime \sdbprime}(\kperp'', \vw', \vw'')
\end{align}
must vanish identically. We multiply this by $\qs[\sdbprime] \gs[\sdbprime \vkperp''](\vw'')$, sum over $\sdbprime$, and integrate over $\vw''$, choosing $\gs[\sdbprime \vkperp'']$ to generate only one of the three fields. By \cref{eq:field_kernel}, the field kernels then become gyroaveraged potentials which, after dividing by the field amplitude, are the corresponding functions in \cref{eq:chiavg_fourier} at $\vkperp''$. For $\s = \sprime$, choosing in turn only $\dphipotkperp[\vkperp'']$ and only $\dBparkperp[\vkperp'']$ gives
\begin{align}
	\left[ \weightw(\vkperp', \vw) - \weightw(\vkperp, \vw) \right] \rmJ_0(\kperp'' \rhos) &= 0, \\
    \left[ \weightw(\vkperp', \vw) - \weightw(\vkperp, \vw) \right] \frac{\mus}{\qs} \frac{2 \rmJ_1(\kperp'' \rhos)}{\kperp'' \rhos} &= 0.
\end{align}
Since these two Bessel-function terms never vanish simultaneously, $\weightw(\vkperp', \vw) = \weightw(\vkperp, \vw)$ for any two non-collinear wavenumbers, and hence, via a third wavenumber chosen to be collinear with neither, for any two wavenumbers. Thus, the weight $\weightw$ is independent of wavenumber, viz., $\weightw = \weightw(\vw)$. For $\s \neq \sprime$, \cref{eq:kernel_symmetry} gives $K_{\sprime \s}(\vkperp, \vw', \vw) = \kerneldual(-\vkperp, \vw, \vw')$, whose singular part is given by \cref{eq:kernel_singular_decomposition_c1c2} with the constants $c_j$ evaluated at $-\vkperp$. Choosing $\gs[\sdbprime \vkperp'']$ to generate only $\dphipotkperp[\vkperp'']$, the coefficient of $\delta(\wpar - \wpar') \delta(\mus/\qs - \mus[\sprime]'/\qs[\sprime])$ is then
\begin{align}
	\sum_{j = 0}^{1} \left[ c_j(\vkperp') \rmJ_0(\kperp'' \rhos) - c_j(-\vkperp) \rmJ_0(\kperp'' \rhos[\sprime]') \right] \delta^{(j)} \left( \frac{\mus}{\qs} + \frac{\mus[\sprime]'}{\qs[\sprime]} \right) = 0.
\end{align}
Expanding the Bessel functions about zero Larmor radius and using the identity $f(x) \delta'(x) = f(0) \delta'(x) - f'(0) \delta(x)$, the coefficients of $\delta'$ and $\delta$ give
\begin{align}
	c_1(\vkperp') - c_1(-\vkperp) & = 0, \label{eq:coefficients_wavenumber} \\
	c_0(\vkperp') - c_0(-\vkperp) & = - \frac{c^2 \kperp''^2}{4 B} \left( \frac{\ms}{\qs} - \frac{\ms[\sprime]}{\qs[\sprime]} \right) c_1.
	\label{eq:coefficients_zero}
\end{align}
The first of these shows that $c_1$ is independent of wavenumber. Exchanging $\vkperp' \leftrightarrow -\vkperp$ in the second, which leaves $\kperp''$ unchanged, reverses the sign of its left-hand side but not of its right-hand side, and so $c_1 = 0$ and $c_0$ is independent of wavenumber. By \cref{eq:kernel_symmetry}, $c_0$ is also symmetric in $\s$ and $\sprime$. Then, since $\delta(\mus/\qs - \mus[\sprime]'/\qs[\sprime]) \delta(\mus/\qs + \mus[\sprime]'/\qs[\sprime]) \propto \delta^2(\vwperp) \delta^2(\vwperp')$ with a constant of proportionality that must be symmetric in $\s$ and $\sprime$, we may write the kernel \cref{eq:kernel_singular_decomposition_c1c2} as
\begin{align}
	\kerneldual(\vkperp, \vw, \vw')
	&= \delta_{\s \sprime} \frac{\Ts}{\qs^2 \Fs} \weightw(\vw) \delta(\vw - \vw') + \kernelremainder(\vkperp, \vw, \vw') \label{eq:kernel_singular_final} \\
	& \hspace{-1cm} + (1 - \delta_{\s \sprime}) \frac{\Ts \Ts[\sprime]}{\qs \qs[\sprime] \sqrt{\ms \ms[\sprime] \Fs \Fs[\sprime]'}} \, \weightm(\wpar) \, \delta(\wpar - \wpar') \, \delta^2(\vwperp) \, \delta^2(\vwperp'), \nonumber
\end{align}
where $\Fs[\sprime]'$ denotes $\Fs[\sprime]$ evaluated at $\vw'$.

\subsubsection{Determining the remainder}
\label{app:determining_the_remainder}
The first and third terms in \cref{eq:kernel_singular_final} are both individually conserved [see \cref{sec:invariant_objects} and \cref{app:zero_larmor_radius_invariants}, respectively], and the linearity of \cref{eq:kernel_triad} therefore implies that the remainder term $\kernelremainder$ satisfies this condition on its own. We may thus replace $\kerneldual$ by $\kernelremainder$ in \cref{eq:kernel_triad} and, since $\kernelremainder$ is a smooth function, evaluate it at coincident velocities.

We first consider the diagonal of $\kernelremainder$. Setting $\s = \sprime = \sdbprime$ and $\vw = \vw' = \vw''$ in \cref{eq:kernel_triad} gives
\begin{align}
	0 = \; & R_{\s \s}(\vkperp, \vw, \vw) \left[ L_{\s \s}(\kperp', \vw, \vw) - L_{\s \s}(\kperp'', \vw, \vw) \right] \nonumber \\
	+ \; & R_{\s \s}(\vkperp', \vw, \vw) \left[ L_{\s \s}(\kperp'', \vw, \vw) - L_{\s \s}(\kperp, \vw, \vw) \right] \nonumber \\
	+ \; & R_{\s \s}(\vkperp'', \vw, \vw) \left[ L_{\s \s}(\kperp, \vw, \vw) - L_{\s \s}(\kperp', \vw, \vw) \right].
	\label{eq:remainder_diagonal}
\end{align}
For a triad with $\kperp' = \kperp''$, this becomes
\begin{align}
	\left[ R_{\s \s}(\vkperp', \vw, \vw) - R_{\s \s}(\vkperp'', \vw, \vw) \right] \left[ L_{\s \s}(\kperp', \vw, \vw) - L_{\s \s}(\kperp, \vw, \vw) \right] = 0.
	\label{eq:remainder_diagonal_reduced}
\end{align}
At each velocity, one of the two brackets in \cref{eq:remainder_diagonal_reduced} must vanish. If $\kperp$ and $\kperp'$ are distinct, the second bracket is non-zero at almost all velocities, since $L_{\s \s}(\kperp, \vw, \vw)$ varies with $\kperp$, and so the first bracket must vanish there; by continuity, it then vanishes at all velocities. Thus, $R_{\s \s}(\vkperp, \vw, \vw) = R_{\s \s}(\kperp, \vw, \vw)$, i.e., on the diagonal, $\kernelremainder$ depends only on the magnitude of the wavenumber. Next, set $\sprime = \s$ and $\vw' = \vw$ in \cref{eq:kernel_triad}, and consider a triad with $\kperp = \kperp'$. By the above, the second and third terms cancel, as do the fifth and sixth, leaving
\begin{align}
	\left[ R_{\sdbprime \s}(\vkperp, \vw'', \vw) - R_{\sdbprime \s}(\vkperp', \vw'', \vw) \right] L_{\sdbprime \s}(\kperp, \vw'', \vw) = 0.
\end{align}
Since the field kernel is non-zero at almost all velocities, the first bracket must vanish there, and so, by continuity, at all velocities. Thus, $\kernelremainder(\vkperp, \vw, \vw')$ depends only on $\kperp$, and the symmetry property \cref{eq:kernel_symmetry} gives
\begin{align}
	\kernelremainder(\kperp, \vw, \vw') = R_{\sprime \s}(\kperp, \vw', \vw).
	\label{eq:remainder_symmetry}
\end{align}
To relate $\kernelremainder$ to the field kernel, consider a triad with $\kperp' = \kperp''$, and replace $(\sprime, \vw')$ by $(\s, \vw)$ and $(\sdbprime, \vw'')$ by $(\sprime, \vw')$ in \cref{eq:kernel_triad}. Using \cref{eq:field_kernel_symmetry} and \cref{eq:remainder_symmetry}, we find that
\begin{align}
	0 = \; & \left[ \kernelremainder(\kperp, \vw, \vw') - R_{\s \s}(\kperp, \vw, \vw) + R_{\s \s}(\kperp', \vw, \vw) \right] \kernelfield(\kperp', \vw, \vw') \nonumber \\
	+ \; & \left[ L_{\s \s}(\kperp, \vw, \vw) - L_{\s \s}(\kperp', \vw, \vw) - \kernelfield(\kperp, \vw, \vw') \right] \kernelremainder(\kperp', \vw, \vw').
\end{align}
Wherever $\kernelfield(\kperp', \vw, \vw') \neq 0$, this can be rearranged to give
\begin{align}
	&\kernelremainder(\kperp, \vw, \vw') - R_{\s \s}(\kperp, \vw, \vw) \nonumber \\
	& = \frac{\kernelremainder(\kperp', \vw, \vw')}{\kernelfield(\kperp', \vw, \vw')} \left[ \kernelfield(\kperp, \vw, \vw') - L_{\s \s}(\kperp, \vw, \vw) \right] \nonumber \\
	& \quad - R_{\s \s}(\kperp', \vw, \vw) + \frac{\kernelremainder(\kperp', \vw, \vw')}{\kernelfield(\kperp', \vw, \vw')} L_{\s \s}(\kperp', \vw, \vw).
	\label{eq:remainder_ratio}
\end{align}
The left-hand side depends only on $\kperp$, while the ratio multiplying the square bracket, as well as the final two terms on the right-hand side, depend only on $\kperp'$. For fixed $\kperp'$, $\kperp$ can take any value up to $2 \kperp'$, over which the square bracket in \cref{eq:remainder_ratio} varies, and so both the ratio and the sum of the final two terms must be independent of $\kperp'$. By continuity in velocity, we may therefore write
\begin{align}
	\kernelremainder(\kperp, \vw, \vw') & = - V_{\s \sprime}(\vw, \vw') \kernelfield(\kperp, \vw, \vw'), \label{eq:remainder_form} \\
	R_{\s \s}(\kperp, \vw, \vw) & = - V_{\s \sprime}(\vw, \vw') L_{\s \s}(\kperp, \vw, \vw) + W_{\s \sprime}(\vw, \vw').
	\label{eq:remainder_form_diagonal}
\end{align}
The left-hand side of \cref{eq:remainder_form_diagonal} does not depend on $(\sprime, \vw')$. Evaluating it for two different choices of $(\sprime, \vw')$, and using the fact that $L_{\s \s}(\kperp, \vw, \vw)$ is a non-constant function of $\kperp$, gives $V_{\s \sprime}(\vw, \vw') = V_\s(\vw)$ and $W_{\s \sprime}(\vw, \vw') = W_\s(\vw)$. Substituting \cref{eq:remainder_form} into \cref{eq:remainder_symmetry} and using \cref{eq:field_kernel_symmetry} then gives
\begin{align}
	\left[ V_\s(\vw) - V_\sprime(\vw') \right] \kernelfield(\kperp, \vw, \vw') = 0,
\end{align}
so that $V_\s(\vw) = V_\sprime(\vw')$ wherever the field kernel is non-zero. Since this holds for all species and velocities, $V_\s(\vw)$ must be a constant, which we henceforth denote $\weightu$. Setting $\sprime = \s$ and $\vw' = \vw$ in \cref{eq:remainder_form} and comparing the result with \cref{eq:remainder_form_diagonal} then gives $W_\s = 0$, and so
\begin{align}
	\kernelremainder(\kperp, \vw, \vw') = - \weightu \kernelfield(\kperp, \vw, \vw').
	\label{eq:remainder_final}
\end{align}
Substituting \cref{eq:remainder_final} into \cref{eq:kernel_singular_final}, the final form for the kernel is
\begin{align}
	\kerneldual(\kperp, \vw, \vw')
	&= \delta_{\s \sprime} \frac{\Ts}{\qs^2 \Fs} \weightw(\vw) \delta(\vw - \vw') - \weightu \kernelfield(\kperp, \vw, \vw') \label{eq:kernel_final} \\
	& \hspace{-1cm} + (1 - \delta_{\s \sprime}) \frac{\Ts \Ts[\sprime]}{\qs \qs[\sprime] \sqrt{\ms \ms[\sprime] \Fs \Fs[\sprime]'}} \, \weightm(\wpar) \, \delta(\wpar - \wpar') \, \delta^2(\vwperp) \, \delta^2(\vwperp'). \nonumber
\end{align}
Substituting this into \cref{eq:dual_local}, and using the definition of the field kernel \cref{eq:field_kernel}, gives the dual distribution function \cref{eq:dual_solution}, completing our proof of the necessity condition of \cref{eq:general_invariant}.

\section{Zero-Larmor-radius invariants}
\label{app:zero_larmor_radius_invariants}
Substituting the final term of \cref{eq:dual_solution} into \cref{eq:proof_starting_point}, and carrying out the integral over perpendicular velocities using the delta function, we find that it contributes a term of the form
\begin{align}
	\sum_{\s < \sprime} \avg{\int_{-\infty}^{\infty} \rmd \wpar \: \weightm \frac{\Ts \Ts[\sprime]}{\sqrt{\ms \ms[\sprime] \Fs \Fs[\sprime]}} \, \gs \gs[\sprime] \Big|_{\vwperp = 0}}{x, y, \zed}
	\label{eq:zlr_term}
\end{align}
to the invariant, where $\gs$ is given by \cref{eq:g}, and we have combined the $(\s, \sprime)$ and $(\sprime, \s)$ contributions using the symmetry of $\weightm$. Note that since the guiding centre and particle positions coincide at $\vwperp = 0$, the two distribution functions appearing in \cref{eq:zlr_term} are evaluated at the same spatial position.

The conservation of \cref{eq:zlr_term} follows in the same way as that of the first term in \cref{eq:general_invariant}. To see this, note that at $\vwperp = 0$, the gyroaverage is trivial, and \cref{eq:chiavg_fourier} reduces to $\chiavg = \dphipot - \wpar \dApar/c$ as the term proportional to $\mus$ vanishes. The gyroaveraged potential, and therefore the velocity $\avgRs{\vchi}$, is thus the same for all species at a given $\wpar$. Then, for each pair of species, under the evolution of the nonlinear term \cref{eq:nonlinear_term} alone, we have:
\begin{align}
	& \frac{\rmd}{\rmd t} \avg{\int \rmd \wpar \: \weightm \frac{\Ts \Ts[\sprime]}{\sqrt{\ms \ms[\sprime] \Fs \Fs[\sprime]}} \, \gs \gs[\sprime] \Big|_{\vwperp = 0}}{x, y, \zed} \nonumber \\
	& = - \avg{\int \rmd \wpar \: \weightm \frac{\Ts \Ts[\sprime]}{\sqrt{\ms \ms[\sprime] \Fs \Fs[\sprime]}} \left( \gs[\sprime] \avgRs{\vchi} \cdot \grad \gs + \gs \avgRs{\vchi} \cdot \grad \gs[\sprime] \right) \Big|_{\vwperp = 0}}{x, y, \zed} \nonumber \\
	& = - \avg{\int \rmd \wpar \: \gperp \cdot \left( \weightm \frac{\Ts \Ts[\sprime]}{\sqrt{\ms \ms[\sprime] \Fs \Fs[\sprime]}} \avgRs{\vchi} \gs \gs[\sprime] \right) \Big|_{\vwperp = 0}}{x, y, \zed} \nonumber \\
	& = 0.
\end{align}
In going from the second line to the third, we have used both the fact that $\avgRs{\vchi}$ is divergence-free in the perpendicular plane, and that $\weightm$ depends only on $(\zed, \wpar)$, while $\Ts$ and $\Fs$ are evaluated at the centre of the flux tube [any variation across the flux tube would be small in \cref{eq:gyrokinetic_ordering}]. The integrand is therefore a total divergence, which vanishes under the perpendicular spatial average at every $(\zed, \wpar)$; since this holds before the velocity integration, $\weightm$ may be any generalised function of velocity (including, e.g., a delta function).

Physically, particles with zero perpendicular velocity do not undergo any gyromotion, and so experience the fields at their guiding centres. At a given parallel velocity, such particles are therefore advected by the same $\exb$ velocity and move along perturbed field lines formed from the same perpendicular magnetic-field perturbations, whatever their species. Their distribution functions therefore behave as two scalars advected by the same incompressible flow, and the spatial average of their product is conserved, just as the spatial average of the square of a given distribution function is [cf. the first term of \cref{eq:general_invariant} with $\weightw$ proportional to a delta function in velocity]. In this sense, \cref{eq:zlr_term} is the cross-species counterpart of the first term of \cref{eq:general_invariant}, which exists at every velocity within a single species because the particles of a given species at a given velocity always experience the same flow. This invariant is, however, extremely fragile. At any non-zero perpendicular velocity, two species with different mass-to-charge ratios experience different gyroaveraged potentials. Even if $\mus/\qs$ is matched between the two species, so that their contributions from $\dBpar$ coincide at leading order, \cref{eq:chiavg_fourier} shows that their contributions from $\dphipot$ will differ by an amount proportional to $\kperp^2(\ms[\sprime]/\qs[\sprime] - \ms/\qs)$ at small $\kperp \rhos$ [cf. \cref{eq:prefactor_expansion}]. Thus, the analogue of \cref{eq:zlr_term} with the delta function $\delta^2(\vwperp)$ replaced by any weight of finite width in $\wperp$ is not conserved, and its rate of change grows with the width, as $\kperp^2 \wperp^2/\Omegas^2$. The invariant is therefore tied to a single line in velocity space of zero measure, $\vwperp = 0$. It places no constraint on the distribution function at any finite perpendicular velocity, and hence on any of the velocity moments that are typically of interest, such as the particle and heat fluxes. It is for these reasons that we do not consider \cref{eq:zlr_term} in the main text, but have included treatment of it in the necessity proof of \cref{app:proof_necessity} for completeness. 

\section{Proof of \cref{eq:gyroaverage_identity}}
\label{app:proof_of_gyroaverage_identity}
In this appendix, we prove a slightly more general version of \cref{eq:gyroaverage_identity}. Let $f = f(\vRs, \vw)$ be any function that is independent of the gyroangle at constant guiding-centre position, and let $g = g(\vr, \vw)$ be any function of the particle position and velocity. Then
\begin{align}
	\avgperp{\int \rmd^3 \vw \: f \avgRs{g}} = \avgperp{\int \rmd^3 \vw \: \avgr{f g}},
	\label{eq:gyroaverage_identity_general}
\end{align}
where the velocity integral on the left-hand side is taken at constant $\vRs$, while that on the right-hand side is taken at constant $\vr$, with $f$ evaluated at $\vRs = \vr - \vrhos$. Here, the Larmor vector $\vrhos = \vrhos(\gyroangle)$ depends on the velocity $\vw$ through its gyroangle. We have
\begin{align}
	& \avgperp{\int \rmd^3 \vw \: f \avgRs{g}} = \avgperp{\int \rmd^3 \vw \: \avgRs{f g}} \nonumber \\
	& = \avgperp{\int \rmd^3 \vw \: f(\vRs, \vw) \, g(\vRs + \vrhos, \vw)} = \avgperp{\int \rmd^3 \vw \: f(\vr - \vrhos, \vw) \, g(\vr, \vw)} \nonumber \\
	& = \avgperp{\int \rmd^3 \vw \: \avgr{f g}}.
	\label{eq:gyroaverage_identity_proof}
\end{align}
In the first equality, we have brought $f$ inside the gyroaverage, since $f$ is independent of the gyroangle at constant $\vRs$. In going from the first line to the second, we have used the fact that the velocity integral of a gyroaverage is equal to the velocity integral of the quantity being averaged, because the velocity-space volume element $\rmd^3 \vw$ is invariant under rotations of $\vw$ about $\ub$. In the subsequent equality, we have changed variables to $\vr = \vRs + \vrhos$ at constant $\vw$, which is a translation of the perpendicular plane, and so leaves the perpendicular average unchanged to lowest order in \cref{eq:gyrokinetic_ordering}. The final line then follows from the definition of the velocity integral at constant $\vr$.

\section{Budget of the invariant class}
\label{app:general_budget}
In this appendix, we derive the evolution of the quadratic invariant class \cref{eq:general_invariant} under the full gyrokinetic equation \cref{eq:gyrokinetic_equation}, rather than simply the nonlinear term \cref{eq:nonlinear_term}. As in \cref{sec:invariant_objects}, we consider the two terms in the square brackets of \cref{eq:general_invariant} separately. Throughout, spatial gradients are taken at fixed $(\energy, \mus, \sigma)$. As stated in \cref{sec:nonlinear_gyrokinetics}, the equilibrium flow $\vflow$ is, when non-zero, divergence-free and purely toroidal [see \cref{eq:toroidal_rotation}]. Advection by it therefore annihilates every axisymmetric equilibrium quantity, including the weights $\weightw$ and $\weightu$, the magnetic-field strength $B$, and the velocity-space Jacobian, so that
\begin{align}
	\avg{\int \rmd^3 \vw \: \vflow \cdot \grad{f}}{x, y, \zed} = 0
	\label{eq:flow_divergence}
\end{align}
for any function $f$.

\subsection{$\weightw$ contribution}
\label{app:weightw_contribution}
Considering the evolution of the first term in \cref{eq:general_invariant} due to the gyrokinetic equation \cref{eq:gyrokinetic_equation} yields
\begin{align}
	& \frac{\rmd}{\rmd t} \sum_\s \avg{\int \rmd^3 \vw \: \weightw \frac{\Ts}{2 \Fs} \left( \hs - \frac{\qs \chiavg}{\Ts} \Fs \right)^2}{x, y, \zed} \nonumber \\
	& = - \sum_\s \Bigg< \int \rmd^3 \vw \: \weightw \frac{\Ts}{\Fs} \left( \hs - \frac{\qs \chiavg}{\Ts} \Fs \right) \Bigg\{ \vflow \cdot \grad \left( \hs - \frac{\qs \chiavg}{\Ts} \Fs \right) \nonumber \\
	& \quad\quad + (\wpar \ub + \vds + \avgRs{\vchi}) \cdot \grad \hs \nonumber \\
	& \quad\quad + \left[ \frac{\partial \Fs}{\partial x} + \frac{\ms \Fs}{\Ts} \left( \wpar \ub + \vflow \right) \cdot \partd{\vflow}{x} \right] \avgRs{\vchi} \cdot \grad x - \sum_\sprime \avgRs{C_{\s \sprime}[\hs]} \Bigg\} \Bigg>_{x, y, \zed} \nonumber \\
	& = - \sum_\s \avg{\int \rmd^3 \vw \: \weightw \wpar \ub \cdot \grad \left(\frac{\Ts\hs^2}{2\Fs}\right)}{x, y, \zed} \nonumber \\
	& \quad + \sum_\s \qs \avg{\int \rmd^3 \vw \: \weightw \chiavg (\wpar \ub + \vds) \cdot \grad \hs}{x, y, \zed} \nonumber \\
	& \quad - \sum_\s \avg{\int \rmd^3 \vw \: \weightw \frac{\Ts}{\Fs} \hs \left[ \frac{\partial \Fs}{\partial x} + \frac{\ms \Fs}{\Ts} \left( \wpar \ub + \vflow \right) \cdot \partd{\vflow}{x} \right] \avgRs{\vchi} \cdot \grad x}{x, y, \zed} \nonumber \\
	& \quad + \sum_\s \avg{\int \rmd^3 \vw \: \weightw \frac{\Ts}{\Fs} \left( \hs - \frac{\qs \chiavg}{\Ts} \Fs \right) \sum_\sprime \avgRs{C_{\s \sprime}[\hs]}}{x, y, \zed},
	\label{eq:budget_first_term}
\end{align}
where the nonlinear term has vanished by \cref{eq:first_term_vanishing}, and that arising from advection by the mean flow by \cref{eq:flow_divergence}, since, at fixed $\energy$, the equilibrium distribution $\Fs$ depends on position only through $x \propto \psi$. In going from the first equality to the second, we have also exploited the fact that both the equilibrium distribution $\Fs$ and the magnetic field $B$ are constant across the flux tube in order to write contributions to the magnetic-drift and drive terms as (perpendicular) total divergences, which then vanish under the spatial averaging. 

The first term on the right-hand side of \cref{eq:budget_first_term} is non-zero when $\weightw$ varies along the field at fixed $(\energy, \mus, \sigma)$. Using the velocity-space volume element in these coordinates [in which, as in \cref{eq:velocity_element}, the integral over gyroangle has been carried out]
\begin{align}
	\rmd^3 \vw = \sum_\sigma \frac{2\pi B}{\ms^2 |\wpar|} \rmd \mus \rmd \energy
	\label{eq:velocity_element_energy}
\end{align}
and the definition of the average over $\zed$ \cref{eq:parallel_average}, we can integrate by parts in $\zed$ to yield:
\begin{align}
	& - \sum_\s \avg{\int \rmd^3 \vw \: \weightw \wpar \ub \cdot \grad \left(\frac{\Ts\hs^2}{2\Fs}\right)}{x, y, \zed} = \sum_\s \avg{\int \rmd^3 \vw \: \frac{\Ts \hs^2}{2 \Fs} \wpar \ub \cdot \grad \weightw}{x, y, \zed}.
	\label{eq:orbit_derivative}
\end{align}
Here, $\wpar \ub \cdot \grad \weightw$ is the rate of change of $\weightw$ along the unperturbed parallel motion of the particles, including the effect of the parallel acceleration due to the mirror, electrostatic, and centrifugal forces. No boundary/surface terms arise from the integration by parts: for passing particles, they vanish by the parallel boundary conditions, while, for trapped particles, the two signs of $\sigma$ are joined at the bounce points, where $\hs$ is continuous. The derivative of $\weightw$ in the integrand of \cref{eq:orbit_derivative} must therefore be understood in the sense of generalised functions, i.e., including any discontinuity of $\weightw$ between the two signs of $\sigma$ at the bounce points; for a weight that is a smooth function of velocity, it is the ordinary derivative.

\subsection{$\weightu$ contribution}
\label{app:weightu_contribution}
For the second term in \cref{eq:general_invariant}, the same argument following \cref{eq:second_term_vanishing} means that the time derivative acts only on $\hs - \qs \chiavg \Fs/\Ts$, giving
\begin{align}
	& \frac{\rmd}{\rmd t} \sum_\s \qs \avg{\int \rmd^3 \vw \: \left( - \frac{\weightu}{2} \right) \left( \hs - \frac{\qs \chiavg}{\Ts} \Fs \right) \chiavg}{x, y, \zed} \nonumber \\
	& = \sum_\s \qs \avg{\int \rmd^3 \vw \: \weightu \chiavg \left[ \vflow \cdot \grad \hs + (\wpar \ub + \vds) \cdot \grad \hs - \sum_\sprime \avgRs{C_{\s \sprime}[\hs]} \right]}{x, y, \zed},
	\label{eq:budget_second_term}
\end{align}
where the nonlinear terms have vanished as in \cref{eq:second_term_vanishing}, as have both the drive term, being a perpendicular divergence, and the term proportional to $\vflow \cdot \grad \chiavg^2$, by \cref{eq:flow_divergence}. The remaining term involving the equilibrium flow survives due to the variation of $\vflow$ across the flux tube. To leading order in $\rhostars$, only the perpendicular gradient contributes to $\vflow \cdot \grad$ acting on fluctuating quantities, for which $\gperp \chiavg = \avgRs{\gperp \chi}$ [the arguments of the Bessel functions in \cref{eq:chiavg_fourier} depend on position only through $\zed$]. Integrating the first term in \cref{eq:budget_second_term} by parts using \cref{eq:flow_divergence} moves the gradient onto $\chiavg$. Since $\vflow(\vRs)$ is constant at fixed $\vRs$, it can be moved inside the gyroaverage, and expanding about the particle position,
\begin{align}
	\vflow(\vRs) \cdot \grad \chiavg = \avgRs{\vflow(\vRs) \cdot \grad \chi} = \avgRs{\vflow \cdot \grad \chi} - \avgRs{\vrhos \cdot \grad \vflow \cdot \grad \chi},
\end{align}
where we have used $\vflow(\vRs) = \vflow(\vr) - \vrhos \cdot \grad \vflow  + \order{\rhostars^2}$. We thus obtain
\begin{align}
	&\sum_\s \qs \avg{\int \rmd^3 \vw \: \weightu \chiavg \vflow \cdot \grad \hs}{x, y, \zed} \nonumber \\
	& \quad = - \sum_\s \qs \avg{\int \rmd^3 \vw \: \weightu \hs \left( \avgRs{\vflow \cdot \grad \chi} - \avgRs{\vrhos \cdot \grad \vflow \cdot \grad \chi} \right)}{x, y, \zed}.
	\label{eq:momentum_advection}
\end{align}
Given that $\vflow$ is independent of velocity, $\vflow \cdot \grad \chi = \vflow \cdot \grad \dphipot - \vw \cdot (\vflow \cdot \grad \vdA)/c$ is the gyrokinetic potential of the fields $\vflow \cdot \grad \dphipot$ and $\vflow \cdot \grad \vdA$, and so we can use \cref{eq:field_symmetry_step} to rewrite the first term in \cref{eq:momentum_advection} as
\begin{align}
	&\sum_\s \qs \avg{\int \rmd^3 \vw \: \weightu \hs \avgRs{\vflow \cdot \grad \chi}}{x, y, \zed} \nonumber \\
	& \quad = \avg{\weightu \left[ \sum_\s \frac{\qs^2 \dens}{\Ts} \dphipot (\vflow \cdot \grad \dphipot) - \frac{\vdB \cdot \curl{(\vflow \cdot \grad \vdA)}}{4 \pi} \right]}{x, y, \zed}.
	\label{eq:maxwell_initial}
\end{align}
The advection of $\dphipot^2/2$ by $\vflow$ in \cref{eq:maxwell_initial} vanishes by \cref{eq:flow_divergence} (both $\weightu$ and $\dens/\Ts$ are axisymmetric for non-zero $\vflow$). For the term proportional to the magnetic-field perturbation, we use the identity
\begin{align}
    \curl{(\vflow \cdot \grad \vdA)} = \vflow \cdot \grad \vdB - \vdB \cdot \grad \vflow - \curl{\left[ (\grad \vflow) \cdot \vdA \right]},
	\label{eq:curl_identity}
\end{align}
for any divergence-free flow $\vflow$. Substituting \cref{eq:curl_identity} into \cref{eq:maxwell_initial}, the first of the resultant terms is the advection of $|\vdB|^2/2$ by $\vflow$, which vanishes by \cref{eq:flow_divergence}, while the last, after integration by parts in the perpendicular plane and use of Amp\`ere's law \cref{eq:amperes_law}, gives $(4\pi/c) \vdJ \vdA : \grad \vflow$. Collecting these results, the contribution to \cref{eq:budget_second_term} from the equilibrium flow is
\begin{align}
	\sum_\s \qs \avg{\int \rmd^3 \vw \: \weightu \hs \avgRs{\vrhos \cdot \grad \vflow \cdot \grad \chi}}{x, y, \zed} - \avg{\weightu \left( \frac{\vdB \vdB}{4\pi} + \frac{\vdJ \vdA}{c} \right) : \grad \vflow}{x, y, \zed}.
	\label{eq:reynolds_maxwell}
\end{align}
Apart from the factor of $\weightu$, the first term in \cref{eq:reynolds_maxwell} is the part of the turbulent momentum flux carried by the perpendicular velocity $\vwperp$, while the second is the Maxwell stress and the advection of electromagnetic momentum by the particles [cf. equations (184) and (188) of \citealt{abel13}].

\subsection{Total budget}
\label{app:total_budget}
Adding the two contributions \cref{eq:budget_first_term} and \cref{eq:budget_second_term}, the evolution of the invariant class \cref{eq:general_invariant} under the gyrokinetic equation \cref{eq:gyrokinetic_equation} is thus
\begin{align}
	\frac{\rmd \invariant}{\rmd t} = & - \sum_\s \avg{\int \rmd^3 \vw \: \weightw \frac{\Ts}{\Fs} \hs \left[ \frac{\partial \Fs}{\partial x} + \frac{\ms \Fs}{\Ts} \left( \wpar \ub + \vflow \right) \cdot \partd{\vflow}{x} \right] \avgRs{\vchi} \cdot \grad x}{x, y, \zed} \nonumber \\
	& + \sum_\s \qs \avg{\int \rmd^3 \vw \: \weightu \hs \avgRs{\vrhos \cdot \grad \vflow \cdot \grad \chi}}{x, y, \zed} - \avg{\weightu \left( \frac{\vdB \vdB}{4\pi} + \frac{\vdJ \vdA}{c} \right) : \grad \vflow}{x, y, \zed} \nonumber \\
	& + \sum_\s \avg{\int \rmd^3 \vw \: \frac{\Ts}{\Fs} \left[ \weightw \hs - (\weightw + \weightu) \frac{\qs \chiavg}{\Ts} \Fs \right] \sum_\sprime \avgRs{C_{\s \sprime}[\hs]}}{x, y, \zed} \nonumber \\
	& + \sum_\s \qs \avg{\int \rmd^3 \vw \: (\weightw + \weightu) \chiavg (\wpar \ub + \vds) \cdot \grad \hs}{x, y, \zed} \nonumber \\
	& + \sum_\s \avg{\int \rmd^3 \vw \: \frac{\Ts \hs^2}{2 \Fs} \wpar \ub \cdot \grad \weightw}{x, y, \zed}.
	\label{eq:general_budget}
\end{align}
The terms on the right-hand side are, in the order that they appear: injection by the equilibrium density, temperature, and flow gradients; the remaining contributions from the gradient of the equilibrium flow; collisions; the exchange with the fields through parallel streaming and the magnetic drifts; and the variation of $\weightw$ along the unperturbed particle orbits.

\section{Free-energy budget derivation}
\label{app:free_energy_budget}
In this appendix, we derive the free-energy budget \cref{eq:free_energy_budget} from the general budget \cref{eq:general_budget}. For $\weightw = - \weightu = 1$, the invariant \cref{eq:general_invariant} becomes the free energy \cref{eq:free_energy_h}, while the final two terms of \cref{eq:general_budget} and the part of the collision term proportional to $\chiavg$ vanish identically. This leaves
\begin{align}
	\frac{\rmd \fenergy}{\rmd t} = & - \sum_\s \avg{\int \rmd^3 \vw \: \frac{\Ts}{\Fs} \hs \left[ \frac{\partial \Fs}{\partial x} + \frac{\ms \Fs}{\Ts} \left( \wpar \ub + \vflow \right) \cdot \partd{\vflow}{x} \right] \avgRs{\vchi} \cdot \grad x}{x, y, \zed} \nonumber \\
	& - \sum_\s \qs \avg{\int \rmd^3 \vw \: \hs \avgRs{\vrhos \cdot \grad \vflow \cdot \grad \chi}}{x, y, \zed} + \avg{\left( \frac{\vdB \vdB}{4\pi} + \frac{\vdJ \vdA}{c} \right) : \grad \vflow}{x, y, \zed} \nonumber \\
	& + \sum_\s \avg{\int \rmd^3 \vw \: \frac{\Ts \hs}{\Fs} \sum_\sprime \avgRs{C_{\s \sprime}[\hs]}}{x, y, \zed}.
	\label{eq:free_energy_budget_initial}
\end{align}
The collision term is already in the form that appears in \cref{eq:free_energy_budget}. The first term in the square bracket of \cref{eq:free_energy_budget_initial} contains the drive by the density and temperature gradients. From \cref{eq:equilibrium} and the definitions \cref{eq:equilibrium_gradients}, the radial derivative of the equilibrium at fixed particle energy is
\begin{align}
	\frac{\partial \Fs}{\partial x} = - \left[ \frac{1}{\Lns} + \left( \frac{\energy}{\Ts} - \frac{3}{2} \right) \frac{1}{\LTs} \right] \Fs,
	\label{eq:equilibrium_distribution_gradient}
\end{align}
from which the first term in \cref{eq:free_energy_budget} follows via the gyroaverage identity \cref{eq:gyroaverage_identity_general}.

The remaining terms all involve the gradient of the equilibrium flow. To proceed further, we need the structure of $\grad \vflow$. Since $R^2 \grad \tor = \vr \times \grad Z$ in the right-handed basis $(R, Z, \tor)$, the toroidal flow \cref{eq:toroidal_rotation} satisfies, for any vector $\vec{a}$,
\begin{align}
	\vec{a} \cdot \grad \vflow = \rotation \, \vec{a} \times \grad Z +\left( \vec{a} \cdot \grad x \right) \partd{\vflow}{x},
	\label{eq:flow_gradient_decomposition}
\end{align}
i.e., the gradient of the flow consists of that of a rigid rotation, which is antisymmetric, and that due to the flow shear
\begin{align}
	\partd{\vflow}{x} = \frac{\rmd \rotation}{\rmd x} R^2 \grad \tor.
	\label{eq:flowshear}
\end{align}
Since $\partial \vflow / \partial x$ is tangent to the flux surfaces and $\ub \cdot \grad x = 0$ by definition, it follows that $\grad \cdot \vflow = 0$ and $\ub \ub : \grad \vflow = 0$. Let us now combine both terms on the second line of \cref{eq:free_energy_budget_initial} by rewriting the first as a contraction with $\grad \vflow$. Noting that, for any two vectors $\vec{a}$ and $\vec{c}$ perpendicular to $\ub$,
\begin{align}
	(\ub \times \vec{a}) \vec{c} - (\ub \times \vec{c}) \vec{a} = [\ub \cdot (\vec{a} \times \vec{c})] (\mathsf{I} - \ub \ub),
	\label{eq:vector_identity}
\end{align}
and recalling that $\vrhos = \ub \times \vw / \Omegas$ and $\vchi = (c/B) \ub \times \grad \chi$, we have
\begin{align}
	\qs \vrhos \cdot \grad \vflow \cdot \grad \chi & = \ms \vchi \vwperp : \grad \vflow + \frac{\ms c}{B} \left[ \ub \cdot \left( \vwperp \times \grad \chi \right) \right] \left( \grad \cdot \vflow - \ub \ub : \grad \vflow \right) \nonumber \\
	& = \ms \vchi \vwperp : \grad \vflow,
	\label{eq:larmor_contraction}
\end{align}
where we have neglected the parallel gradient of $\chi$ in comparison to its perpendicular one, which introduces a relative error of $\order{\rhostars}$ by \cref{eq:gyrokinetic_ordering}. Using the gyroaverage identity \cref{eq:gyroaverage_identity_general}, the second line of \cref{eq:free_energy_budget_initial} then becomes
\begin{align}
	- \avg{\vec{\Pi} : \grad \vflow}{x, y, \zed}, \quad \vec{\Pi} = \sum_\s \int \rmd^3 \vw \: \ms \avgr{\hs \vchi \vwperp} - \frac{\vdB \vdB}{4 \pi} - \frac{\vdJ \vdA}{c}.
	\label{eq:free_energy_budget_stress}
\end{align} 
Every term in $\vec{\Pi}$ is a dyadic product $\vec{p} \vec{q}$ of two vectors, and, by \cref{eq:flow_gradient_decomposition},
\begin{align}
	\vec{p} \vec{q} : \grad \vflow & = \vec{p} \cdot \grad \vflow \cdot \vec{q}  = - \rotation \grad Z \cdot \left( \vec{p} \times \vec{q} \right) + \grad x \cdot \left( \vec{p} \vec{q} \right) \cdot \partd{\vflow}{x}.
\end{align}
The flow shear therefore contributes
\begin{align}
	- \avg{\grad x \cdot \vec{\Pi} \cdot \partd{\vflow}{x}}{x, y, \zed}
	\label{eq:stress_shear}
\end{align}
to \cref{eq:free_energy_budget_stress}, while the rigid rotation contributes
\begin{align}
	\avg{\rotation \grad Z \cdot \vec{\Pi}'}{x, y, \zed}, \quad \vec{\Pi}' = \sum_\s \int \rmd^3 \vw \: \ms \avgr{\hs \vchi \times \vwperp} - \frac{\vdJ \times \vdA}{c}.
	\label{eq:stress_rigid}
\end{align}
The Maxwell stress does not appear in $\vec{\Pi}'$, since $\vdB \times \vdB = 0$. We now show that only the flow shear in \cref{eq:flow_gradient_decomposition} contributes to \cref{eq:free_energy_budget_stress} because $\vec{\Pi}'$ vanishes under the perpendicular average.

Consider first the kinetic contribution to \cref{eq:stress_rigid}. Since $\hs$ is independent of the gyroangle at constant $\vRs$, we can use the gyroaverage identity \cref{eq:gyroaverage_identity_general} to write the term in \cref{eq:stress_rigid} in terms of a gyroaverage at constant guiding-centre position:
\begin{align}
	\sum_\s \avgperp{\int \rmd^3 \vw \: \ms \avgr{\hs \vchi \times \vwperp}} = - \sum_\s \frac{\ms c}{B} \ub\avgperp{\int \rmd^3 \vw \: \hs \avgRs{\vwperp \cdot \grad \chi}} ,
	\label{eq:rigid_kinetic}
\end{align}
where we have once again neglected the parallel gradient of $\chi$, and moved the equilibrium quantities $\ub$ and $B$ outside the perpendicular average. We thus need to evaluate the gyroaverage of $\vwperp \cdot \grad \chi$ at constant $\vRs$. 
To do so, we define the sign of the gyroangle by the convention
\begin{align}
	\vwperp = \wperp (\cos \gyroangle \, {\vec{e}}_1 - \sin \gyroangle \, {\vec{e}}_2),
	\label{eq:perpendicular_velocity}
\end{align}
where ${\vec{e}}_1$ and ${\vec{e}}_2$ are orthogonal unit vectors perpendicular to the magnetic field with $ {\vec{e}}_1 \times {\vec{e}}_2 = \ub$, such that
\begin{align}
	\frac{\partial \vwperp}{\partial \gyroangle} = - \ub \times \vwperp, \quad \frac{\partial \vrhos}{\partial \gyroangle} = \frac{\vwperp}{\Omegas}.
	\label{eq:gyroangle_derivatives}
\end{align}
At constant $\energy$, $\mus$, and $\vRs$, the gyrokinetic potential depends on the gyroangle both through the particle position $\vr = \vRs + \vrhos$ and through the velocity $\vw$, so that
\begin{align}
	\partd{\chi}{\gyroangle} = \partd{\vrhos}{\gyroangle} \cdot \grad \chi - \frac{1}{c} \partd{\vwperp}{\gyroangle} \cdot \vdA = \frac{\vwperp \cdot \grad \chi}{\Omegas} + \frac{\Omegas}{c} \vrhos \cdot \vdA.
\end{align}
The left-hand side is the derivative of a periodic function of $\gyroangle$, and so vanishes under the gyroaverage at constant $\vRs$, leaving
\begin{align}
	\avgRs{\vwperp \cdot \grad \chi} = - \frac{\Omegas^2}{c} \avgRs{\vrhos \cdot \vdA}.
\end{align}
Substituting this into \cref{eq:rigid_kinetic}, and using \cref{eq:gyroaverage_identity_general} again to return to a gyroaverage at constant particle position, we find
\begin{align}
	 & \sum_\s \avgperp{\int \rmd^3 \vw \: \ms \avgr{\hs \vchi \times \vwperp}} = \frac{\ub}{c} \sum_\s \qs \avgperp{\int \rmd^3 \vw \: \Omegas \hs \avgRs{\vrhos \cdot \vdA}} \nonumber \\
	& = \frac{\ub}{c} \avgperp{\left( \sum_\s \qs \int \rmd^3 \vw \: \Omegas \avgr{\hs \vrhos} \right) \cdot \vdA} = \frac{\ub}{c} \avgperp{\left( \ub \times \vdJ \right) \cdot \vdA} = \frac{\ub \ub}{c} \cdot \avgperp{\vdJ \times \vdA},
\end{align}
where we have made use of Amp\`ere's law \cref{eq:amperes_law}. Adding this to the second term in \cref{eq:stress_rigid}, the parallel components cancel, and
\begin{align}
	\avgperp{\vec{\Pi}'} = - \frac{1}{c} \left( \mathsf{I} - \ub \ub \right) \cdot \avgperp{\vdJ \times \vdA}.
\end{align}
Using Amp\`ere's law in the form $\vdJ = (c/4\pi) \curl{\vdB}$ and integrating by parts in the perpendicular plane,
\begin{align}
	\avgperp{\vdJ \times \vdA} = - \frac{c}{4\pi} \avgperp{\vdB \, (\grad \cdot \vdA)} + \frac{c}{4\pi} \avgperp{\left( \grad \vdA \right) \cdot \vdB}.
\end{align}
The first term vanishes in the Coulomb gauge, which is implicit in \cref{eq:amperes_law_para}. The second vanishes identically: two further integrations by parts with $\vdB = \curl{\vdA}$ show that it is equal to minus itself. Hence $\avgperp{\vec{\Pi}'} = 0$, and the rigid rotation \cref{eq:stress_rigid} does not contribute to \cref{eq:free_energy_budget_stress}. Combining the remaining terms involving the equilibrium flow, we have, using the gyroaverage identity \cref{eq:gyroaverage_identity_general} and \cref{eq:stress_shear},
\begin{align}
	& - \sum_\s \avg{\int \rmd^3 \vw \: \ms \avgr{\left[ \left( \wpar \ub + \vflow \right) \cdot \partd{\vflow}{x} \right] \hs \vchi} \cdot \grad x}{x, y, \zed} - \avg{\grad x \cdot \vec{\Pi} \cdot \partd{\vflow}{x}}{x, y, \zed} \nonumber \\
	& = - \sum_\s \avg{\int \rmd^3 \vw \: \ms \avgr{\left[ \left( \vw + \vflow \right) \cdot \partd{\vflow}{x} \right] \hs \vchi} \cdot \grad x}{x, y, \zed} \nonumber \\
	& \quad + \avg{\left( \grad x \right) \cdot \left( \frac{\vdB \vdB}{4 \pi} + \frac{1}{c} \vdJ \vdA \right) \cdot \partd{\vflow}{x}}{x, y, \zed},
	\label{eq:flow_terms_combined}
\end{align}
where we have also used $\grad x \cdot (\vchi \vwperp) \cdot \partial \vflow / \partial x = (\vchi \cdot \grad x)(\vwperp \cdot \partial \vflow / \partial x)$, so that the parallel, perpendicular, and mean-flow velocities combine into $\wpar \ub + \vwperp + \vflow = \vw + \vflow$. Using \cref{eq:toroidal_rotation} and \cref{eq:flowshear}, the scalar product of velocities appearing in the first term of \cref{eq:flow_terms_combined} becomes
\begin{align}
	\left( \vw + \vflow \right) \cdot \partd{\vflow}{x} =  \left[ \vw \cdot \left( R^2 \grad \tor \right) + \rotation R^2 \right] \frac{\rmd \rotation}{\rmd x},
	\label{eq:velocity_dot_flowshear}
\end{align}
and, since $\rmd \rotation / \rmd x$ is constant across the domain, it may be taken outside the spatial average. The sum \cref{eq:flow_terms_combined} is therefore $- (\rmd \rotation / \rmd x) \Pi_\tor$, with $\Pi_\tor$ the toroidal angular-momentum flux \cref{eq:momentum_flux}. Collecting the contributions from the equilibrium gradients, flow shear, and collisions then gives the free-energy budget \cref{eq:free_energy_budget}.

\section{Gyrokinetic field invariant budget derivation}
\label{app:field_invariant_budget}
In this appendix, we derive the budget \cref{eq:field_invariant_budget} of the gyrokinetic field invariant \cref{eq:field_invariant} from the general budget \cref{eq:general_budget}. For $\weightw = 0$ and $\weightu = 1$, the invariant \cref{eq:general_invariant} becomes the field invariant, while the following terms vanish identically, being proportional either to $\weightw$ or to its parallel derivative: the injection by the equilibrium density, temperature, and flow gradients in the first line of \cref{eq:general_budget}; the part of the collision term proportional to $\hs$; and the final term of \cref{eq:general_budget}. This leaves
\begin{align}
	\frac{\rmd \fieldinvariant}{\rmd t} = & \sum_\s \qs \avg{\int \rmd^3 \vw \: \hs \avgRs{\vrhos \cdot \grad \vflow \cdot \grad \chi}}{x, y, \zed} - \avg{\left( \frac{\vdB \vdB}{4\pi} + \frac{\vdJ \vdA}{c} \right) : \grad \vflow}{x, y, \zed} \nonumber \\
	& - \sum_\s \qs \avg{\int \rmd^3 \vw \: \chiavg \sum_\sprime \avgRs{C_{\s \sprime}[\hs]}}{x, y, \zed} \nonumber \\
	& + \sum_\s \qs \avg{\int \rmd^3 \vw \: \chiavg (\wpar \ub + \vds) \cdot \grad \hs}{x, y, \zed}.
	\label{eq:field_invariant_budget_initial}
\end{align}
The collision and conversion terms are already in the form that appears in \cref{eq:field_invariant_budget}. The two terms in the first line of \cref{eq:field_invariant_budget_initial} are, apart from their sign, those in the second line of \cref{eq:free_energy_budget_initial}, and so the manipulations of \cref{app:free_energy_budget} carry over directly, yielding
\begin{align}
	\avg{\vec{\Pi} : \grad \vflow}{x, y, \zed} = \avg{\grad x \cdot \vec{\Pi} \cdot \partd{\vflow}{x}}{x, y, \zed} = \frac{\rmd \rotation}{\rmd x} \Pi_\perp,
	\label{eq:field_invariant_shear}
\end{align}
where $\vec{\Pi}$ and $\Pi_\perp$ are defined in \cref{eq:free_energy_budget_stress} and \cref{eq:perpendicular_momentum_flux}, respectively. In the free-energy budget, the corresponding term combines with the injection by the flow gradient in the first line of \cref{eq:general_budget}, so that the parallel and mean-flow velocities join the perpendicular velocity to form the full toroidal angular-momentum flux \cref{eq:momentum_flux} [see \cref{eq:flow_terms_combined}]. For the field invariant, this injection is absent, and only the part $\Pi_\perp$ carried by the perpendicular velocity and the electromagnetic stresses remains. Substituting \cref{eq:field_invariant_shear} into \cref{eq:field_invariant_budget_initial} gives \cref{eq:field_invariant_budget}.

\section{Gyrokinetic helicity budget derivation}
\label{app:helicity_budget}
In this appendix, we derive the budget of the gyrokinetic helicity \cref{eq:helicity} from the general budget \cref{eq:general_budget}. For $\weightw = \pvalue(1/\wpar)$ and $\weightu = 0$, the invariant \cref{eq:general_invariant} becomes the helicity, while the terms in \cref{eq:general_budget} proportional to $\weightu$ vanish identically. Since the weight $\weightw$ is singular at $\wpar = 0$, which, for trapped particles, includes the bounce points, we retain the final term of \cref{eq:general_budget} in the form that it takes before the integration by parts in \cref{eq:orbit_derivative}. This leaves
\begin{align}
	\frac{\rmd \helicity}{\rmd t} = & - \sum_\s \avg{\int \rmd^3 \vw \: \pvalue \left( \frac{1}{\wpar} \right) \frac{\Ts}{\Fs} \hs \left[ \frac{\partial \Fs}{\partial x} + \frac{\ms \Fs}{\Ts} \left( \wpar \ub + \vflow \right) \cdot \partd{\vflow}{x} \right] \avgRs{\vchi} \cdot \grad x}{x, y, \zed} \nonumber \\
	& + \sum_\s \avg{\int \rmd^3 \vw \: \pvalue \left( \frac{1}{\wpar} \right) \frac{\Ts}{\Fs} \left( \hs - \frac{\qs \chiavg}{\Ts} \Fs \right) \sum_\sprime \avgRs{C_{\s \sprime}[\hs]}}{x, y, \zed} \nonumber \\
	& + \sum_\s \qs \avg{\int \rmd^3 \vw \: \pvalue \left( \frac{1}{\wpar} \right) \chiavg \vds \cdot \grad \hs}{x, y, \zed} \nonumber \\
	& - \sum_\s \avg{\int \rmd^3 \vw \: \pvalue \left( \frac{1}{\wpar} \right) \wpar \ub \cdot \grad \left( \frac{\Ts \hs^2}{2 \Fs} \right)}{x, y, \zed} \nonumber \\
	& + \sum_\s \qs \avg{\int \rmd^3 \vw \: \pvalue \left( \frac{1}{\wpar} \right) \chiavg \wpar \ub \cdot \grad \hs}{x, y, \zed},
	\label{eq:helicity_budget_initial}
\end{align}
where, as in \cref{eq:general_budget}, spatial gradients are taken at fixed $(\energy, \mus, \sigma)$. The collision and magnetic-drift terms require no further simplification.

The first term on the right-hand side of \cref{eq:helicity_budget_initial} contains the injection by the equilibrium density, temperature, and flow gradients. Using \cref{eq:equilibrium_distribution_gradient}, \cref{eq:velocity_dot_flowshear}, and the gyroaverage identity \cref{eq:gyroaverage_identity_general}, this becomes [cf. the first line of \cref{eq:free_energy_budget}]
\begin{align}
	&\sum_\s  \left[\Ts  \left(\frac{1}{\Lns} - \frac{3}{2\LTs}\right) \avg{\int \rmd^3 \vw \: \pvalue \left( \frac{1}{\wpar} \right) \avgr{\hs \vchi} \cdot \grad x}{x, y, \zed} \right.\nonumber \\
	& \hspace*{2.6cm} \left. + \frac{1}{\LTs} \avg{\int \rmd^3 \vw \: \pvalue \left( \frac{1}{\wpar} \right) \energy \avgr{\hs \vchi} \cdot \grad x}{x, y, \zed} \right] \nonumber \\
	& - \frac{\rmd \rotation}{\rmd x} \sum_\s \avg{\int \rmd^3 \vw \: \ms \left[ \ub \cdot \left( R^2 \grad \tor \right) + \pvalue \left( \frac{1}{\wpar} \right) \rotation R^2 \right] \avgr{\hs \vchi} \cdot \grad x}{x, y, \zed},
	\label{eq:helicity_injection}
\end{align}
where we have also used $\wpar \pvalue(1/\wpar) = 1$.

The final two terms of \cref{eq:helicity_budget_initial} arise from the parallel-streaming term in \cref{eq:gyrokinetic_equation}. To simplify them, we change to the velocity variables $(\wpar, \mus)$ [see \cref{eq:velocity_element}]. By the definition of the parallel velocity following \cref{eq:gyrokinetic_equation}, at fixed $(\energy, \mus)$, the parallel velocity varies along the field due to the mirror, electrostatic, and centrifugal forces, such that
\begin{align}
	\wpar \ub \cdot \grad \bigg|_{\energy, \mus} & = \wpar \ub \cdot \grad \bigg|_{\wpar, \mus} + \wpar \left( \ub \cdot \grad \wpar \big|_{\energy, \mus} \right) \frac{\partial}{\partial \wpar} \bigg|_{\mus} \nonumber \\
	& = \wpar \ub \cdot \grad \bigg|_{\wpar, \mus} - \frac{1}{\ms} \ub \cdot \grad \left( \mus B + \qs \phipoteq - \frac{\ms \flow^2}{2} \right) \frac{\partial}{\partial \wpar} \bigg|_{\mus}.
	\label{eq:streaming_coordinates}
\end{align}
Since $\wpar \pvalue(1/\wpar) = 1$, the first term on the right-hand side of \cref{eq:streaming_coordinates} no longer involves the singular weight. Moreover, it follows from the definitions of the parallel average \cref{eq:parallel_average} and the velocity-space volume element \cref{eq:velocity_element} that the spatial average of the velocity integral of $\ub \cdot \grad|_{\wpar, \mus}$ acting on any function is the average of a total derivative in $\zed$, and so vanishes. Consequently, the term involving $\hs^2$ in \cref{eq:helicity_budget_initial} contributes only through the second term of \cref{eq:streaming_coordinates}, while the term involving $\chiavg$ contributes through both. The part of the latter arising from the derivative at fixed $(\wpar, \mus)$ can, using the same total derivative, be written in antisymmetric form. Together, the two parallel-streaming terms can thus be written as
\begin{align}
	& \frac{1}{2} \sum_\s \qs \avg{\int \rmd^3 \vw \: \left( \chiavg \ub \cdot \grad \hs - \hs \ub \cdot \grad \chiavg \right)}{x, y, \zed} \nonumber \\
	& + \sum_\s \left< \int \rmd^3 \vw \: \pvalue \left( \frac{1}{\wpar} \right) \frac{\ub \cdot \grad (\mus B + \qs \phipoteq - \ms \flow^2/2)}{\ms} \right. \left. \left[ \frac{\partial}{\partial \wpar} \left( \frac{\Ts \hs^2}{2 \Fs} \right) - \qs \chiavg \frac{\partial \hs}{\partial \wpar} \right] \right>_{x, y, \zed},
	\label{eq:helicity_streaming}
\end{align}
where, in the first term, the parallel gradients are taken at fixed $(\wpar, \mus)$, and, in the second, the derivatives with respect to $\wpar$ are taken at fixed $\mus$. The first term in \cref{eq:helicity_streaming} vanishes whenever the field equations commute with the parallel derivative, i.e., when neither the field strength nor the perpendicular wavenumber varies along the field (see the discussion in \cref{sec:gyrokinetic_helicity}). The second is the conversion term due to the parallel acceleration of the particles by the mirror, electrostatic, and centrifugal forces. Its principal value is that of a function that is regular at $\wpar = 0$, provided that $\hs$ is differentiable there, and so the bounce points pose no further difficulty.

Collecting \cref{eq:helicity_injection} and \cref{eq:helicity_streaming}, the budget of the gyrokinetic helicity is
\begin{align}
	\frac{\rmd \helicity}{\rmd t} = & \sum_\s  \left[\Ts  \left(\frac{1}{\Lns} - \frac{3}{2\LTs}\right) \avg{\int \rmd^3 \vw \: \pvalue \left( \frac{1}{\wpar} \right) \avgr{\hs \vchi} \cdot \grad x}{x, y, \zed} \right.\nonumber \\
	& \hspace*{2.6cm} \left. + \frac{1}{\LTs} \avg{\int \rmd^3 \vw \: \pvalue \left( \frac{1}{\wpar} \right) \energy \avgr{\hs \vchi} \cdot \grad x}{x, y, \zed} \right] \nonumber \\
	& - \frac{\rmd \rotation}{\rmd x} \sum_\s \avg{\int \rmd^3 \vw \: \ms \left[ \ub \cdot \left( R^2 \grad \tor \right) + \pvalue \left( \frac{1}{\wpar} \right) \rotation R^2 \right] \avgr{\hs \vchi} \cdot \grad x}{x, y, \zed} \nonumber \\
	& + \sum_\s \qs \avg{\int \rmd^3 \vw \: \pvalue \left( \frac{1}{\wpar} \right) \chiavg \vds \cdot \grad \hs}{x, y, \zed} \nonumber \\
	& + \frac{1}{2} \sum_\s \qs \avg{\int \rmd^3 \vw \: \left( \chiavg \ub \cdot \grad \hs - \hs \ub \cdot \grad \chiavg \right)}{x, y, \zed} \nonumber \\
	& + \sum_\s \left< \int \rmd^3 \vw \: \pvalue \left( \frac{1}{\wpar} \right) \frac{\ub \cdot \grad (\mus B + \qs \phipoteq - \ms \flow^2/2)}{\ms} \left[ \frac{\partial}{\partial \wpar} \left( \frac{\Ts \hs^2}{2 \Fs} \right) - \qs \chiavg \frac{\partial \hs}{\partial \wpar} \right] \right>_{x, y, \zed} \nonumber \\
	& + \sum_\s \avg{\int \rmd^3 \vw \: \pvalue \left( \frac{1}{\wpar} \right) \frac{\Ts}{\Fs} \left( \hs - \frac{\qs \chiavg}{\Ts} \Fs \right) \sum_\sprime \avgRs{C_{\s \sprime}[\hs]}}{x, y, \zed}.
	\label{eq:helicity_budget}
\end{align}
The terms on the right-hand side are, in the order that they appear: injection by the equilibrium density and temperature gradients; injection by the flow shear; conversion by the magnetic drifts; conversion due to the parallel variation of the magnetic geometry; conversion due to the parallel acceleration of the particles by the mirror, electrostatic, and centrifugal forces; and collisions. In a straight, uniform magnetic field without equilibrium flow, only the first and last of these remain, recovering the conservation of \cref{eq:helicity} discussed in \cref{sec:gyrokinetic_helicity} in the absence of gradients of the plasma equilibrium and collisions.

\end{appendix}

\bibliography{bibliography.bib}
\bibliographystyle{jpp}         
	
\end{document}